\documentclass[twocolumn]{aastex7}

\usepackage{multirow}
\shorttitle{YSOs in NGC~602}
\shortauthors{Meena, B. et al}
\graphicspath{{./}{figures/}}
\usepackage{float}
\usepackage{color}
\usepackage{comment}
\usepackage{graphics}
\usepackage{epstopdf}
\usepackage{microtype}
\usepackage{subfigure}
\usepackage[normalem]{ulem}
\usepackage{natbib}
\usepackage{amsmath}

\usepackage{soul,xcolor}
\setstcolor{red}

\begin{document}

\title{Characterizing Infrared Population and Young Stellar Objects in NGC~602 with JWST}

\author[0000-0001-8658-2723]{Beena Meena}
\affiliation{National Radio Astronomy Observatory, 520 Edgemont Road, Charlottesville, VA 22903, USA}
\affiliation{Space Telescope Science Institute, 3700 San Martin Drive, Baltimore, MD 21218, USA}
\email[show]{bmeena@nrao.edu}

\author[0000-0002-6091-7924]{Peter Zeidler}
\affiliation{AURA for the European Space Agency (ESA), ESA Office, Space Telescope Science Institute, 3700 San Martin Drive, Baltimore, MD 21218, USA}
\email{zeidler@stsci.edu}

\author[0000-0003-2954-7643]{Elena Sabbi}
\affiliation{Gemini Observatory/NSFs NOIRLab, 950 N. Cherry Avenue, Tucson, AZ 85719, USA}
\affil{Steward Observatory, University of Arizona, Tucson, AZ 85721, USA}
\email{elena.sabbi@noirlab.edu}

\author[0000-0003-4870-5547]{Olivia C. Jones}
\affiliation{UK Astronomy Technology Centre, Royal Observatory, Blackford Hill, Edinburgh, EH9 3HJ, UK}
\email{olivia.jones@stfc.ac.uk}

\author[0009-0007-8087-6975]{Antonella Nota}
\affiliation{Space Telescope Science Institute, 3700 San Martin Drive, Baltimore, MD 21218, USA}
\affiliation{The International Space Science Institute, Hallerstrasse 6, 3012 Bern, Switzerland}
\email{antonella.nota@issibern.ch}

\begin{abstract}
We present a multi-waveband photometric analysis of NGC~602, a young stellar cluster in the ``wing" of the Small Magellanic Cloud, using JWST NIRCam and MIRI observations obtained as part of Cycle 1 program GO-2662. Combined with archival HST optical photometry, we construct a unified optical–near-IR–mid-IR source catalog of 22,301 objects and characterize the different IR populations across the region using color–magnitude and color–color diagrams. We identify 713 candidate young stellar objects (YSOs) detected in both NIRCam and MIRI bands (NIR+MIR YSOs), including 324 sources exhibiting excess 7.7\,\micron\ emission likely associated with polycyclic aromatic hydrocarbon features. We further identify 627 YSO candidates detected exclusively in the MIRI bands, with no NIRCam counterpart (MIR-only YSOs). Using a dedicated MIRI control field, we estimate a background contamination of $\lesssim$12\% for the total mid-IR detected YSO population. The spatial distributions of the identified sources reveal an outward age gradient, with the more evolved populations concentrated toward the cluster center and the youngest sources at the periphery, similar to previous \textit{Spitzer} studies. The NIRCam-identified candidate pre-main-sequence (PMS) stars are concentrated within the inner $\sim$5~pc, the NIR+MIR YSOs show a bimodal distribution with a main peak at $\sim$11--14~pc, and the MIR-only YSOs peak at $\sim$12--14~pc and extend furthest from the cluster center, coincident with CO-identified molecular clumps. Adopting class-dependent mean stellar masses, we derive present-day star formation rates from direct star counts of $\lesssim$2100, $\sim$600, and $\sim$200~$M_\odot~\mathrm{Myr}^{-1}$ for the MIR-only, NIR+MIR, and PMS populations, respectively. The higher SFR of the MIR-only population, which likely traces the youngest (Class~0/I) sources, may indicate a recent enhancement of star-forming activity along the dusty molecular periphery surrounding the central cluster.

\end{abstract}

\keywords{\uat{Galaxies}{573} --- \uat{Interstellar medium}{847} --- \uat{Stellar astronomy}{1583}}

\section{Introduction}  \label{sec:intro}
NGC~602 is a young stellar cluster located in the ``wing" of the Small Magellanic Cloud (SMC), near the Magellanic Bridge, at a distance of $\sim$61~kpc \citep{Hilditch2005}. The cluster hosts at least 11 O- and B-type stars \citep{Hutchings1991}. Their intense ionizing radiation and stellar winds have carved out the surrounding H~\textsc{II} region (N90), shaping prominent gas and dust ridges, filaments, and pillar-like structures in the photo-dissociation regions. NGC~602 formed in a low-metallicity \citep[$\approx1/5\,{\rm Z}_\odot$;][]{Russell1992, Lee2005} and relatively low gas density \citep[$1.3\,{\rm cm}^{-3}$;][]{RomanDuval2014} environment. Despite this, it sustains active star formation, with an estimated present-day star formation rate of $\sim$0.2–1.0~M$\odot$~yr$^{-1}$~kpc$^{-2}$ \cite{Carlson2011}. The cluster’s initial mass function (IMF) has a slope of $\Gamma \approx -1.2$ over the mass range $\sim$1–45~M$_\odot$, consistent with that measured in higher-metallicity Galactic star-forming regions such as the Orion Nebula Cluster \citep{Schmalzl2008}. However, unlike star clusters in the Milky Way (MW), NGC~602 is relatively isolated, has low foreground extinction \citep{Stanimirovic2000}, and resides in a diffuse interstellar medium \citep[gas density $\approx 1- 1.3~{\rm cm}^{-3}$;][]{Nigra2008,RomanDuval2014}. Given these conditions,  NGC~602 provides a uniquely clear view of star formation and stellar feedback in a metal-poor environment. As such, it serves as a well-resolved, nearby analogue for star-forming regions under conditions similar to those in the early Universe \citep{Kewley2005, Garcia2021}.

Previous studies of NGC~602 have revealed a complex and multi-stage star-formation history (SFH). Leveraging optical photometric observations with Advanced Camera for Surveys (ACS) aboard Hubble Space Telescope (\textit{HST}) \citet{Cignoni2009} derived the SFH of NGC~602, finding that while some field stars date back several gigayears, the main cluster formed within the last 5 Myr.

By combining these \textit{HST} images with 
IR observations from Infrared Array Camera (IRAC) on \textit{Spitzer}, \citet{Carlson2007} earlier identified a substantial number of low-mass pre–main-sequence (PMS) stars and candidate young stellar objects (YSOs) in NGC~602. Based on the spatial distribution of PMS and YSOs, they proposed a star-formation scenario in which the central cluster formed first, and subsequent feedback from the massive OB stars triggered new star formation in the surrounding gas ridges. \citet{Carlson2011} further refined this view through spectral energy distribution (SED) fitting of $\sim$40YSOs using the \citet{Robitaille2006} models. They found that the youngest, most embedded sources are preferentially located along the dusty ridges, whereas more evolved objects are concentrated near the cluster center. This age gradient led them to conclude that star formation in the region has progressed outward from the center. A similar evolutionary picture was independently supported by \citet{Gouliermis2007} and later expanded by \citet{Gouliermis2012}, who analyzed the spatial and surface-density distributions of PMS stars and identified bimodal clustering behavior: one population concentrated in compact subclusters and another more diffusely distributed across the region. They determined an age difference of approximately 2.5~Myr between these populations, and proposed a hierarchical star-formation scenario in which the central NGC~602 cluster formed first and subsequently dissolved, while star formation continued in the subclusters.
In contrast, \citet{DeMarchi2013} focused on the accretion properties and ages of PMS stars, using H$\alpha$ excess measurements to identify actively accreting sources. They found evidence for a broad age spread and ongoing disk accretion, indicating that star formation in NGC~602 has been prolonged or episodic rather than occurring in a single burst. More recently, CO observations from ALMA \citep{ONeill2022} revealed that the majority of the YSOs are embedded in the molecular gas. Based on the inferred mass accretion rates of intermediate-mass YSOs and their association with molecular material, they concluded that intermediate-mass star formation has been ongoing for the past $\sim$1–2~Myr. Furthermore, the age spread of the PMS stars and YSOs led them to argue against a scenario where star formation in the surrounding H~\textsc{II} region was exclusively triggered by feedback from the central cluster.

These previous studies provided an important early view of star formation in this extragalactic, sub-solar metallicity environment, particularly through infrared (IR) observations with \textit{Spitzer}, which enabled the identification of embedded YSO candidates \citep[e.g.,][]{Carlson2007,Gouliermis2007}. However, the limited spatial resolution of \textit{Spitzer} prevented a direct comparison with higher resolution \textit{HST} observations, as many sources remained unresolved. %, making it difficult to accurately characterize the properties of individual YSOs \citep{Carlson2011}.

With the advent of the \textit{James Webb Space Telescope} (JWST) and its unprecedented sensitivity and spatial resolution in the near- and mid-IR, we can now probe and resolve deeply embedded populations on spatial scales comparable to \textit{HST}. Leveraging these capabilities, significant efforts have been made to characterize the faintest, low-mass young stellar populations in extragalactic environments, including young star clusters in the LMC and SMC \citep{Jones2023, Nayak2024a, Nayak2024b, Lenkic2024, Habel2024}. Together, these efforts provide a unique opportunity to trace deeply embedded protostellar systems and investigate early star formation under conditions distinct from those in the solar neighborhood. As part of these efforts, we observed NGC~602 with the JWST using the NIRCam and MIRI instruments during Cycle 1 (GO-2662, PI: P. Zeidler). 
These high-resolution observations have already led to the first extragalactic detection of brown dwarf candidates \citep{Zeidler2024} and the identification of a deeply embedded low-mass protocluster, MZS-1 \citep{Meena2025}.  
These discoveries underscore the enhanced sensitivity and angular resolution of JWST, which enables the resolution of individual sources in the previously seen blended objects \citep{Carlson2011}.

In this work, we present a detailed multi-waveband photometric analysis of NGC~602, using JWST NIRCam and MIRI observations, through which we isolate and characterize the different IR populations across the region. This paper is organized as follows: Section~2 describes the JWST observations, data reduction, and photometry. In Section~3, we identify the different stellar populations using color--magnitude and color--color analyses, estimate contamination within the YSO sample, characterize the spatial distributions of the young stellar populations, and derive present-day star formation rates. In Section~4, we discuss the implications for recent and ongoing star formation in NGC~602 and compare the observed trends with those seen in other young star-forming regions in the local Universe. Finally, Section~5 summarizes our main results and conclusions.

\section{Data} \label{sec:data}

\subsection{Observations} \label{subsec:obs}

%Figure 1: MIRI color image
%%%%%%%%%%%%%%%%%%%%%%%%%%%%%%%%%%%%%%%%%%%%%%%
\begin{figure*}[ht!]
\centering
\includegraphics[width=\textwidth]{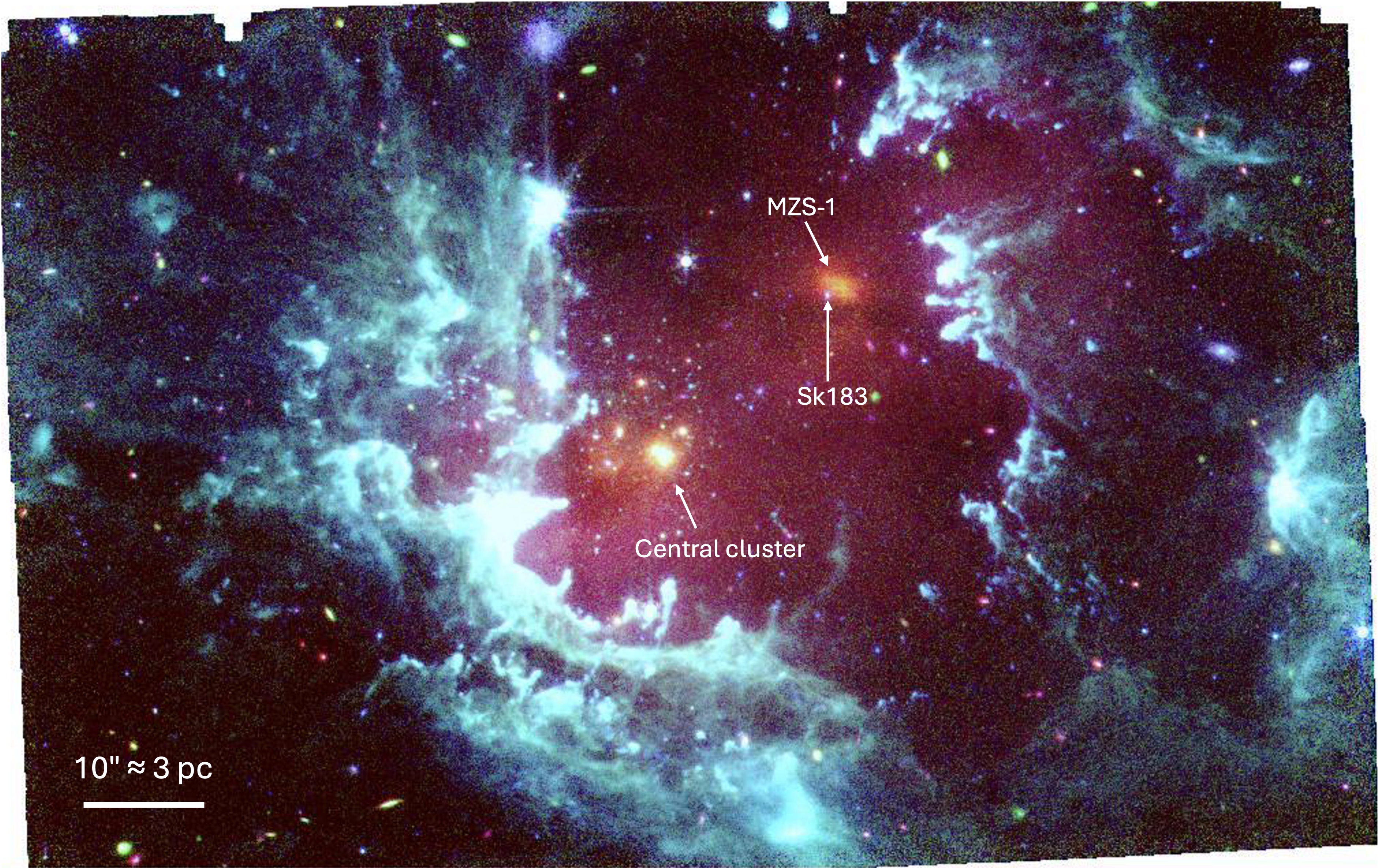}
\caption{Three-color JWST/MIRI composite image ($\approx$1.2\arcmin $\times$ 1.9\arcmin) of NGC~602 constructed using the F770W (blue), F1130W (green), and F1500W (red) filters.  North is up and east is to the left. 1\arcsec~correspond to $\approx$ 0.3 pc at the SMC distance of 61 kpc. The central stellar cluster, which ionizes the surrounding H~\textsc{II} region, is visible as a compact yellow source, while red dust-enshrouded objects are more prominent. The F770W and F1130W bands trace the 7.7 and 11.3 \micron~PAH emission features, highlighting dust ridges and photodissociation regions surrounding the cluster. The F1500W band traces warm dust emission from more embedded structures. Several compact bright sources along the dust ridges and pillar-like structures corresponds to YSOs, while a number of red and green, elongated sources distributed across the field are likely background galaxies. The protocluster MZS-1 \citep{Meena2025} is clearly visible in the F1500W NW of the central cluster, above the large dust filament. The control field is outside the footprint of this image and is located at RA= 22.8907, DEC = -73.5877.} %although individual stars are less resolved than in \textit{HST}-ACS V and I band images \cite{Nota2004,Cignoni2009} and NIRCam image \cite{Zeidler2024} images due to the lower angular resolution of MIRI.
\label{fig:miri_color}
\end{figure*}
%%%%%%%%%%%%%%%%%%%%%%%%%%%%%%%%%%%%%%%%%%%%%%

We obtained imaging of NGC~602 using the Near Infrared Camera (NIRCam) on April 24, 2023 and the Mid-Infrared Instrument (MIRI) on July 20, 2023, for the JWST cycle-1 observing program: GO-2662 \citep{Zeidler2021}.%(P.I.: P. Zeidler, \citealp{Zeidler2021}). 

The NIRCam observations utilized four medium and four wide-band filters: F115W, F140M, F150W, F210M, F277W, F335M, F356W, and F480M. NIRCam mapped a 3 $\times$ 5.8 arcminute$^{2}$ area of which $\sim$2/3 is covered by NGC~602 and its surrounding gas and dust cloud. The rest of the NIRCam mosaic extends further to the Eastern part of the H~\textsc{II} region, which is used as the control field (CF) outside the cluster region. We substituted the primary dithers with a specially designed 2 $\times$ 2 mosaic, with which we reached a total exposure time of 1288.4 s per filter in the cluster center. The observations were comprised of 12 individual exposures using one integration with five groups and the BRIGHT2 readout pattern, resulting in a single integration exposure time of 107.37 s. For all filters, we applied a standard 3-POINT subpixel dither pattern to optimally sample the point-spread function (PSF) and to mitigate cosmic rays.%  
%The cluster center, where the maximum depth is needed, was observed with 9 exposures (3 primary exposures × 3 sub-pixel dithers, 966.31 s total exposure time). The gas and dust rims were observed with 6 exposures (2 primary exposures × 3 sub-pixel dithers, 644.21 s total exposure time). The outermost regions (corners) were observed with 3 exposures (3 sub-pixel dithers, 322.1 s total exposure time). %Confirm with Peter, talk abouut what was used a background observations

For the MIRI observations, we used the filters F770W, F1000W, F1130W, F1500W, and F2550W covering the cluster and its H~\textsc{II} region within 1.2 $\times$ 1.9 arcminute$^{2}$ area. A dedicated background region (RA= 22.8907, DEC = -73.5877) was observed in each filter to ensure sky subtraction and to be used as the CF for MIRI observations. Each observation was obtained using a 4-point dither pattern using FASTR1 readout pattern. A 2~$\times$~2 mosaic was used for the cluster observation, CF was covered with a single pointing. Exposure times for F770W, F1000W, and F1500W were 333.1 s per dither, with 30 groups/integration to achieve S/N~$\ge$~5. Due to the relatively narrower bandwidth of F1130W, it required 444.1~s with 40 groups, while F2550W had four integrations of 20 groups, totaling 921.1 s due to thermal noise limitation of the filter. A summary for the JWST observations is provided in Table~\ref{tab:obs}.

\setlength{\tabcolsep}{0.11in}
\begin{deluxetable*}{ccccccc}[ht!]
\tablecaption{Summary of the JWST observations of NGC~602\label{tab:obs}}
\tablehead{\colhead{Filter} & \colhead{Readout Pattern} & \colhead{Groups/Int} & \colhead{Integrations/Exp} & \colhead{Total Integrations} & \colhead{Total Dithers} & \colhead{Total Exposure Time} \\
\colhead{} & \colhead{} & \colhead{} & \colhead{} & \colhead{(s)}}
\startdata
\cutinhead{NIRCam}
F115W  & BRIGHT2 & 5 & 1 & 3 & 3 & 322.1\\
F140M  & BRIGHT2 & 5 & 1 & 3 & 3 & 322.1\\
F150W  & BRIGHT2 & 5 & 1 & 3 & 3 & 322.1\\
F210M  & BRIGHT2 & 5 & 1 & 3 & 3 & 322.1\\
F277W  & BRIGHT2 & 5 & 1 & 3 & 3 & 322.1\\
F335M  & BRIGHT2 & 5 & 1 & 3 & 3 & 322.1\\
F356W  & BRIGHT2 & 5 & 1 & 3 & 3 & 322.1\\
F480M  & BRIGHT2 & 5 & 1 & 3 & 3 & 322.1\\
\cutinhead{MIRI}
F770W  & FASTR1 & 30 & 1  & 4 & 4 & 333.1 \\
F1000W & FASTR1 & 30 & 1  & 4 & 4 & 333.1 \\
F1130W & FASTR1 & 40 & 1  & 4 & 4 & 444.1 \\
F1500W & FASTR1 & 30 & 1  & 4 & 4 & 333.1 \\
F2550W & FASTR1 & 20 & 1  & 4 & 16 & 921.1  \\
%\cutinhead{HST/ACS (archival)}
%F555W  &  &  &  &  \\
%F814W  &  &  &  &  \\
\enddata
\tablecomments{Filters are listed in order of increasing central wavelength. Total exposure times are for each dithered position}.
\end{deluxetable*}

\subsection{Data reduction} \label{subsec:reduction}
We reduced the NIRCAM data using the data reduction pipeline (v1.12.5; \citealp{Bushouse2023}, CRDS v.11.17.6, pmap 1179). \texttt{calwebb.detector1} and \texttt{calwebb.image2} were executed with standard parameters including snowball detection and masking and ``suppress\_one\_group'' set to False to attempt to recover some saturated sources. Before executing \texttt{calwebb.image3} we aligned all observations (\texttt{*\_cal.fits} files) to the Gaia DR3 reference frame \citep{GaiaCollaboration2021} using the ``The JWST \textit{HST} Alignment Tool” \citep{Rest2023}. Furthermore, we performed a \textit{1/f}-noise correction using \texttt{image1overf.py} developed by Chris Willot\footnote{https://github.com/chriswillott/jwst}. Once the solution was satisfactory, we executed \texttt{calwebb.image3} skipping the \texttt{tweakreg} step to obtain fully calibrated mosaics.

We reduced the MIRI observations using the JWST data reduction pipeline (v1.12.5; \citealp{Bushouse2023}; CRDS context jwst\_1263.pmap), executing the standard \texttt{calwebb\_detector1}, \texttt{calwebb\_image2}, and \texttt{calwebb\_image3} pipeline stages. We combined the four dedicated background exposures, taken in regions free of diffuse emission from NGC~602, and subtracted their median from each science (the cluster) exposure during the \texttt{image2} stage.

While analyzing the \texttt{detector1} products, we discovered that the measured flux counts decreased with exposure time for consecutive exposures covering the same sky region within a given MIRI tile/pointing. This behavior would have led to over-subtraction of the sky background in those exposures. To correct this, we measured the flux offsets for each exposure using a common, relatively empty region on the sky in the FoV of each separate pointing. We then adjusted the corresponding \textit{.rate} files (outputs of the \textit{detector1} stage) by applying the measured flux offsets before subtracting the combined background image. This effect was present in all MIRI filters, therefore we applied this correction to all MIRI observations. A detailed description of this correction procedure is provided in the Appendix (section~\ref{sec:apendix}).

After these corrections, we aligned the F770W images to the NIRCam photometric catalog of \citet{Zeidler2024} using the \texttt{tweakreg} step in the \texttt{image3} pipeline, and combined all exposures into the final mosaics. For the remaining MIRI filters, we performed relative alignment in order of increasing wavelength, using the brightest common sources ($mag_{AB} < 23$) from the previously aligned filter as the reference catalog for the next alignment step.

\subsection{Photometry and Source Catalog} \label{subsec:phot}

\setlength{\tabcolsep}{0.11in}
\begin{deluxetable*} {cccccccccc}[ht!]
\caption{STARBUGII Parameters Used for NIRCam Source Detection and PSF Photometry}\label{tab:SB_params_nircam}
\tablehead{\colhead{Parameter} &
\colhead{F115W} & \colhead{F140M} & \colhead{F150W} & \colhead{F210M} & \colhead{F277W} & \colhead{F335M} & \colhead{F356W}
& \colhead{F480M}}
\startdata
\texttt{SIGSKY} & 3.0 & 3.0 & 3.0 & 2.3 & 2.3 & 2.5 & 3.0 & 2.0\\
\texttt{SIGSRC} & 3.5 & 4.0 & 4.5 & 4.0 & 3.0 & 2.5 & 2.6 & 3.0 \\
\texttt{APPHOT\_R} & 1.5 & 1.5 & 1.5 & 1.5 & 1.5 & 1.5 & 1.5 & 1.5 \\
\texttt{SKY\_RIN} & 3 & 3 & 3 & 3 & 3 & 3 & 3 & 3 \\
\texttt{SKY\_ROUT} & 4.5 & 4.5 & 4.5 &  4.5 & 4.5 & 4.5 & 4.5 &  4.5\\
\texttt{MAX\_XYDEV} & 3p & 3p & 3p & 3p & 2p & 2p & 2p & 2p\\
\texttt{MATCH\_THRESH} & 0.15 & 0.15 & 0.15 & 0.15 & 0.15 & 0.15 & 0.15 & 0.15\\
\texttt{NEXP\_THRESH} & 2 & 2 & 2 & 2 & 2 & 2 & 2 & 2\\
\enddata
\end{deluxetable*}
%%%%%%%%%%%%%%%%%%%%%%%%%%%%%%%%%%%%%%%%%%%%%%%%%%%%%%%%%%%%%%%%%

\setlength{\tabcolsep}{0.11in}
\begin{deluxetable*} {cccccc}[ht!]
\caption{STARBUGII Parameters Used for MIRI Source Detection and PSF Photometry}\label{tab:SB_params_miri}
\tablehead{\colhead{Parameter} & \colhead{F770W} & \colhead{F1000W} & \colhead{F1130W} & \colhead{F1500W} & \colhead{F2550W} }
\startdata
%DETECTETION
\texttt{SIGSKY} & 1.5 & 1.8 & 1.6 & 2.1 & 2.3 \\
\texttt{SIGSRC} & 2.0 & 2.8 & 3.5 & 3.2 & 4.0 \\
%\texttt{SHARP\_LO} & & & & &  \\
%\texttt{SHARP\_HI} & & & & &  \\
%\texttt{ROUND1\_HI} & & & & &  \\
%\texttt{ROUND2\_HI} & & & & &  \\
%SMOOTH_LO
%APERTURE PHOTOMOETRY
\texttt{APPHOT\_R} & 2.5 & 3.1 & 3.2  & 3.5 & 4.5 \\
\texttt{SKY\_RIN} & 3.5 & 3.5 & 3.9 & 3.9 &  5.0 \\
\texttt{SKY\_ROUT} & 5.0 & 5.0 & 5.0 & 5.0 & 6.0 \\
%PHOTOMETRY
\texttt{MAX\_XYDEV} & 3p & 3p & 3p & 3p & 3p \\
%CATALOGUE MATCHING
%\texttt{MATCH\_THRESH} & 0.2\arcsec & 0.2\arcsec & 0.2\arcsec & 0.2\arcsec &  0.2\arcsec\\ % REMOVED (Dec 2026): MIRI catalogs no longer matched with starbug2-match
\texttt{NEXP\_THRESH} & 2 & 2 & 2 & 2 & 2\\
\hline
\enddata
%\tablecomments{}
\end{deluxetable*}
%%%%%%%%%%%%%%%%%%%%%%%%%%%%%%%%%%%%%%%%%%%%%%%%%%%%%%%%%%%%%%%%%

We performed photometry on both NIRCAM and MIRI observations using Starbug II \citep{Nally2023}, which is a Python-based photometric analysis tool to provide accurate source extraction in complex and crowded regions with diffuse emission, utilizing core functions from the Python PHOTUTILS \citep{larry_bradley_2024_13989456} package. The details of NIRCAM photometry are provided in \cite{Zeidler2024}.

For the MIRI photometry, we first performed source detection using \texttt{starbug2 --detect} on the final mosaics of each filter produced in the Stage~3 image–reduction process. In this step, \texttt{starbug} identifies the positions and brightnesses of point-like sources in the aligned mosaic image. Our primary goal was to detect the faintest possible sources embedded within complex and spatially varying diffuse dust emission. In such environments, deeply embedded stars can be substantially fainter than the brightest dust emission peaks, complicating source detection. To maximize the completeness of the initial source detection, we adopted relatively low values for the detection thresholds 
\texttt{SIG\_SKY} and \texttt{SIG\_SRC}, increasing sensitivity to faint sources at the expense of introducing contamination from spurious detections, which were later removed using photometric quality cuts.

Following source detection, \texttt{starbug} automatically performs aperture photometry on all detected sources using the \texttt{--apphot} option. For the aperture photometry, we varied the aperture radius (\texttt{APPHOT\_R}) and the sky annulus parameters (\texttt{sky\_rin} and \texttt{sky\_rout}) for each MIRI filter. The aperture and sky annuli sizes were increased with wavelength to account for the larger PSF at longer wavelengths. This approach ensures that a consistent fraction of the source flux is captured while providing a robust estimate of the local background in regions of strong and spatially variable diffuse emission. The aperture corrections are calculated from the JWST CRDS files (jwst miri apcorr 0005.fits).

The aperture photometry step returns a catalog containing the right ascension (RA), declination (DEC), $(x,y)$ centroids, fluxes, flux uncertainties, and additional quality metrics, including sharpness, roundness1, roundness2, smoothness, magnitudes, magnitude uncertainties, and a photometric quality flag for each detected source. Since our detection strategy prioritized sensitivity, the initial catalogs contain spurious detections. Before PSF photometry, we therefore retained only sources with aperture-photometry uncertainties below 0.2\,mag in F770W, F1000W, and F1130W, 0.15\,mag in F1500W, and 0.1\,mag in F2550W. 

To account for the complex and spatially varying diffuse emission, we modeled the background with the \texttt{starbug2 --background} routine, effectively decoupling the flux contributions of point sources and diffuse nebulosity. PSF photometry was then performed on the background-subtracted image at the positions of the cleaned aperture-photometry sources using \texttt{starbug2 --psf}, with PSF models generated by \texttt{WebbPSF} \citep[version 1.5.0;][]{Perrin2015}. Both flux and centroid were free parameters, with the centroid allowed to vary within 3~pixels of its initial position.

We performed the PSF photometry iteratively. After each run, sources with a reliable fit (finite uncertainty and a starbug2 quality flag of zero) were retained, while sources with failed fits (undefined uncertainty or nonzero flag) were refitted. In the final iteration, failed fits were refitted only if they had a counterpart within 0.2\arcsec\ in the preceding filter (F480M for F770W, and the previous MIRI filter otherwise), which suppresses spurious detections. We retained sources with PSF uncertainties $\leq$0.1\,mag and a quality flag of zero in each filter; for the population classification (Section~\ref{subsec:colors}) we adopted stricter limits of $\leq$0.06\,mag in F1130W and $\leq$0.05\,mag in F1500W and F2550W. We tested additional cuts on sharpness and roundness, but they removed few sources beyond those rejected by these criteria and were not applied. Extended sources, such as resolved background galaxies, are poorly fit by the PSF model and are largely removed by the uncertainty and flag criteria; remaining unresolved galaxies are addressed statistically in Section~\ref{subsec:contamination}.

The final PSF photometric catalog for each filter contains the RA, DEC, fluxes, and flux uncertainties for each source, along with quality flags from the individual photometry steps. All parameters used in the different steps of \texttt{Starbug2} photometry are listed in Table~\ref{tab:SB_params_nircam} for NIRCam and Table~\ref{tab:SB_params_miri} for MIRI.

To combine the MIRI catalogs, we matched them one filter at a time, from F2550W to F770W, using one-to-one nearest-neighbor matching. The matching radius for each pair of filters was set to three times their measured positional scatter (0.03--0.09\arcsec\ per filter), and each source retains the position of its shortest-wavelength detection. Owing to the larger PSF at the longest wavelengths (FWHM $\approx$0.5\arcsec\ in F1500W and 0.83\arcsec\ in F2550W, compared to $\approx$0.3\arcsec\ in F770W), close sources resolved in the shorter-wavelength filters may be blended in F1500W and F2550W. Source positions and classifications therefore rely primarily on the higher-resolution F770W and F1000W photometry, and the F1500W and F2550W fluxes of sources with close neighbors should be treated with caution. Before matching, we applied the 0.1\,mag uncertainty cut to each MIRI filter, which removes faint, low signal-to-noise detections that would not pass any of our selections. Of the 25,485 detections in the five per-filter catalogs, the resulting MIRI catalog contains 4,820 sources, each detected with an uncertainty $\leq$0.1\,mag in at least one filter. 

Next, we matched this MIRI catalog one-to-one to the NIRCam catalog of \citet{Zeidler2024}, which has already been cross-matched with \textit{HST} F555W and F814W, using a radius of 0.6 times the FWHM of the MIRI filter that sets each source position ($\approx$0.16\arcsec\ for F770W) or three times the measured positional scatter, whichever is larger. Matching randomly shifted positions indicates that $\lesssim$6\% of the matches are chance alignments. The combined optical--NIR--MIR catalog thus contains 22,301 sources (19,118 HST/NIRCam sources from \citet{Zeidler2024}, 1,637 of them with MIRI counterparts, and 3,183 MIRI-only sources); the number of sources in each filter after the final uncertainty cuts is summarized in Table~\ref{tab:all_sources}.

\subsection{Completeness Check} \label{subsec:completeness}
To assess the completeness of our photometric catalog, we examined the luminosity functions constructed for each filter. The bin widths were determined using Knuth’s Rule \citep{Knuth2006}, which provides an optimal number of bins for each filter by maximizing the posterior probability of the underlying distribution. For the final selection, we applied a photometric error cut of $\le$0.1 mag across all filters except F1130W ($\le$0.06\,mag), F1500W and F2550W (error cut $\le$ 0.05 mag) prior to constructing the luminosity functions; this same criterion defines the final cleaned catalog. The completeness limit in each filter was estimated from the turnover magnitude, where the total number of source counts departs from the expected monotonic increase toward fainter magnitudes, indicating the onset of incompleteness. 

Although the \texttt{starbug2 --background} routine models the diffuse emission, its spatially variation in the cluster field can affect the detectability of faint sources, particularly in the MIRI bands. We tested this effect by comparing the photometric errors and luminosity functions of sources on faint and bright diffuse emission (Appendix~\ref{app:nebulosity}), and found no significant dependence of the photometric precision or the completeness limits on the local background. 

\begin{figure}[ht!]
\centering
\includegraphics[width=0.48\textwidth]{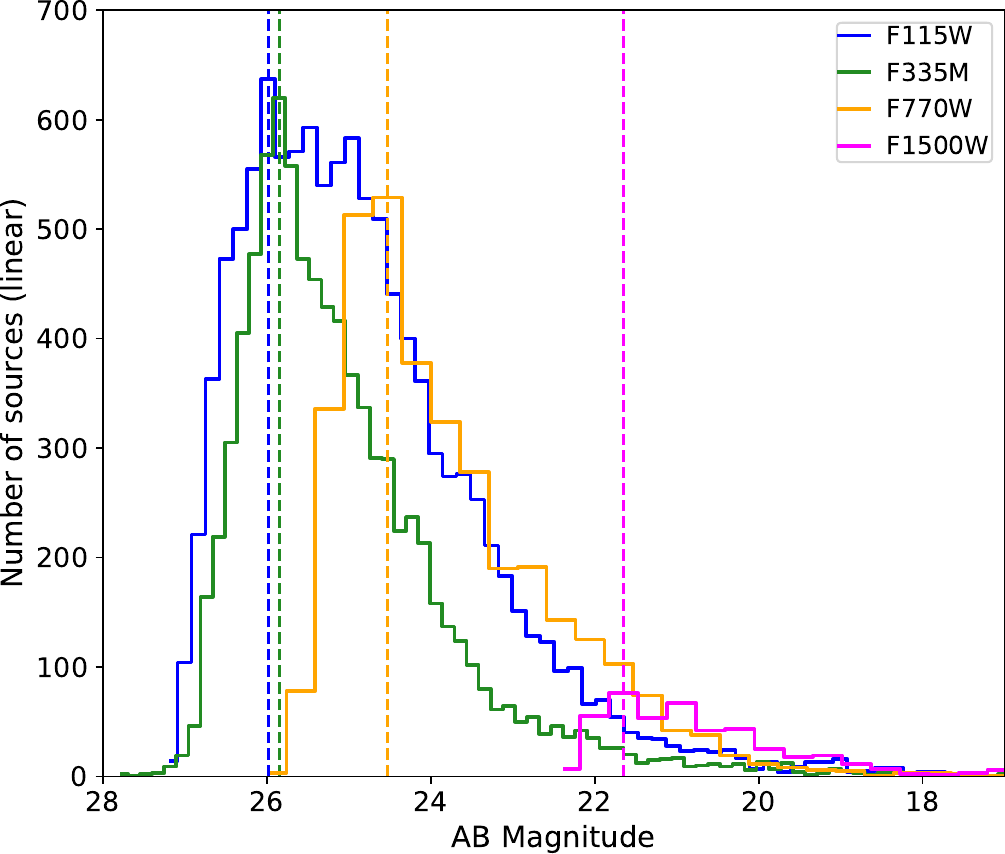}
\caption{Luminosity functions of sources detected in the F115W (blue), F335M (green), F770W (orange), and F1500W (magenta) filters. The vertical dashed lines mark the inferred completeness limits for corresponding filers.}
\label{fig:complete}
\end{figure}

Differences in the inferred completeness limits between the NIRCam and MIRI filters primarily reflect variations in angular resolution and sensitivity. In particular, the MIRI data are more strongly affected by diffuse dust emission in the region. Representative luminosity functions for the F115W, F335M, and F770W filters are shown in Figure~\ref{fig:complete}. The total number of detected sources per filter and the corresponding completeness limits are summarized in Table~\ref{tab:all_sources}.

%Figure 2: Luminosity function
%%%%%%%%%%%%%%%%%%%%%%%%%%%%%%%%%%%%%%%%%%%%%%%
%%%%%%%%%%%%%%%%%%%%%%%%%%%%%%%%%%%%%%%%%%%%%%

\setlength{\tabcolsep}{0.11in}
\begin{deluxetable}{ccc}[ht!]
\caption{Final number of sources detected in each filter.}\label{tab:all_sources}
\tablehead{
\colhead{Filter} & \colhead{Source counts} & \colhead{Completeness (mag$_{AB}$)}
}
\startdata
% HST Filters (optional)
%F555W  &  \\  
%F814W  &  \\ 
% NIRCam Filters  
F115W  &  11163 & 25.98  \\   
F140M  &  9522 & 25.02  \\  
F150W  &  13088 & 26.07  \\ 
F210M  &  8790 & 25.17  \\  
F277W  &  12505 & 26.08  \\   
F335M  &  8419 & 25.85  \\   
F356W  &  11055 & 26.34  \\   
F480M  &  3349 & 25.07  \\   
% MIRI Filters
F770W  &  3407 & 24.53  \\   
F1000W &  1759 & 23.67  \\  
F1130W &  990 & 22.25  \\   
F1500W &  443 & 21.65  \\   
F2550W &  180 & 18.88  \\   
\enddata
\tablecomments{Numbers correspond to sources in the final cleaned catalog after aperture and PSF photometry (including a photometric error) and cross-matching across all available filters. Only sources with photometric error $\le$ 0.1 mag (0.06 for F1130W and} 0.05 for F1500W and F2550W) are included.
\end{deluxetable}
%%%%%%%%%%%%%%%%%%%%%%%%%%%%%%%%%%%%%%%%%%%%%%%%%%%%%%%%%%%%%%%%%

\section{Analysis and Observational Results} \label{sec:analysis}

\subsection{Population Identification} \label{subsec:colors}

%%%%%%%%%%%%%%%%%%%%%%%%%%%%%%%%%%%%%%%%%%%%%%%
\begin{figure*}[ht!]
\centering
\includegraphics[width=\textwidth]{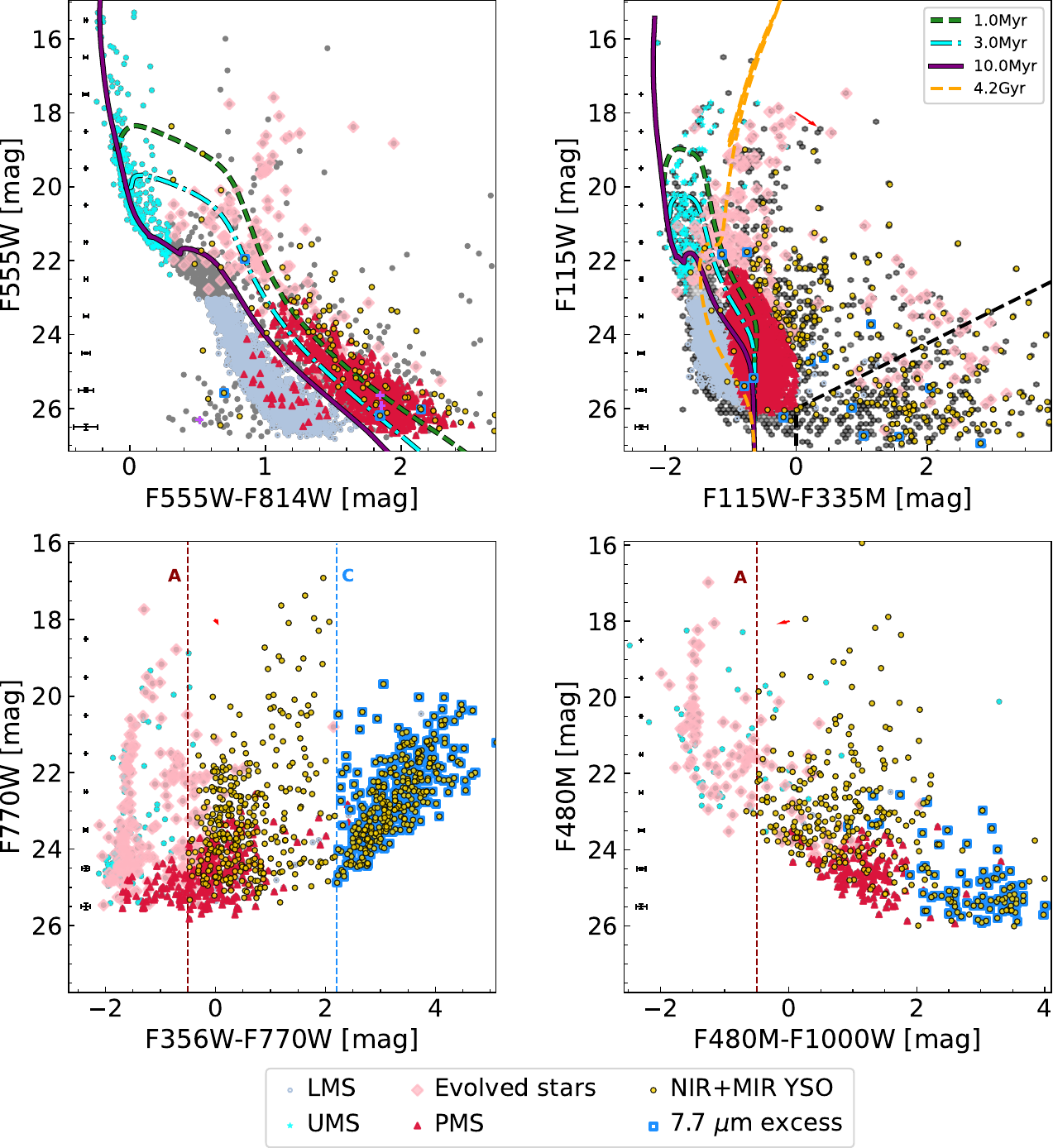}
\caption{NGC~602 CMDs constructed from HST and JWST photometry. Top left: HST optical CMD (F555W–F814W). Top right: JWST NIRCam CMD (F115W–F335M). Theoretical isochrones for 1, 3, and 10 Myr are overplotted in both panels. Bottom: CMDs combining NIRCam and MIRI filters.
Stellar populations are classified as follows: UMS (cyan stars) and LMS (lavender circles) identified from the HST optical CMD; candidate PMS (red upward triangles) from \cite{Zeidler2024} based on NIRCam photometry. In the lower-left panel, the dark red dashed line marks the selection boundary for evolved stars (pink diamonds), while the blue dashed line shows the 7.7\micron-excess cut. Sources lying between these two populations (except the candidate PMS) represent the candidate YSOs detected in both NIRCam and MIRI (NIR+MIR YSOs, gold circles). The black dashed region in NIRCam CMD (upper right) denotes sources previously classified as galaxies by \cite{Zeidler2024}, which are reclassified in this work using MIRI data. 
Gray sources in upper left panel occupy the overlapping regions for the MS turnoff and the PMS–MS transition (turn-on), therefore left unclassified. Gray hexagons in the upper-right panel are sources unclassified in the NIRCam CMD.
The red arrow shows the reddening vector for $A_V = 1$. All magnitudes are in the AB system. Black error bars on the left of each panel show the median photometric uncertainties in 1 mag bins.}
\label{fig:cmd_nircam_miri}
\end{figure*}
%%%%%%%%%%%%%%%%%%%%%%%%%%%%%%%%%%%%%%%%%%%%%%

%Figure 4:  F770W-F1130W;  F1000W-F1500W;  F1000W-F2550W;for cluster and for control field
%%%%%%%%%%%%%%%%%%%%%%%%%%%%%%%%%%%%%%%%%%%%%%%
\begin{figure*}[ht!]
\centering
\includegraphics[width=\textwidth]{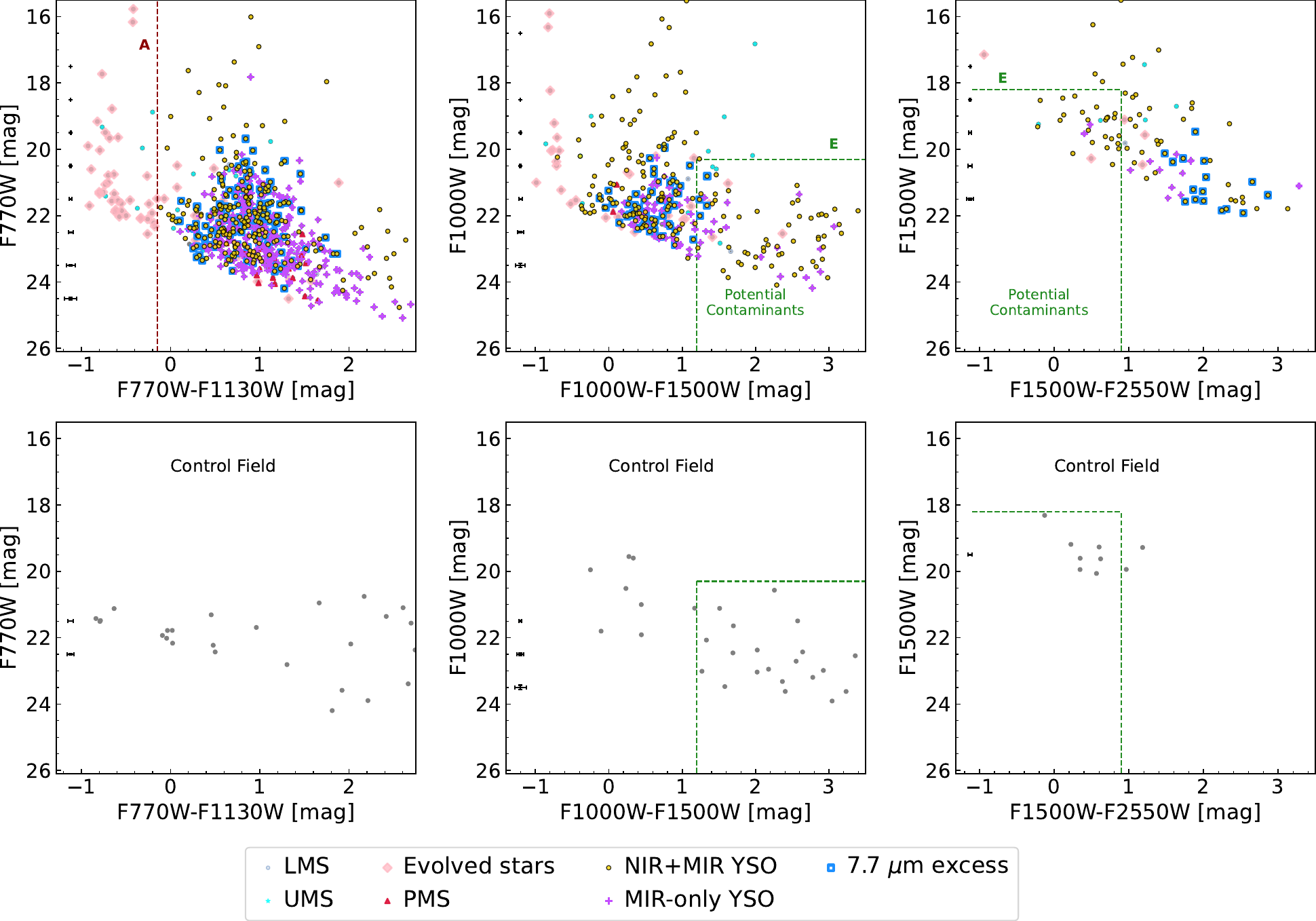}
\caption{CMDs constructed from combinations of MIRI filters for NGC~602 (upper panels) and the control field (CF; lower panels). Source classifications follow the same scheme as in Figure~\ref{fig:cmd_nircam_miri}, as indicated in the legend. Candidate YSOs identified exclusively in the MIRI bands (MIR-only) are highlighted as purple plus symbols (+). The CF CMDs provide an empirical upper limit on background contamination, as discussed in Section~\ref{subsec:contamination}.}
\label{fig:cmd_miri_only} 
\end{figure*}
%%%%%%%%%%%%%%%%%%%%%%%%%%%%%%%%%%%%%%%%%%%%%%%

To identify and characterize the IR populations in NGC~602, we used a combination of color--magnitude diagrams (CMDs) and color--color diagrams (CCDs) constructed from HST, JWST/NIRCam, and JWST/MIRI photometry. 
CMDs provide a powerful means of separating stellar populations based on source luminosity and color, whereas CCDs allow the isolation of sources with intrinsic IR excesses and the identification of different stellar evolutionary stages without prior knowledge of their distances, while also helping distinguish potential background contaminants.

We adopt a stepwise approach, in which we first use the previously identified HST and JWST-NIRCam populations to isolate the more evolved stellar populations. We then employ JWST NIRCam and MIRI CMDs and CCDs to characterize the youngest and most deeply embedded sources. Below, we describe the observational characteristics and physical interpretation of each population. The color selection criteria used to identify each population are summarized in Table~\ref{tab:populations}.

%UMS and LMS
\subsubsection{Upper Main Sequence}\label{subsec:ums}
The upper main sequence (UMS) population has previously been identified in HST optical studies of NGC~602 \citealp{Carlson2007,Cignoni2009, Gouliermis2012}. In the HST optical CMD, UMS stars form a well-defined blue sequence corresponding to the most massive and least extincted stellar population. Following the selection criteria established in these studies, we isolate the UMS population in our source catalog using the $F555W - F814W$ CMD, shown in the upper left panel of Figure~\ref{fig:cmd_nircam_miri}, where the UMS stars are marked as cyan star symbols. We then cross-identify these sources in our NIRCam and MIRI catalogs and trace their locations across the corresponding CMDs using the same symbols.

\subsubsection{SMC field}\label{subsec:smcfield}
%LMS and Evolved stars
The lower main sequence (LMS) population is identified in the HST optical CMD as the dense stellar sequence extending toward fainter regime ($F555W > 23$ mag) below the UMS population. %where they are clearly separated from the younger candidate PMS (cPMS) population. 
Guided by the selection criteria established by earlier optical studies of NGC~602 \citep[e.g.,][]{Cignoni2009,Gouliermis2012}, we isolate the LMS population in the HST $F555W - F814W$ CMD and trace these sources across the corresponding NIRCam and MIRI CMDs and CCDs. Many of these sources also include low-mass older SMC field population, as indicated by their alignment with the $\sim$4.2 Gyr isochrone (see upper right panel of Figure~\ref{fig:cmd_nircam_miri}).

To identify the evolved field population, we follow the population mapping of \cite{Nally2024} for star cluster NGC~346 using combined NIRCam–MIRI CMDs and CCDs. NGC 346 has a much richer stellar population, which allows these sequences to be traced more clearly than in NGC 602. This evolved population is primarily composed of red giant branch (RGB), red clump (RC), asymptotic giant branch (AGB), and red supergiant (RSG) stars, with additional contamination from background galaxies. Since the primary focus of this work is the young and embedded cluster population, we do not attempt a detailed sub-classification of the evolved sources. Instead, we apply a series of targeted color cuts to globally separate evolved stellar populations from candidate YSOs and embedded sources. Hereafter, we refer to these selection boundaries (shown as vertical red dashed lines in the NIRCam--MIRI CMDs in the lower panels of Figure~\ref{fig:cmd_nircam_miri} and in the $F770W-F1130W$ CMD in Figure~\ref{fig:cmd_miri_only}) collectively as the `Selection A' (see Table~\ref{tab:populations}) or color-cut `A'.

The $F356W - F770W$ color provides an effective discriminator between near-IR stellar continuum emission and sources with moderate mid-IR excesses. At 3.56\micron, F356W samples the Rayleigh--Jeans tail of the stellar SED for photosphere-dominated stars, which therefore occupy a narrow, nearly vertical sequence in this color space. In contrast, sources with circumstellar dust, including YSO candidates, extend toward significantly redder colors due to excess dust emission. This filter combination is analogous to the \textit{Spitzer}/IRAC [3.6]--[8.0] color widely used for YSO identification in the SMC and LMC \citep{Whitney2008,Sewilo2013,Jones2017}, and has similarly been adopted as a primary IR color discriminator in recent JWST studies \citep{Lenkic2024,Habel2024}.

Similarly, the $F480M - F1000W$ color probes a longer wavelength baseline and is sensitive to warm dust emission. At 4.8\micron, F480M primarily samples stellar continuum emission, while F1000W traces the broad 9.7\micron~silicate absorption/emission feature , which is seen in dusty and embedded YSOs \citep{Bowey2003,Habel2025} as well as in oxygen-rich AGB stars and RSGs. This combination therefore enhances the separation between photosphere-dominated stars and sources with substantial circumstellar dust emission.
 
Finally, the $F770W - F1130W$ color is sensitive to PAH-rich and warm dust environments. While evolved stars with dusty envelopes can exhibit moderately red colors in this space, stronger excesses are more commonly associated with embedded YSOs and compact star-forming regions where PAH emission becomes prominent. This color combination is therefore useful for identifying dusty and PAH-emitting sources, while some contamination from dusty evolved stars and unresolved background galaxies can be expected.

Although the evolved stellar population forms a relatively well-defined blue sequence in the NIRCam--MIRI CMDs (see Figure~\ref{fig:cmd_miri_only}), a spread toward slightly redder colors from this vertical branch is also present. Because these colors trace dust emission rather than evolutionary stage, this overlap region likely contains a mixture of dusty evolved stars (carbon- and oxygen-rich AGB stars and RSGs), reddened field stars, unresolved background galaxies, and a smaller number of genuine YSO candidates, making a clean separation non-trivial. Dusty AGB stars and RSGs are, however, generally brighter than the YSO population in the near-IR, lying above the tip of the RGB, and occupy distinct loci in MIRI CMDs \citep{Nally2024}. To define approximate boundaries between the evolved star populations and IR excess sources (candidate YSOs), we use the distribution of previously identified UMS and low-mass PMS sources \citep[e.g.,][]{Zeidler2024} as guides to the stellar loci in the CMDs. Remaining field contaminants are accounted for statistically in Section~\ref{subsec:contamination}.

By combining all three NIRCam--MIRI color spaces, we maximize sensitivity to the diverse IR source populations present across the field and improve the identification of embedded and IR-excess YSOs over a broad range of evolutionary stages. However, this approach also increases contamination from unresolved background galaxies and dusty field populations, particularly at fainter magnitudes and in the low-mass regime. We attempt to systematically decontaminate the YSO sample in \S~\ref{subsec:contamination}.

\subsubsection{Pre-Main Sequence}\label{subsec:pms}
Using NIRCam CMDs in combination  with stellar isochrones and evolutionary tracks from the MESA/MIST models \citep{Dotter2016, Choi2016}, and the BHAC15 models \citep{Baraffe2015}, \citet{Zeidler2024} isolated the 4.2~Gyr SMC field population and identified the candidate PMS stars, YSOs, and brown dwarfs in NGC~602. In particular, the SMC field population and PMS population were consistent with earlier optical and IR classifications using \textit{HST} and \textit{Spitzer} observations \citep{Cignoni2009, Carlson2011}.  We adopt the candidate PMS and YSO populations from \citet{Zeidler2024} as a baseline and use them to guide our YSO identification, extending this analysis through the inclusion of MIRI observations. The SEDs of the PMS stars are dominated by stellar photospheric emission, resulting in peak emission in the near-IR. These sources are readily detected in HST optical observations while exhibiting minimal mid-IR excess. Consequently, the PMS population identified by \citet{Zeidler2024} is highly robust, and we therefore import these sources directly in this work without modification. On the contrary, most YSOs are more deeply embedded and exhibit rising SEDs toward longer wavelengths, making mid-IR data essential for their reliable detection and characterization.

In the NIRCam--MIRI CCDs (Figure~\ref{fig:ccds_nircam_miri}), the PMS population forms a distinct locus, most clearly seen in the $F277W - F356W$ versus $F356W - F1000W$ plane, where these sources occupy slightly redder colors than the relatively older stellar populations (UMS and Evolved stars). This displacement is consistent with the presence of warm circumstellar material, likely associated with active accretion disks and/or remnant dust settling within the inner circumstellar environment. However, these PMS sources remain significantly bluer than the strongly embedded and 7.7\micron~excess YSO populations discussed below, supporting their interpretation as relatively evolved, disk-bearing Class II YSOs and/or weak-disk to diskless Class III-like objects \citep[e.g.,][]{Lada1987,Greene1994,Evans2009}.

\subsubsection{Young Stellar Objects}\label{subsec:yso}
After isolating the populations classified above (i.e., UMS, SMC field population, and candidate PMS), we examine the remaining sources for signatures of IR excess and potential YSOs. We classify the YSO population based on their nature of detection across different wavebands, which likely reflects the emission mechanisms of their circumstellar disks and/or  envelopes and provides insight into their evolutionary stages. Using a combination of NIRCam and MIRI CMDs and CCDs, we identify the following YSO populations in the NGC~602 field.

\begin{figure*}[ht!]
\centering
\includegraphics[width=\textwidth]{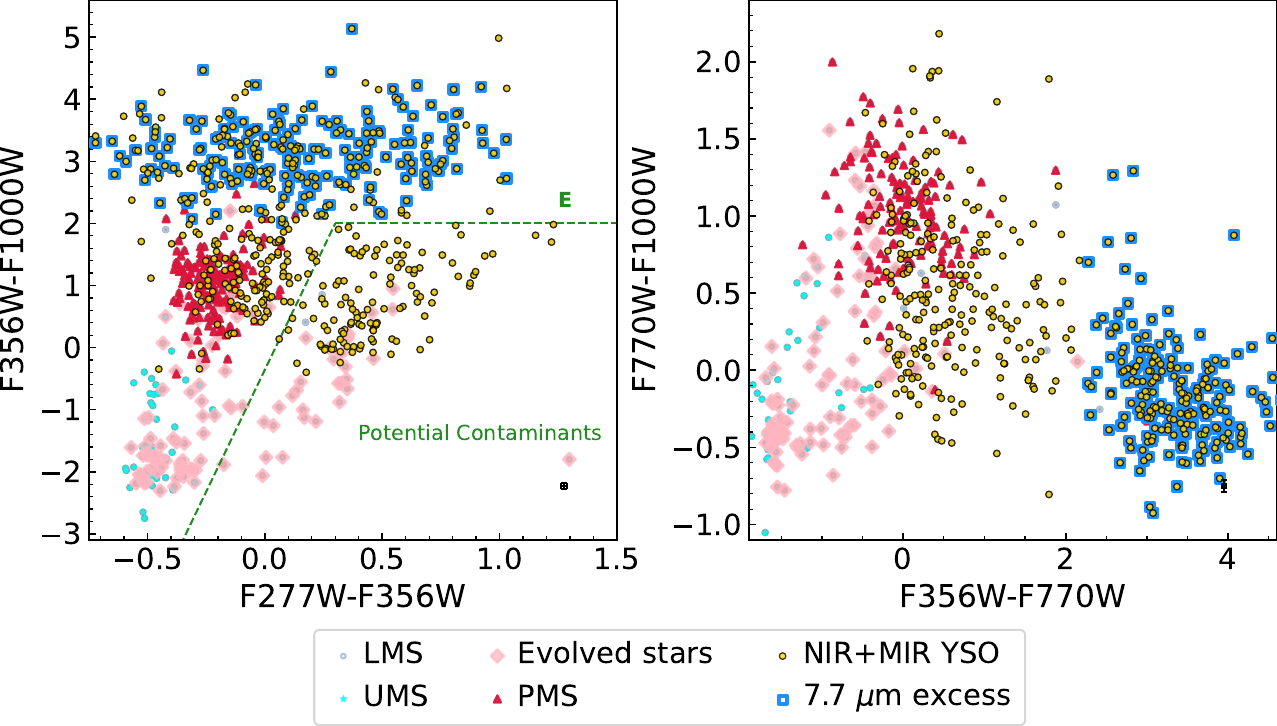}
\caption{CCDs of NGC~602 using JWST NIRCam and MIRI photometry. Left: $F277W - F356W$ vs.\ $F356W - F1000W$, highlighting the bifurcation of the evolved stellar populations and NIR+MIR YSO candidates. Green dashed lines indicate the adopted boundaries used to separate potential contaminants from bona-fide cluster members. Right: $F356W - F770W$ vs.\ $F770W - F1000W$, highlighting the 7.7\micron-excess YSO population. Symbols follow the same classification scheme as in the CMDs (see legend). The crosses in the lower right of each panel shows the median photometric uncertainty in each color.}
\label{fig:ccds_nircam_miri}
\end{figure*}

\begin{figure*}[ht!]
\centering
\includegraphics[width=\textwidth]{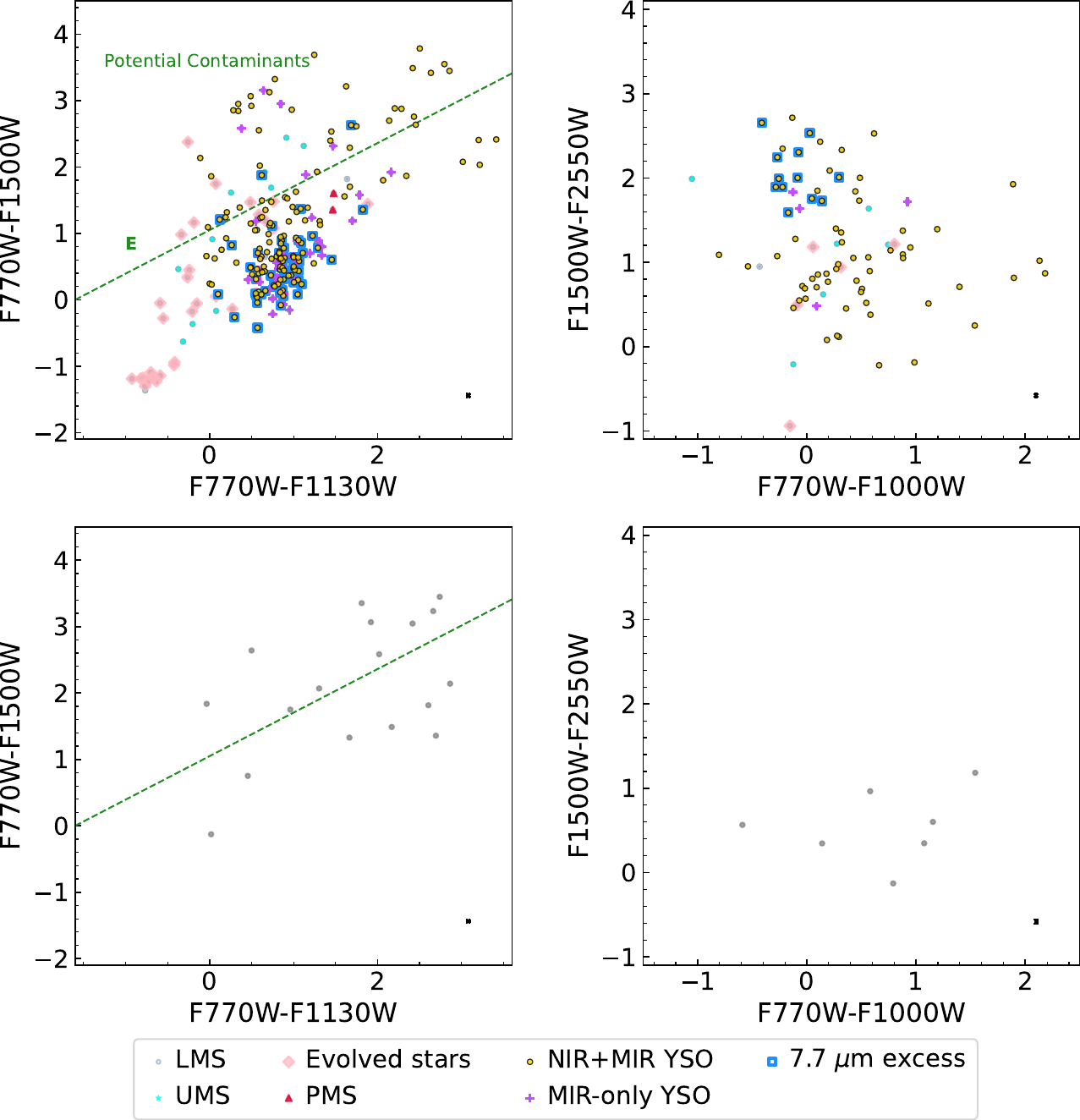}
\caption{CCDs of the NGC~602 cluster field (upper panel) and the CF (lower panel) using MIRI filter combinations. Left: $F770W - F1130W$ versus $F770W - F1500W$, showing where deeply embedded YSOs (MIR-only) and (7.7\micron-excess) co-locate in color space, clearly separated from the bluer evolved stars. The black dashed lines in both the cluster and CF diagrams mark the empirical boundaries above which non-cluster contamination becomes dominant.
Right: $F770W - F1000W$ versus $F1500W - F2550W$, highlighting the most robust YSO candidates with minimal contamination in the regime $F1500W - F2550W > 1$, corresponding to a rising mid-IR SED characteristic of embedded sources.}
\label{fig:ccds_mirionly}
\end{figure*}

%\paragraph{Transitioning YSOs (NIRCam+MIRI):}
\paragraph{NIRCam+MIRI detected YSOs:}
We classify sources as candidate Near-IR+Mid-IR (NIR+MIR) YSOs if these are detected in at least two NIRCam bands and one MIRI band and lie redward of color cut `A' (isolating the evolved stars). This criteria is defined as `Selection B' in the Table~\ref{tab:populations}. A small number of sources detected in MIRI and in only one NIRCam filter satisfy neither this selection nor Selection~D below and are left unclassified (gray points in Figures~\ref{fig:cmd_miri_only}--\ref{fig:ccds_mirionly}). The requirement of multiple NIRCam detections reduces contamination from spurious sources and ensures a reliable association with a stellar photospheric component. Compared to the PMS population identified by \citet{Zeidler2024}, these sources exhibit systematically redder colors and stronger emission at longer wavelengths, indicating a larger contribution from warm circumstellar dust. This suggests that they represent a less evolved and more IR-active YSO population, bridging the gap between the near-IR–dominated PMS sources and the more deeply embedded mid-IR bright objects. Their properties are therefore consistent with disk-bearing YSOs with enhanced circumstellar emission, likely spanning late Class~I to Class~II (Classical T-Tauri) evolutionary stages \citep[e.g.,][]{Lada1987,Greene1994,Evans2009}. These sources possess both a reddened stellar component and a significant IR excess, representing a transition where a circumstellar disk is present but the primary envelope has begun to clear. We mark these objects as gold circles in Figure~\ref{fig:cmd_nircam_miri}.

The CCDs further support this classification. In NIRCam--MIRI color space, these sources largely occupy a similar region to the PMS population, closely following the stellar locus defined by the UMS and evolved star populations, which predominantly cluster at colors below zero with only a small scatter toward redder values likely due to extinction and photometric uncertainties near the detection limits. However, the NIR+MIR YSO candidates exhibit a systematic, albeit modest, extension toward redder $F277W - F356W$ and $F356W - F1000W$ colors (Figure~\ref{fig:ccds_nircam_miri}). This behavior suggests that they represent a continuation of the PMS population toward more IR-dominant stages, with increased contributions from warm circumstellar dust and stronger emission at longer wavelengths, consistent with a slightly less evolved and more disk-dominated YSO population relative to the \cite{Zeidler2024} PMS sample.

We note that, while some contamination from faint background galaxies and dusty evolved stars inevitably persists at this stage, our combined CMD and CCD color cuts provide an optimized baseline sample of these candidate YSOs. We address and further filter out these remaining extragalactic interlopers in Section~\ref{subsec:contamination} using MIRI color distributions and comparison with the background field population.

\paragraph{7.7\micron~excess YSOs:}
Within the NIR+MIR detected candidate YSO sample, we identify a distinct subset of sources exhibiting strong mid-IR (particularly at 7.7\micron) excesses in the MIRI bands relative to NIRCam. These objects form a coherent locus across multiple CMDs, most prominently in the $F356W - F770W$ plane (`Selection C'; the corresponding color-cut is shown as a blue dashed line in the lower-left panel of Figure~\ref{fig:cmd_nircam_miri}). We interpret these sources as dust-rich YSOs with excess emission in the 7.7\micron~band, likely tracing PAH features arising from irradiated circumstellar disk surfaces and/or the surrounding natal envelope walls. This interpretation is strongly supported by the CCDs (Figure~\ref{fig:ccds_nircam_miri}). In particular, the $F356W - F770W$ versus $F770W - F1000W$ diagram reveals a distinct branch of sources with elevated $F770W$ emission relative to the adjacent bands. This behavior is consistent with PAH-dominated emission and warm small-grain dust in the vicinity of embedded or actively accreting YSOs, where UV photons from the central source likely excite PAH molecules and produce enhanced emission in the F770W band. 

Although diffuse emission was modeled using the \texttt{starbug2 --background} step before PSF fitting, residual nebular 7.7\micron~emission may still contaminate the F770W photometry, making it difficult to fully separate the emission of individual YSOs from that of the surrounding nebula. To assess its impact on the identification of true 7.7\micron~excess YSOs, we compared them with a control sample of YSOs detected in F770W without the excess, as a function of the local background brightness (Figure~\ref{fig:PAH77_nebulosity}). The 7.7\micron-excess YSOs are found across the full range of background emission, including regions of faint nebulosity, but they are preferentially located in brighter regions. The median $F356W - F770W$ color of both samples increases toward brighter backgrounds, which may reflect residual contamination, intrinsic differences between sources in different environments, or both. We therefore cannot rule out that some of the 7.7\micron-excess, particularly for sources close to the selection threshold in the brightest regions, are affected by nebular contamination. A detailed analysis is presented in Appendix~\ref{app:pah77}.

\paragraph{MIR-Only YSOs:}
We identify a distinct population of sources detected in at least two MIRI bands but not detected in any NIRCam filter (denoted as purple plus symbols in Figure~\ref{fig:cmd_miri_only}; `Selection D' in Table~\ref{tab:populations}). Their non-detection at near-IR and shorter wavelengths suggests strong circumstellar extinction, consistent with dense, infalling envelopes that heavily obscure the central protostellar source. Consequently, we classify these mid-IR (MIR)-only sources as candidate Class 0/I protostars, likely representing the youngest evolutionary phase in the cluster. In the CMDs using MIRI filters, these sources are most prominent in the $F770W - F1130W$ and $F1000W - F1500W$ color spaces (see Figure~\ref{fig:cmd_miri_only}).
Of the 627 MIR-only candidates (after removing potential contaminants; Section~\ref{subsec:contamination}), 90 ($\sim$14\%) are detected at 15 and/or 25\,\micron, tracing warm-dust continuum emission; the non-detection of most candidates in F2550W is expected given its shallower depth (completeness limit of 18.9\,mag; Table~\ref{tab:all_sources}). The remaining candidates are detected only in the 7.7--11.3\,\micron\ bands, which along the bright ridges are dominated by PAH emission. Visual inspection of multiband cutouts (Figure~\ref{fig:mironly_cutouts}; Appendix~\ref{app:cutouts}) shows that, while some candidates appear as compact sources with rising mid-IR SEDs, a substantial fraction coincide with PAH-bright filaments and compact nebular structures and may not be protostars. The cutouts also show that some candidates have faint NIRCam emission that was not extracted in the NIRCam catalog as point sources, likely due to the surrounding nebulosity. In addition, $\sim$18 candidates lie within 0.3\arcsec\ of NIR+MIR YSOs and may be duplicate entries of the same sources in the MIRI catalog, and 12 candidates lie within 2\arcsec\ of bright (F1500W $<$ 17\,mag) sources and may be affected by their PSF wings. We retain all of these as candidates, but regard the MIR-only sample, and the SFR derived from it (Section~\ref{subsec:sfr}), as an upper limit on the embedded protostellar population.

%Figure 5: Color-Color Diagrams: NIRCam+MIRI
%%%%%%%%%%%%%%%%%%%%%%%%%%%%%%%%%%%%%%%%%%%%%%%
%%%%%%%%%%%%%%%%%%%%%%%%%%%%%%%%%%%%%%%%%%%%%%

%Figure 6: Color-Color Diagrams: MIRI only
%%%%%%%%%%%%%%%%%%%%%%%%%%%%%%%%%%%%%%%%%%%%%%%
%%%%%%%%%%%%%%%%%%%%%%%%%%%%%%%%%%%%%%%%%%%%%%

\subsection{Assessing Background Field Contamination} \label{subsec:contamination}
Observations of a dedicated background field (or CF), where no active star formation is expected can provide a control sample for quantitatively assessing contamination from non-cluster sources (SMC field stars and background galaxies) within the young cluster members (PMS stars and YSOs). 

Unfortunately, in our JWST program, the NIRCam and MIRI background observations were obtained at different sky locations and therefore do not spatially overlap. As a result, the CFs cannot be combined to estimate contamination in separate YSO populations. This presents a particular challenge for the NIR+MIR candidate YSO sample, which were selected through combined NIRCam and MIRI detections (Selection B in Table~\ref{tab:populations}). An estimate of contamination within the PMS population has already been presented by \citet{Zeidler2024}, who used the NIRCam CF to derive a contamination fraction of $\sim7.2\%$ caused by extinction, or field stars and galaxies. Here, we focus instead towards constraining contamination within the total candidate YSO population detected in MIRI filters. Specifically, we leverage the MIRI CF observations to place empirical upper limits on the all of the YSOs observed in the mid-IR.

The MIRI CF was selected to be spatially separated from NGC~602 and devoid of significant star-forming activity or diffuse nebular emission (Section~\ref{subsec:obs}), while being sufficiently nearby to sample a comparable SMC field population. Given the relatively low line-of-sight extinction toward the SMC \citep{Gordon2003}, we assume foreground reddening difference between the cluster and CF regions to be negligible. The CF population is therefore expected to consist primarily of SMC field stars and background galaxies, with no significant PMS or YSO population present.

Source detection, photometry, and catalog matching in the MIRI CF were executed using the same pipelines, quality cuts, and parameter configurations applied to the cluster field. To map out the contamination across the full mid-IR wavelength regime, we compare MIRI CMDs across three distinct filter combinations: $F770W - F1130W$ versus $F770W$, $F1000W - F1500W$ versus $F1000W$, and $F1500W - F2550W$ versus $F1500W$ for both the cluster and CF (see Figure~\ref{fig:cmd_miri_only}). These combinations ensure robust coverage of the majority of mid-IR-detected sources while tracing both the PAH features (7.7 and 11.3\micron) and the rising thermal dust continuum. Since the effective field of view (FoV) of the cluster observations—comprising four dithered MIRI pointings—is $\approx$3.25 times larger than that of the single-pointing background observations, we scale the CF source counts accordingly before applying statistical comparisons. 

The contrast between the CMDs of the two fields is immediately apparent, with the CF containing significantly fewer mid-IR sources than the NGC~602 cluster (or Science) field. To quantify the level of background contamination within the total mid-IR YSO population, we selected the region of the $F770W - F1130W$ CMD that is clearly separated from the general SMC field population using one of the color cuts (labeled `A') used to define the boundary of evolved star populations as shown in Figure~\ref{fig:cmd_miri_only}. We adopt this CMD combination because it includes the majority of the detected mid-IR sources while providing a relatively clean separation between evolved stars and bona-fide YSO candidates. Comparing the number of sources within the same CMD region in the CF yields an estimated contamination fraction of $\sim$12\%\footnote{We note, that the CMD regions used for these comparisons, while strongly dominated by YSO populations as evident in Figure~\ref{fig:cmd_miri_only}, still contain a small number of sources independently identified as part of the SMC field population through our color-based analysis. The fraction of these overlapping field sources is lower than the contamination inferred from the CF comparison, suggesting that the CF-derived contamination fractions likely represent conservative upper limits rather than the true contamination level of the YSO populations.} for the overall mid-IR YSO population. 
We note that this fraction applies to sources detected in both F770W and F1130W, which comprise the majority of our mid-IR YSO candidates, rather than to any single population. Since the NIRCam and MIRI CFs do not overlap, the NIRCam-based criteria that separate the NIR+MIR YSO and MIR-only YSO populations (Table~\ref{tab:populations}) cannot be applied to the CFs and population-specific contamination fractions cannot be derived directly.

At longer MIRI wavelengths, the CF contribution becomes significantly larger. In particular, we find a higher number of CF sources occupying the CMD regions associated with the NIR+MIR YSOs, which are preferentially bright at 15~\micron. Extragalactic background sources, particularly dusty star-forming galaxies and AGN at cosmic noon ($z \sim 1$--$3$), pose a significant contamination risk in mid-IR stellar surveys. In our case,  for a background galaxy at $z \sim 1$, strong intrinsic spectral features such as the broad 7.7\micron~PAH emission band, are redshifted directly into the MIRI $F1500W$ bandpass \citep[e.g.,][]{Lin2023, Shivaei2024}. This effect can produce an apparent mid-IR color excess that may mimic the photometric signatures of embedded YSOs. 
Based on the $F1000W - F1500W$ and $F1500W - F2550W$ CMD distributions of the cluster and CF, we estimate that a substantial fraction of sources selected at longer wavelengths may be consistent with redshifted extragalactic contaminants, with an average contamination level of $\sim$78\% in these regions of CMD space. We emphasize that this fraction refers to these color-space regions (i.e. F1500W excess), not to an entire YSO population. Given this inferred high contamination fraction, we classify these sources as lower-confidence candidates and flag them as Potential contaminants or non-YSOs (`Selection~E' in Table~\ref{tab:populations}).

In addition, we utilize CCDs to refine our catalog and decontaminate the identified YSO populations further. Most notably, within the combined NIRCam–MIRI CCDs, we observe a distinct bifurcation in color space. In the $F277W - F356W$ versus $F356W - F1000W$ CCD (left panel of Figure~\ref{fig:ccds_nircam_miri}), the NIR+MIR candidate YSO population exhibits a broad dispersion relative to the compact UMS and PMS loci. Specifically, these sources split into two distinct branches. The first branch forms a continuous extension from the stellar and PMS populations toward progressively redder colors, consistent with the increasing contribution of circumstellar dust emission typically associated with genuine YSOs. Conversely, the second branch deviates significantly from this physical evolutionary sequence, exhibiting a much wider scatter in both colors. Such broad dispersion is difficult to reconcile with standard stellar evolutionary pathways within the cluster; instead, it is highly characteristic of the diverse, redshifted SEDs expected from unresolved background galaxies and unrelated SMC field interlopers. Based on their significant offset from the primary stellar sequence and their scattered distribution in CCD space, we empirically flag the sources in this second branch also as potential contaminants and append them to our low-confidence catalog (`Selection~E'). 

Similarly, in the CCDs constructed using only MIRI filters, the NIR+MIR YSO population exhibits a substantially broader and more scattered distribution compared to the 7.7\micron-excess and MIR-only YSO populations, which instead occupy relatively well-defined loci, particularly in the $F770W - F1130W$ versus $F770W - F1500W$ plane. Unlike the cluster field, the CF lacks the well-defined YSO loci observed in NGC~602 and is instead dominated by broadly distributed sources occupying regions similar to the scattered NIR+MIR YSO branch. The overlap between the CF population and these dispersed cluster-field candidates suggests a stronger contribution from background galaxies and other non-cluster contaminants in these regions of color space. We therefore also flag these scattered sources as potential contaminants and include them within `Selection~E'.

To further verify the nature of these interlopers, we examine their spatial distribution across the NGC~602 field (Figure~\ref{fig:kde}). In contrast to the PMS, 7.7\micron-excess, and YSO populations, which exhibit clear spatial clustering and are strongly correlated with associated nebular gas and dust structures, the candidate contaminants are distributed more uniformly throughout the FoV. This isotropic spatial distribution strongly supports their interpretation as a background population rather than genuine cluster members.

In total, across our combined CMD and CCD analyses, our initial mid-IR census identifies 1,509 candidate YSOs (comprising exclusively NIR+MIR detected YSOs and MIR-only YSOs, omitting the \citealp[]{Zeidler2024} identified PMS population). From this sample, we isolate 169 sources that exhibit a high probability of being background extragalactic contaminants and mark them as non-YSO candidates. These comprise 149 NIR+MIR candidate YSOs ($\sim$17\%) and 20 MIR-only YSOs ($\sim$3\%).

%%%%%%%%%%%%%%%%%%%%%%%%%%%%%%%%%%%%%%%%%%%%%%%%%%%%%%%%%%%%%%%%%
\begin{deluxetable*}{lclr}
\tablecaption{Selection Criteria for Stellar Populations in NGC~602 \label{tab:populations}}
\renewcommand{\arraystretch}{1.7}
\tablewidth{0pt}
\tablehead{
\colhead{Population} &
\colhead{Selection ID} &
\colhead{Selection Criteria} &
\colhead{$N$}
}
\startdata
UMS & --- &
($F555W - F814W \le 0.3$ ) AND ($F555W \le 22.6$) & 304\\
LMS & --- &
\parbox[t]{0.50\textwidth}{($F555W \geq 23.0$) AND \\
($F555W - F814W$ bluer than the 10\,Myr isochrone)$^{a}$ AND \\
NOT [$F555W > 4.67 \times (F555W - F814W) + 21.67$]} & 3030\\
PMS & --- 
& Adopted from \citet{Zeidler2024} 
& 2078 (150) \\
Evolved Stars & A &
\parbox[t]{0.50\textwidth}{
($F277W - F770W < -0.5$) OR \\
($F335M - F770W < -0.5$) OR \\
($F356W - F770W < -0.5$) OR\\
($F480M - F770W < -0.5$) OR\\
($F770W - F1130W < -0.15$)
}
& 214 \\
NIR+MIR YSO$^{b}$ & B &
\parbox[t]{0.50\textwidth}{$\geq2$ NIRCam filters AND $\geq1$ MIRI filter detections } & 862 (149)\\
7.7\micron~excess & C 
&\parbox[t]{0.50\textwidth}{(Subset of NIR+MIR YSOs) AND\\
$(F356W - F770W \geq 2.2$)} & 330 (6) \\
MIR-only YSO$^{b}$ & D &
\parbox[t]{0.50\textwidth}{$\geq2$ MIRI filters detection with no NIRCam detection} & 647 (20)\\
Non-YSO candidates & E &
\parbox[t]{0.50\textwidth}{$[(F1000W - F1500W > 1.2)$ AND $(F1000W > 20.3)$] OR\\
$[(F1500W - F2550W < 0.9)$ AND $(F1500W > 18.2)$] OR\\
$[(F356W - F1000W < 5.263 \times (F277W - F335M) + 0.421)$ \\AND $(F356W - F1000W \leq 2.0)$] OR\\
$[F770W - F1500W > 0.656 \times (F770W - F1130W) + 1.050]$} & 169 \\
\enddata
\tablecomments{$^{a}$The 10\,Myr isochrone separates the LMS from the redder PMS population
\citep[see][]{Cignoni2009}.
$^{b}$ Previously identified stellar populations, including UMS, LMS, candidate PMS, and SMC field sources, were excluded first from both these population. UMS and LMS populations were identified from HST optical CMDs and propagated into JWST parameter space (see text). Numbers in parentheses give the sources in each population flagged as potential non-YSO sources/contaminants (Selection E). The overall contamination in MIRI detected population (Figure~\ref{fig:cmd_miri_only}) is $\sim$12\%, while $\sim$78\% of all YSOs with F1500W excess are potentially redshifted star-forming galaxies. For PMS, the number in parentheses is the statistical contamination ($\sim$7.2\%) estimated by \citet{Zeidler2024}, not Selection E.}
\end{deluxetable*}

%%%%%%%%%%%%%%%%%%%%%%%%%%%%%%%%%%%%%%%%%%%%%%%%%%%%%%%%%%%%%%%%%

%\begin{comment}
%\begin{rotatetable*}
\setlength{\tabcolsep}{3pt}
\begin{deluxetable*}{lcccccccccccccccl}
%\tablewidth{0pt}
%\tabletypesize{\scriptsize}
\tablecaption{Photometry of representative sources in each population class\label{tab:mrt}}
\tablehead{\colhead{ID} & \colhead{R.A.} & \colhead{Decl.} & \colhead{F115W} & \colhead{F140M} & \colhead{F150W} & \colhead{F210M} & \colhead{F277W} & \colhead{F335M} & \colhead{F356W} & \colhead{F480M} & \colhead{F770W} & \colhead{F1000W} & \colhead{F1130W} & \colhead{F1500W} & \colhead{F2550W} & \colhead{Population} \\
\colhead{} & \colhead{(deg)} & \colhead{(deg)} & \colhead{(mag)} & \colhead{(mag)} & \colhead{(mag)} & \colhead{(mag)} & \colhead{(mag)} & \colhead{(mag)} & \colhead{(mag)} & \colhead{(mag)} & \colhead{(mag)} & \colhead{(mag)} & \colhead{(mag)} & \colhead{(mag)} & \colhead{(mag)} & \colhead{}}
\startdata
CN3249 & 22.44682 & -73.56973 & 22.25 & 22.06 & 22.01 & 22.27 & 22.82 & 23.19 & 23.26 & 23.88 & 24.82 & \nodata & \nodata & \nodata & \nodata & PMS \\
CN1037 & 22.37210 & -73.58183 & 22.25 & 22.05 & 22.01 & 22.29 & 22.87 & 23.20 & 23.27 & 23.75 & \nodata & \nodata & \nodata & \nodata & \nodata & PMS \\
CN2031 & 22.38852 & -73.55957 & 22.27 & 22.19 & 22.16 & 22.47 & 22.94 & 23.25 & 23.28 & 23.39 & 22.56 & 21.06 & 21.08 & 20.96 & 20.16 & PMS \\
CN35 & 22.22214 & -73.53262 & 22.28 & 22.13 & 22.08 & 22.25 & 22.75 & 23.17 & 23.21 & 23.91 & \nodata & \nodata & \nodata & \nodata & \nodata & PMS \\
CN2393 & 22.39641 & -73.55569 & 22.28 & 22.07 & 22.04 & 22.24 & 22.77 & 23.13 & 23.18 & 23.78 & \nodata & \nodata & \nodata & \nodata & \nodata & PMS \\
CN2482 & 22.39855 & -73.55064 & 22.70 & 21.04 & 20.38 & 18.14 & 17.55 & 17.06 & 16.97 & 15.94 & 15.36 & 14.80 & 14.43 & 13.83 & 12.77 & NIR+MIR YSO \\
CN2443 & 22.39755 & -73.55857 & 19.94 & 19.41 & 19.26 & 18.70 & 18.65 & 18.51 & 18.66 & 18.36 & \nodata & 16.60 & 16.55 & \nodata & \nodata & NIR+MIR YSO \\
CN1646 & 22.38163 & -73.56926 & 22.22 & 21.40 & 21.05 & 19.84 & 19.32 & 18.85 & 18.87 & 17.88 & 16.91 & 16.33 & 15.92 & 15.51 & 14.61 & NIR+MIR YSO \\
CN1245 & 22.37567 & -73.55296 & 19.05 & 19.04 & 18.98 & 18.73 & 19.00 & 18.79 & 19.00 & 18.17 & 17.37 & 16.82 & 16.65 & 16.25 & 15.73 & NIR+MIR YSO \\
CN143 & 22.27774 & -73.56428 & 19.61 & 19.26 & 19.49 & 19.51 & 19.69 & 19.92 & 19.97 & 19.84 & 20.02 & 20.31 & \nodata & 20.27 & \nodata & NIR+MIR YSO \\
CN2426 & 22.39711 & -73.56427 & 21.76 & 21.82 & 21.84 & 22.22 & 22.57 & 22.51 & 22.74 & 22.97 & 19.68 & 19.95 & 18.84 & 19.18 & \nodata & 7.7\,$\mu$m excess YSO \\
CN2749 & 22.40533 & -73.56464 & \nodata & 26.78 & 26.44 & \nodata & 24.16 & 23.26 & 23.72 & 23.44 & 20.02 & 20.27 & 19.47 & 19.71 & \nodata & 7.7\,$\mu$m excess YSO \\
CN2707 & 22.40420 & -73.56413 & \nodata & \nodata & \nodata & \nodata & \nodata & 23.82 & 24.19 & \nodata & 20.03 & 20.51 & 19.11 & \nodata & \nodata & 7.7\,$\mu$m excess YSO \\
CN2490 & 22.39866 & -73.56074 & \nodata & \nodata & \nodata & \nodata & 25.61 & 24.12 & 24.69 & \nodata & 20.22 & 20.49 & \nodata & 19.38 & \nodata & 7.7\,$\mu$m excess YSO \\
CN2791 & 22.40721 & -73.56473 & \nodata & 26.52 & \nodata & \nodata & 24.70 & 23.91 & 24.47 & \nodata & 20.34 & \nodata & \nodata & \nodata & 17.13 & 7.7\,$\mu$m excess YSO \\
CN2748 & 22.40532 & -73.56995 & \nodata & \nodata & \nodata & \nodata & \nodata & \nodata & \nodata & \nodata & \nodata & 21.41 & 20.20 & \nodata & \nodata & MIR-only YSO \\
CN2298 & 22.39425 & -73.56953 & \nodata & \nodata & \nodata & \nodata & \nodata & \nodata & \nodata & \nodata & 20.64 & 21.08 & 19.93 & 20.49 & \nodata & MIR-only YSO \\
CN918 & 22.36849 & -73.57549 & \nodata & \nodata & \nodata & \nodata & \nodata & \nodata & \nodata & \nodata & \nodata & \nodata & \nodata & 21.47 & 19.95 & MIR-only YSO \\
CN559 & 22.33538 & -73.54608 & \nodata & \nodata & \nodata & \nodata & \nodata & \nodata & \nodata & \nodata & 20.97 & 21.15 & 19.98 & 20.32 & \nodata & MIR-only YSO \\
CN2808 & 22.40806 & -73.55887 & \nodata & \nodata & \nodata & \nodata & \nodata & \nodata & \nodata & \nodata & 20.74 & 20.82 & 20.14 & 20.06 & \nodata & MIR-only YSO \\
\enddata
\tablecomments{Table \ref{tab:mrt} is published in its entirety in the machine-readable format, for photometry and uncertainties for all JWST NIRCam and MIRI filters.
The Five representative sources of each population class are shown here for guidance regarding its form and content: All magnitudes are in AB system.
PMS stars (in F115W), NIR+MIR YSOs (in F356W), 7.7\,$\mu$m excess YSOs (in F770W), and MIR-only YSOs (shown in Figure~\ref{fig:mironly_cutouts}).
The dots indicate no measurement.}
\end{deluxetable*}
%\end{rotatetable*}
%\end{comment}

%%%%%%%%%%%%%%%%%%%%%%%%%%%%%%%%%%%%%%%%%%%%%%%%%%%%%%%%%%%%%%%%%

The full catalog of classified sources, including their coordinates, JWST photometry and uncertainties, and assigned population class, is provided as a machine-readable table. Table~\ref{tab:mrt} shows a representative excerpt listing JWST magnitudes for the five brightest members of each class: PMS stars (in F115W), NIR+MIR YSOs (in F356W), 7.7\,$\mu$m excess YSOs (in F770W), and the MIR-only YSOs shown in Figure~\ref{fig:mironly_cutouts}.

\subsection{Spatial Distribution of Young Stellar Populations}\label{subsec:spatial}

%%%%%%%%%%%%%%%%%%%%%%%%%%%%%%%%%%%%%%%%%%%%%%%

\begin{figure*}[ht!]
\centering
\includegraphics[width=\textwidth]{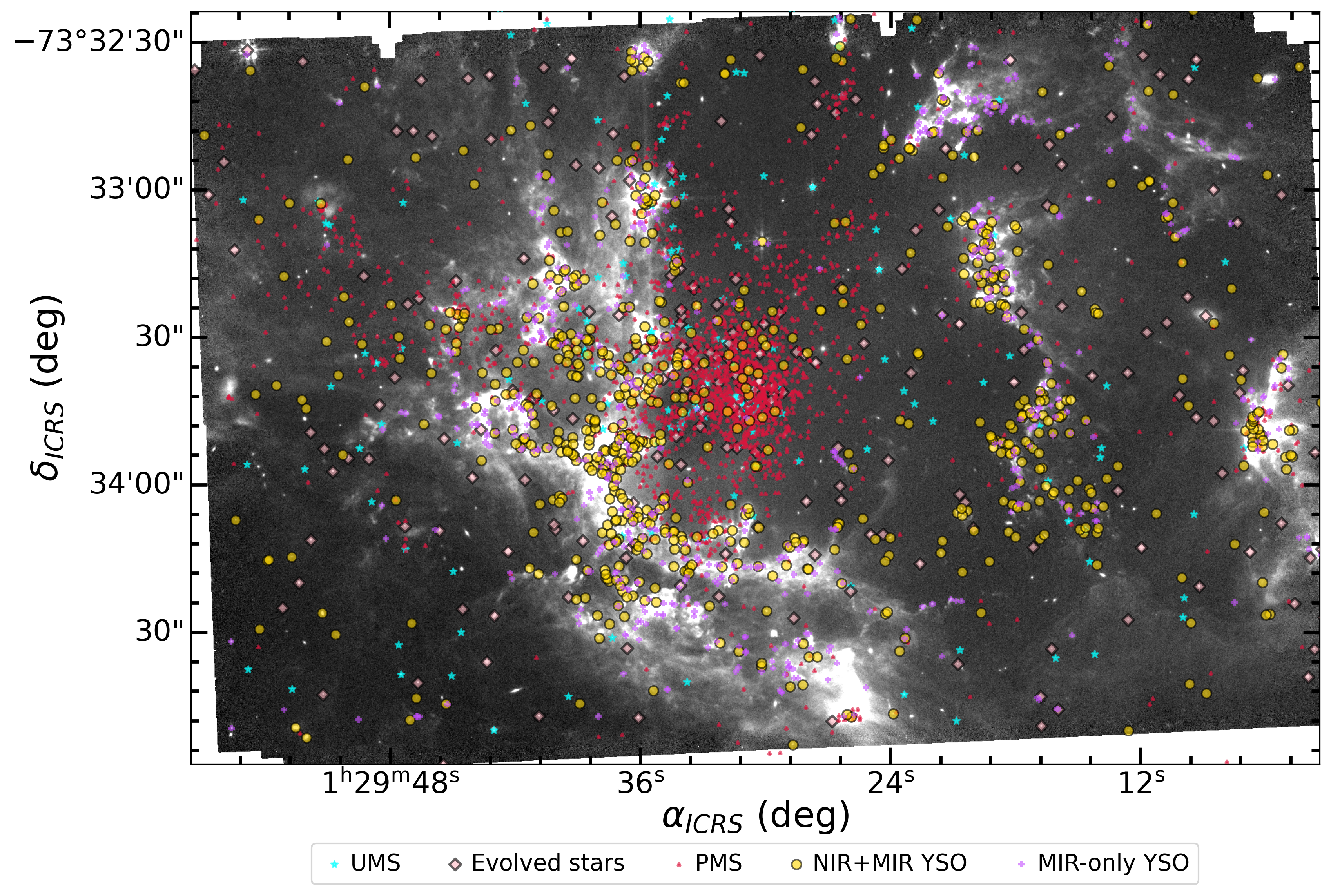}
\includegraphics[width=0.485\textwidth]{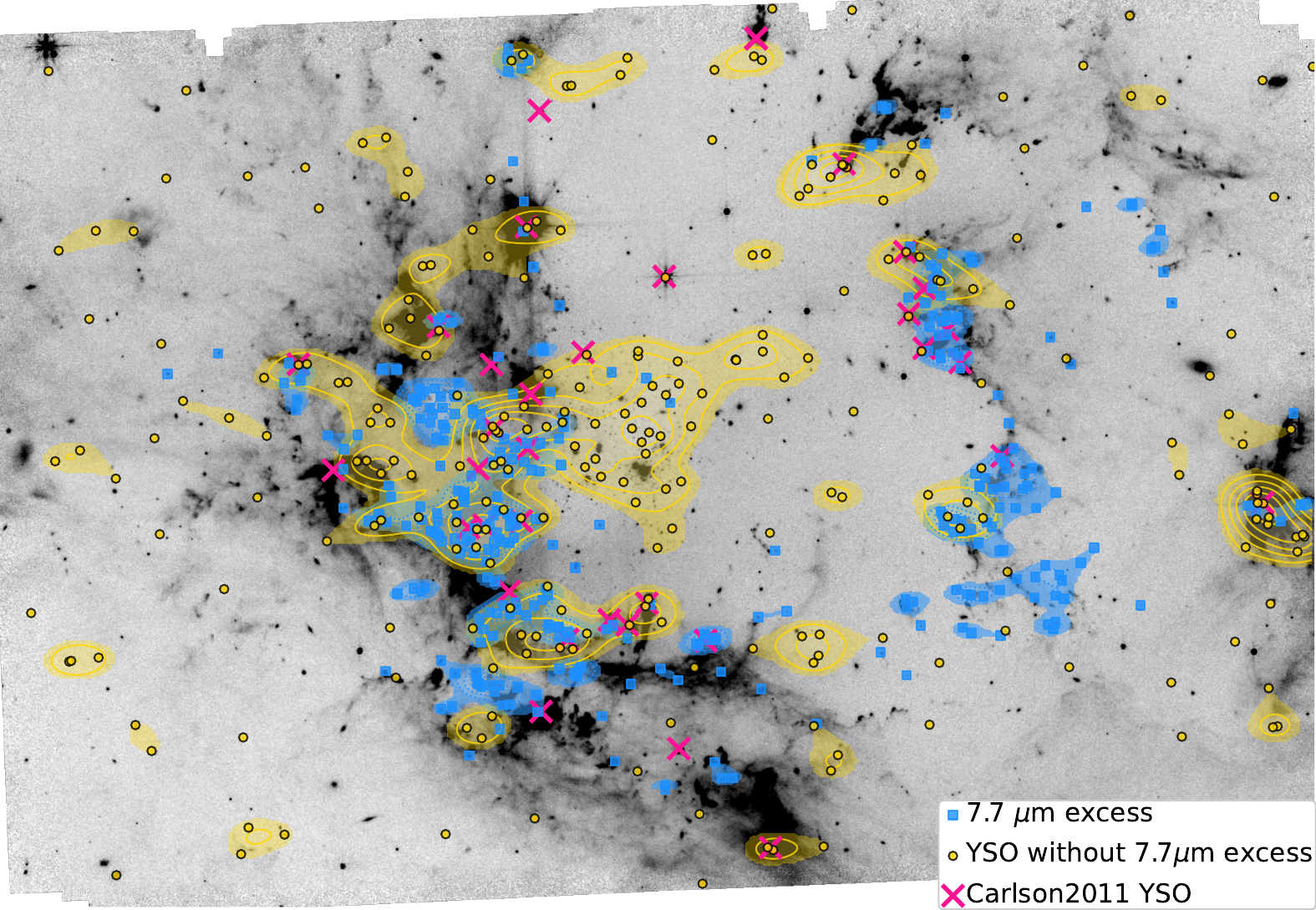}
\includegraphics[width=0.485\textwidth]{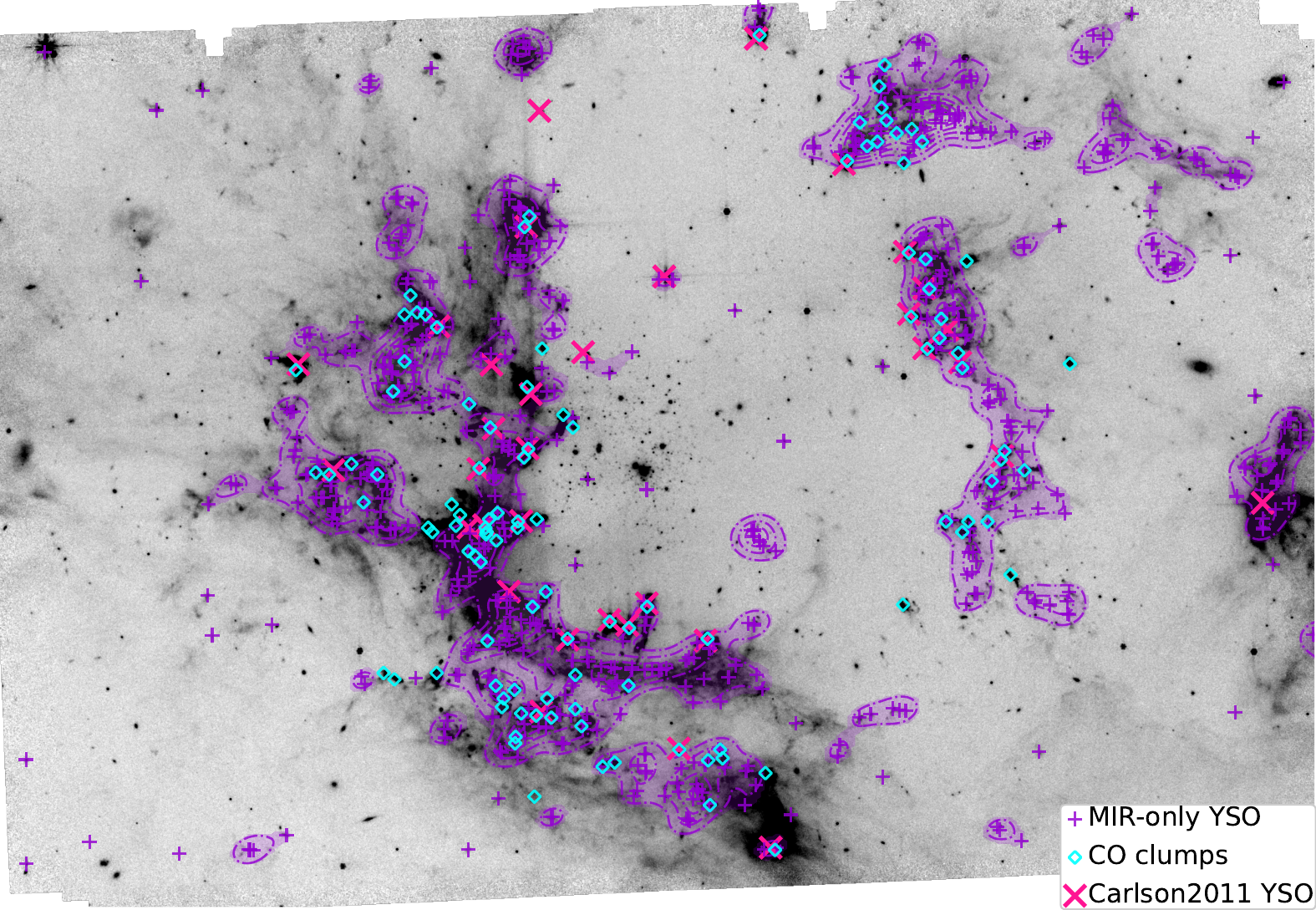}
\caption{Top: Spatial distribution of NGC 602 stellar populations given in Table~\ref{tab:populations}: UMS (cyan stars), Evolved stars (pink diamonds), candidate PMS stars (red upward triangles), NIR+MIR candidate YSOs (gold circles), which include the 7.7\micron-excess sources, and MIR-only candidate YSOs (purple plus symbols) overlaid on the JWST/MIRI F770W image of NGC~602. %Potential background contaminants (Selection~E) are shown as large open green circles.
Bottom: KDE maps of the spatial distributions of the YSO populations, overlaid on the F770W image. \textit{Left:} 7.7\micron-excess YSOs (blue) and the YSOs detected in NIRcam+F770W without the excess (gold), showing their locations with respect to the nebular emission. \textit{Right:} MIR-only candidate YSOs.
In both panel, the locations of the \textit{Spitzer}-identified YSOs from \citet{Carlson2011} (pink crosses) and the CO clumps from \citet{ONeill2022} (cyan crosses) are overlaid for comparison. The KDE maps are constructed from the source positions and masked below a 10\% background threshold to suppress low-significance fluctuations and emphasize statistically significant clustering. North is up and east is to the left.}
\label{fig:kde}
\end{figure*}

%%%%%%%%%%%%%%%%%%%%%%%%%%%%%%%%%%%%%%%%%%%%%%

To validate our photometric classifications and investigate the environmental context of star formation in NGC~602, we examined the spatial distribution of the candidate PMS and YSO populations (Figure~\ref{fig:kde}). While the PMS \footnote{The PMS candidates were identified from the NIRCam photometry of \citep{Zeidler2024}, whose survey depth is not uniform: owing to the dither pattern, the central region has a longer exposure time than the outer edges of the field. Faint PMS stars are therefore more likely to be missed in the outskirts, and the lower number of PMS stars detected in the outer regions may partly reflect this difference in depth.} population and a small subset of the YSOs show a strong spatial concentration toward the central cluster core, the majority of the candidate YSOs (including both the NIR+MIR YSOs and MIR-only YSOs) are preferentially distributed along the surrounding dust ridges and filamentary structures. In contrast, the sources identified as potential contaminants exhibit a far more stochastic and spatially uniform distribution across the FoV, lacking any clear correlation with the cluster structure or dust morphology. This spatial morphology strongly supports the effectiveness of our CMD- and CCD-based classification scheme in separating bona fide young cluster members from extragalactic interlopers and unrelated SMC field populations.

In addition, we constructed two-dimensional kernel density estimation (KDE) maps using the \texttt{scipy.stats.gaussian\_kde} framework \citep{2020SciPy-NMeth} to further examine the spatial distribution of the identified YSO populations. The KDE maps provide a smoothed representation of the projected source density, allowing direct comparison between populations with different number statistics.
We used a multivariate Gaussian kernel with the bandwidth based on Scott's Rule \citep{Scott2015}, reduced by a factor of 0.3 to better preserve compact structures and avoid excessive smoothing. The density maps were evaluated on a $350 \times 350$ grid and normalized to their peak density values.
To visualize the spatial structure, we plot six equally spaced contour levels ranging from the adopted background threshold (10\% of the peak density) to the maximum density of each population.

The KDE maps reveal a clear hierarchical structure in the YSO population, highlighting the ongoing star-formation activity within NGC~602. The NIR+MIR YSOs without a 7.7\,\micron\ excess (gold contours in the lower-left panel of Figure~\ref{fig:kde}) are distributed from the cluster center toward the ionization front of the H~\textsc{II} region, with an increased density around the central cluster, along the edges and tips of the surrounding dust ridges, and in several compact groups toward the periphery of the field. A large fraction of these sources lie in regions that were unresolved in previous \textit{Spitzer} studies (pink crosses; \citealt{Carlson2011}), illustrating the improved view of the underlying star-forming structure provided by JWST. In contrast, the 7.7\micron-excess YSOs (blue squares) are concentrated along the bright dust ridges, in particular the eastern and western ridges that trace the photodissociation region surrounding the cluster. Since these ridges correlate with the strength of the 7.7\micron\ PAH emission, residual nebular emission in the F770W photometry could in principle mimic a 7.7\micron\ excess. However, YSOs without the excess are co-located along the same ridges, and many of the 7.7\micron-excess YSOs lie away from the brightest emission peaks, indicating that the excess is not driven by the local nebulosity alone. A quantitative analysis of possible nebular contamination is also presented in Appendix~\ref{app:pah77}.

The MIR-only YSOs (lower-right panel of Figure~\ref{fig:kde}) show the strongest association with the dense structures of the region. They closely trace the dust ridges and filaments and are frequently co-spatial with the CO-identified clumps of \citet{ONeill2022}. This association indicates that these sources are embedded within their parental molecular material, where high local extinction hinders their detection at NIRCam wavelengths. Their confinement to the densest regions is consistent with an earlier, more embedded evolutionary stage than that of the NIR+MIR YSOs.

%%%%%%%%%%%%%%%%%%%%%%%%%%%%%%%%%%%%%%%%%%%%%%%
\begin{figure}[ht!]
%\centering
\includegraphics[width=0.48\textwidth]{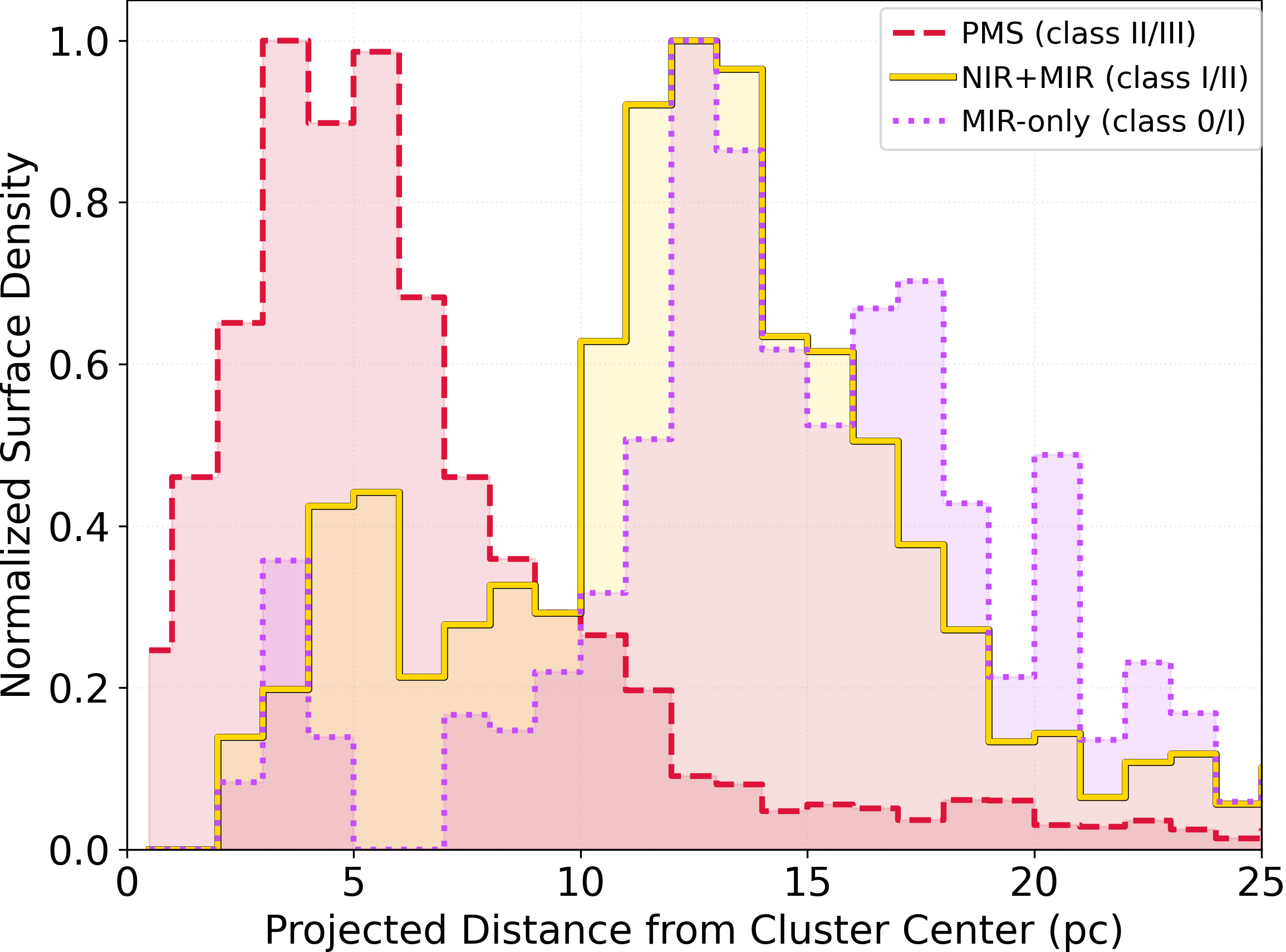}
\caption{Radial number density profiles of candidate PMS stars (red) and candidate YSOs identified in this work from the cluster center.} 
\label{fig:raddist}
\end{figure}
%%%%%%%%%%%%%%%%%%%%%%%%%%%%%%%%%%%%%%%%%%%%%%

To place these populations in the context of recent and ongoing star formation, we derived the radial surface density distributions of the candidate PMS, NIR+MIR YSO, and MIR-only YSO populations relative to the center \footnote{We adopt the cluster center at (RA = $22.3633154$, DEC = $-73.5618594$), approximately midway between the main concentration of OB stars near the eastern ridge and the massive O3 star SK183 near the western ridge, which is the dominant ionizing source in NGC~602 \citep{Evans2012,Ramachandran2019}.} of NGC~602 (Figure~\ref{fig:raddist}). 
The resulting distributions reveal a clear radial stratification among the different evolutionary populations. The PMS population—likely dominated by relatively evolved Class II/III-like sources—shows a strong central concentration, peaking within the inner $\sim$5 pc, coinciding with bright clump of OB stars near the Eastern edge of the nebula. The NIR+MIR YSO population (likely class I/II YSO) exhibits a broader and mildly bimodal distribution, with a weaker component at $\sim$4--6~pc overlapping the central PMS concentration and a main enhancement between $\sim$11 and 14~pc, tracing the transition toward the surrounding dusty ridges towards both East and West. Finally, the MIR-only YSO population (likely the most embedded class 0/I YSO) is nearly absent within $\sim$10~pc, peaks at $\sim$12--14~pc, and extends furthest from the cluster center, with a secondary enhancement at $\sim$16--18~pc, spatially coincident with the dense molecular ridges and CO clumps surrounding the H~\textsc{II} region. The median projected distances increase from the PMS stars ($\sim$9~pc) to the NIR+MIR ($\sim$15~pc) and MIR-only YSOs ($\sim$17~pc).

This radial offset between the peak densities of the most evolved and least evolved stars provides a quantitative footprint of sequential or progressive star formation in NGC~602. The youngest star-formation activity appears largely confined to the shielded ridge environments, where high local column densities promote both dust survival and the persistence of dense molecular gas clumps. This effectively maps the boundaries where the intense radiation field from the massive OB stars of the central cluster encounters the resilient, star-forming material of the photodissociation region (PDR). 

\subsection{Star-Formation Rate}\label{subsec:sfr}
To further quantify the recent star formation activity in NGC~602, we estimate the star formation rate (SFR) separately for each of the JWST identified young stellar populations  using the direct star count method \citep{Calzetti2013} given by the following relation:

\begin{equation}
\mathrm{SFR} = \frac{N \times \langle M_* \rangle}{t_{\mathrm{class}}}
\label{eq:sfr}
\end{equation}
where $N$ is the number of sources in a given class, $\langle M_* \rangle$ is the mean stellar mass, and $t_{\mathrm{class}}$ is the characteristic lifetime of that evolutionary stage.

For the candidate PMS population, we use the mass range of 0.2--1.8~$M_\odot$ derived by \citet{Zeidler2024} from isochrone fitting of the NIRCam photometry. For the NIR+MIR YSOs and MIR-only YSOs, whose masses cannot yet be constrained without SED modeling, we adopt the range of 0.95--3.92~$M_\odot$ found for the YSO population of NGC~346 \citep{Habel2024}. NGC~346 is at a comparable distance, has similar foreground extinction, and was observed with MIRI to a depth comparable to our data, so this range is a reasonable proxy for the YSOs detected in NGC 602. Within each range, we compute the mean stellar mass expected from a \citet{Kroupa2001} IMF, $\langle M_* \rangle = \int m\,\xi(m)\,dm / \int \xi(m)\,dm$, which gives $\langle M_* \rangle = 0.52~M_\odot$ for the PMS stars and $1.69~M_\odot$ for the YSOs (both NIR+MIR YSOs and MIR-only YSOs).

Since our candidate MIR-only YSOs are most likely Class 0/I objects, we adopt a characteristic lifetime of $\sim$0.5 Myr. For the NIR+MIR YSOs, we assume a lifetime of $\sim$2 Myr, corresponding to Class II YSOs, and $\sim$5 Myr for Class III PMS stars. These values are consistent with typical age estimates for YSO evolutionary stages in nearby star-forming regions \citep[e.g.,][]{Evans2009, Dunham2015}.

Using our final counts (after subtracting potential background contaminants) of 627 MIR-only candidate YSOs, 713 NIR+MIR candidate YSOs, and 1928 candidate PMS stars, we derive present-day SFRs of $\lesssim$2100\,M$_\odot$\,Myr$^{-1}$, $\sim$600\,M$_\odot$\,Myr$^{-1}$, and $\sim$200\,M$_\odot$\,Myr$^{-1}$, respectively. We regard the MIR-only value as an upper limit (given potential nebular contamination from 7.7-11.3\micron~PAH bands); restricting it to the 90 candidates detected at $\geq$15\,\micron\ gives $\sim$300\,M$_\odot$\,Myr$^{-1}$.

Our SFR estimates are of the same order as previous estimates for NGC~602, although a direct comparison is limited by differences in tracers, mass ranges, and methodologies. For the MIR-only (Class~0/I) YSO population, our SFR of $\lesssim$2100~$M_\odot~\mathrm{Myr}^{-1}$ is comparable to the $\sim$2200~$M_\odot~\mathrm{Myr}^{-1}$ derived by \citet{Carlson2011} over the past $\sim$1~Myr. Their estimate, however, was derived for the full \textit{Spitzer} YSO sample by integrating the YSO mass function over 0.08--50~$M_\odot$, and is based on sources that were often unresolved blends at \textit{Spitzer} resolution. \citet{ONeill2022} derived a lower YSO-based SFR of $130 \pm 30~M_\odot~\mathrm{Myr}^{-1}$ over the past $\sim$1~Myr using the same star-count approach as Equation~\ref{eq:sfr}, but adopting the mean mass of the fully populated IMF ($0.5~M_\odot$). The difference from our values reflects mainly the larger number of YSOs resolved by JWST and the higher mean mass we adopt for the mass range detectable in our MIRI observations. The NIR+MIR (Class~II) YSO SFR of $\sim$600~$M_\odot~\mathrm{Myr}^{-1}$ falls within the range of $\sim$300--700~$M_\odot~\mathrm{Myr}^{-1}$ derived by \citet{Cignoni2009} from the optical star formation history over the past $\sim$2.5~Myr, although their estimate is based on optically detected stars and integrated over a wider mass range (0.45--120~$M_\odot$). Our PMS (Class~III) SFR of $\sim$200~$M_\odot~\mathrm{Myr}^{-1}$, which traces the longest timescale ($\sim$5~Myr), is close to the rates found by \citet{Cignoni2009} over the same period, which increase from $\sim$150~$M_\odot~\mathrm{Myr}^{-1}$ between 5 and 2.5~Myr ago to $\sim$300--700~$M_\odot~\mathrm{Myr}^{-1}$ over the last 2.5~Myr.

The SFR inferred from the MIR-only YSOs (more embedded) exceeds those of the NIR+MIR YSO and PMS populations by factors of up to $\sim$3.5 and $\sim$10, respectively, suggesting a possible recent increase in star formation. Part of this contrast reflects the different mass ranges adopted for the YSO and PMS samples, which are set by the detection limits of each population and thus lead to different mean masses in Equation~1. However, the trend does not depend on this choice: the number of sources formed per Myr ($N/t_{\rm class}$) is $\lesssim$1250, $\sim$360, and $\sim$390\,Myr$^{-1}$ for the MIR-only YSO, NIR+MIR YSO, and PMS populations, respectively. Because a fraction of the MIR-only candidates may be compact nebular structures, this enhancement should be regarded as an upper limit.

The adopted parameters and derived SFRs for each population, together with previous estimates for NGC~602, are summarized in Table~\ref{tab:sfr}

\begin{deluxetable*}{lcccc}
\tablecaption{Adopted parameters and present-day SFRs for the young stellar populations in NGC~602. \label{tab:sfr}}
\tablehead{
\colhead{Population} & \colhead{Mass range} & \colhead{$\langle M_* \rangle$} & \colhead{SFR (this work)} & \colhead{Previous estimates} \\
\colhead{} & \colhead{($M_\odot$)} & \colhead{($M_\odot$)} & \colhead{($M_\odot~\mathrm{Myr}^{-1}$)} & \colhead{($M_\odot~\mathrm{Myr}^{-1}$)}
}
\startdata
MIR-only YSOs (Class~0/I) & 0.95--3.92 & 1.69 & $\le$2100 (0.5~Myr) & 2200 (1~Myr)\tablenotemark{a}; 11100 (0.2~Myr)\tablenotemark{a}; $130 \pm 30$ (1~Myr)\tablenotemark{b} \\
NIR+MIR YSOs (Class~II)  & 0.95--3.92 & 1.69 & 604 (2~Myr)    & \nodata \\
PMS (Class~III) & 0.2--1.8  & 0.52 & 200 (5~Myr)  & 150 (5--2.5~Myr ago)\tablenotemark{c}; 300--700 (last 2.5~Myr)\tablenotemark{c} \\
\enddata
\tablecomments{Mean masses $\langle M_* \rangle$ are computed from a \citet{Kroupa2001} IMF over the adopted mass range of each population. The PMS mass range is from \citet{Zeidler2024}, and the YSO mass range is adopted from NGC~346 \citep{Habel2024}. SFRs are derived from Equation~\ref{eq:sfr} using the final source counts after removal of potential contaminants (627 MIR-only candidate YSOs, 713 NIR+MIR candidate YSOs, and 1928 candidate PMS stars). The MIR-only SFR is an upper limit. Adopted lifetimes or timescales are given in parentheses. Previous YSO-based estimates were derived for the full YSO samples and are not separated by evolutionary class; they are therefore listed in the MIR-only YSO row.}
\tablenotetext{a}{\citet{Carlson2011}: derived for the full \textit{Spitzer} YSO sample by integrating the YSO mass function over 0.08--50~$M_\odot$. The limited sensitivity and angular resolution of \textit{Spitzer} prevented the resolution of blended sources and the detection of lower-mass YSOs.}
\tablenotetext{b}{\citet{ONeill2022}: star-count method applied to \textit{Spitzer} and \textit{Herschel} YSOs, adopting the mean mass of the fully populated IMF (0.5~$M_\odot$).}
\tablenotetext{c}{\citet{Cignoni2009}: derived from the optical (HST) star formation history, integrated over 0.45--120~$M_\odot$.}
\end{deluxetable*}

Our SFR estimates are subject to several uncertainties. First, these calculations depend on the assumed IMFs and are potentially affected by incompleteness at low stellar masses. Second, the adopted class lifetimes are uncertain and may vary with environment, directly influencing the inferred SFRs. Moreover, our evolutionary classes are inferred from photometric positions in CMDs and CCDs, which do not map uniquely onto physical stages: inclination, extinction, and circumstellar geometry can shift sources between class loci, and dusty evolved stars, background galaxies, and nebular structures can overlap with YSOs in color space. The class assignments, and hence the adopted lifetimes, are therefore approximate.
Third, despite applying both statistical and methodological background subtraction, residual galaxy contamination likely remains at faint flux levels, as YSO and galaxy SEDs can overlap significantly, particularly in the MIRI regime \citep{Jones2017}. This contamination from unresolved background galaxies may artificially inflate the number of Class~0/I and Class~II sources, and consequently bias the derived SFR upward. In addition, most MIR-only candidates are detected only in the PAH-dominated 7.7–11.3 µm bands, and some may be compact nebular structures rather than protostars.
Finally, projection effects and unresolved multiplicity may also bias the source counts. A more robust determination of stellar masses and evolutionary stages will require detailed SED modeling across the full NIRCam and MIRI wavelength range. Such analysis will enable a more accurate characterization of the star formation history and efficiency in NGC~602.

\section{Discussion} \label{sec:discussion}

\subsection{Progression of Star Formation in NGC~602}
The precise physical mechanism governing the formation of the youngest populations and driving the most recent episodes of active star formation in NGC~602 remains a subject of sustained debate. Specifically, it is unclear what has been driving the younger stellar generations that are forming along the H~\textsc{II} region's rim and dust pillars. Two main scenarios have been proposed: First, \textit{triggered star formation} suggests that feedback from the central massive stellar association (massive OB stars and PMS populations) in form of radiation and/or shocks \citep{Elmegreen1977} have triggered new star formation events along the cavity walls of surrounding nebula \citep[e.g.,][]{Carlson2007, Gouliermis2007, Carlson2011, Gouliermis2012}. Second, a \textit{sequential non-triggered scenario} posits that multiple generations of stars arise stochastically from the natural fragmentation and inside-out collapse of the giant molecular cloud (GMC) over time, without required feedback from older stars acting as a necessary causal driver \citep[e.g.,][]{DeMarchi2013, ONeill2022}. 

Our JWST census reveals a clear spatial and temporal progression of star formation extending outward from the central cluster toward the peripheral, dust-rich H~\textsc{II} region. The higher inferred SFR for the Class 0/I candidates compared to the more evolved Class II and Class III sources suggests that star formation in NGC 602 may not be operating in a steady state, but may have experienced a recent increase in activity. While such an increase would point toward an episodic, potentially feedback-driven timeline, these photometric observations alone cannot uniquely distinguish between feedback-triggered star formation and simple hierarchical fragmentation. Discriminating between these pathways requires additional constraints on the dynamical state of the gas and young stars. Specifically, we require high-resolution kinematic observations such as proper motions from multi-epoch imaging and/or ionized and molecular gas velocity profiles to physically link the expansion dynamics of the cluster core to the formation timescales of the peripheral YSOs. Furthermore, obtaining tighter constraints on individual YSO physical properties, such as mass, age, and specifically circumstellar disk and envelope characteristics, is essential. These data will allow us to assess whether the feedback from the central massive cluster is actively shaping the fundamental physical properties and long-term evolution of the newly born stars in the surrounding nebula.

\subsection{Comparison with Other Star-Forming regions}
The unprecedented spatial resolution and sensitivity of JWST now provide an unparalleled view of early star formation, enabling direct comparisons of resolved YSO and PMS populations across diverse star-forming environments. 

For example, NGC~346 ($Z \approx 0.2\,Z_{\odot}$), the largest and most massive star-forming region in the SMC ($\sim5\times10^{4}\ M_{\odot}$; \citealp{Hony2015}), has been reported to host $\sim800$ reddened YSO candidates \citep{Jones2023,Habel2024}, corresponding to a long-term, time-averaged SFR of $(4 \pm 1)\times10^{-3}\ M_{\odot}\ \mathrm{yr}^{-1}$. Despite residing in a substantially more isolated and lower-mass environment ($M_{\star}\sim1.6\times10^{3}\ M_{\odot}$; \citealp{Cignoni2009}), NGC~602 contains a comparably rich population of $\sim$1340 candidate YSOs, including $\sim$630 MIR-only sources, and a corresponding recent SFR of $\lesssim2.1\times10^{-3}\ M_{\odot}\ \mathrm{yr}^{-1}$, within a factor of $\sim$2 of that of NGC~346. Since we adopt the YSO mass range of NGC~346 for our SFR estimates, this comparison is largely independent of the assumed stellar masses, although differences in YSO selection and adopted timescales between the two studies remain. These SFR estimates are not corrected for incompleteness, and the masses and ages of the YSO populations remain uncertain. Future SED-based analyses will provide stronger constraints on the young stellar populations and recent star formation history of NGC~602.

At the somewhat higher metallicity of the LMC ($Z \approx 0.5~Z_{\odot}$), 30~Doradus — the brightest and most massive star-forming complex in the Local Group, with stellar mass estimates ranging from $\sim7\times10^{4}$ to $5\times10^{5}\ M_{\odot}$ \citep{Andersen2009,Cignoni2015,Schneider2018} — hosts $\sim300$ candidate YSOs and exhibits a global SFR of $\sim0.18\ M_{\odot}\ \mathrm{yr}^{-1}$ \citep{Nayak2023}. 

At approximately solar metallicity ($Z \sim Z_{\odot}$), JWST Early Release Observations of NGC~3324 in the Carina Nebula (``Cosmic Cliffs"), a massive Galactic star-forming complex with a total stellar mass of $\sim(4$–$6)\times10^{4}\ M_{\odot}$ \citep{Smith2007}, identified $\sim450$ candidate YSOs through machine-learning analysis of the JWST data \citep{Crompvoets2024}, while the larger Carina Nebula complex exhibits an SFR of $\sim0.017\ M_{\odot}\ \mathrm{yr}^{-1}$ based on Herschel observations \citep{Gaczkowski2013}. Similarly, recent JWST studies of the Pillars of Creation in the Eagle Nebula identified 64 candidate YSOs and inferred an SFR of $\sim2.4\times10^{-4}\ M_{\odot}\ \mathrm{yr}^{-1}$ \citep{Wen2025}, highlighting the broad diversity of embedded star formation activity across Galactic and extragalactic environments.

Across active star-forming regions, the youngest and most deeply embedded YSOs are consistently associated with dense molecular gaseous and dusty filaments/clumps. Additionally, an outward or inward radial age stratification of the young stellar populations has also been seen in many systems, though its manifestation depends heavily on the structural and dynamic complexity of the environment.

Clear radial or edge-driven gradients are most evident in geometrically simple and relatively isolated H~\textsc{II} regions with fewer dominant ionizing sources. In W5, Spitzer IRAC studies showed a strong spatial separation between Class~II–dominated cavities and Class~I populations associated with molecular gas, consistent with an outward progression in evolutionary stage across the region \citep{Koenig2008}. Similar trends are seen in Cepheus OB4, where Class~I sources trace shells and pillars surrounding the central cluster, while more evolved populations are comparatively less embedded and more widely distributed, indicating an overall decrease in age with increasing distance from the central ionizing source \citep{Mintz2012}. In NGC~3324 and the Pillars of Creation, JWST observations further reinforce this picture, with YSOs preferentially aligned along ionization fronts and pillar edges and showing a weak but measurable outward age gradient away from the dominant ionizing sources \citep{Crompvoets2024, Wen2025}.

Interestingly, a few prominent systems exhibit a distinct inverse behavior characterized by a core-halo age gradient. In the Orion Nebula Cluster (ONC) and NGC~2024 (the Flame Nebula), PMS stars and deeply embedded protoclusters are found to be systematically younger in the dense central cores than in the outer peripheries \citep{Getman2014, Getman2018}. This indicates an ``inside-out'' age segregation, which is further supported by the concentrated central distributions of Class 0 and I YSOs in the ONC \citep{Megeath2022} and recent structural analyses of NGC 2024 \citep{Rottensteiner2026}. This core-halo layout is likely driven by the dynamical dispersal and outward movement of older stars over time (e.g., see \citealp{Kuhn2019}).

In contrast, more massive or dynamically complex regions show little or no coherent radial ordering of different evolutionary stages. In NGC~346, PMS stars exhibit a broad age spread without a clear spatial correlation between young and old populations, arguing against a monotonic center-to-edge age sequence \citep{DeMarchi2011b}. Likewise, 30~Doradus shows a mixed structure: younger PMS stars are more centrally concentrated around R136, while older populations are more spatially extended, but the overall distribution lacks a simple radial progression and instead reflects overlapping episodes of star formation over tens of Myr \citep{DeMarchi2011a, Fahrion2024}. In Spitzer~I (NGC~6822), YSOs are instead organized along filamentary structures rather than radially, with no clear evidence for a center-to-periphery age gradient \citep{Lenkic2024}.

Our JWST observations of NGC~602 place it among the small number of systems that display a clear, classic radial age stratification, progressing from an older core population to a younger peripheral one. This reinforces the idea that such clear spatial–temporal sequencing is most readily preserved and observed in relatively isolated, geometrically simple, moderate-mass H~\textsc{II} regions. Under these conditions, NGC~602 provides an ideal laboratory to study age progression in an extragalactic, low-metallicity environment, where the observed stratification can be directly resolved at parsec scales and used to probe feedback–ISM coupling and the processes responsible for new star formation.

\section{Summary} \label{sec:summary}
We present a comprehensive multi-waveband photometric study of the young stellar cluster NGC~602 in the Wing of the Small Magellanic Cloud, using JWST NIRCam and MIRI observations from Cycle 1 program GO-2662. By combining these data with archival HST optical photometry, we construct an optical–NIR–MIR catalog of 22,301 sources and characterize the diverse infrared stellar populations across the region. This provides the deepest and highest-resolution view of this extragalactic, sub-solar metallicity star-forming environment to date. Our main results are as follows: 

\begin{enumerate}
    \item Using a combination of CMDs and CCDs constructed from HST, NIRCam, and MIRI filter combinations, we classify the IR observed stellar population in 5 distinct categories. UMS stars, the SMC field population (LMS and evolved stars), 2078 candidate PMS stars (adopted from \citealp[]{Zeidler2024}), 713 candidate YSOs detected in both NIRCam and MIRI bands (NIR+MIR YSOs), and 627 MIR-only candidate YSO detected exclusively in the MIRI bands. 

    \item The candidate PMS population represents the most evolved YSO stages, broadly corresponding to Class II/III objects, and is most prominent at optical and near-IR wavelengths. The NIR+MIR YSOs likely trace intermediate evolutionary stages, possibly Class I/II objects, characterized by moderate IR excesses with mostly faint or limited optical counterparts. In contrast, the MIR-only YSOs most likely represent the earliest stages of star formation (Class 0/I objects), showing no detectable emission at optical or near-IR wavelengths.

    \item Within the NIR+MIR YSO sample, we identify a subset of 324 sources exhibiting strong 7.7\micron-excess emission, with IR excess consistent with UV-excited small grains, likely driven by ongoing accretion activity of the proto-stellar cores.

    \item We assess background contamination using a dedicated MIRI control field observed in the same program. Comparing CMDs and CCDs between the cluster and control fields, we estimate an upper-limit contamination fraction of $\sim$12\% for the overall mid-IR detected YSO population. 
    
    \item The spatial distributions of these populations reveal a radial stratification of the different YSO evolutionary stages. The Class II/III (PMS) population peaks sharply within the inner $\sim$5~pc. The Class I/II population has a broader distribution with a main density peak between $\sim$11–14~pc. The Class 0/I population peaks at $\sim$12–14~pc and extends furthest from the cluster center, coinciding directly with CO-identified molecular clumps and prominent dust ridges.

    \item Using a direct star-count method with class-dependent mean stellar masses, we derive present-day star formation rates of $\lesssim$2100~$M_\odot~\mathrm{Myr}^{-1}$ for the MIR-only YSOs (Class~0/I), $\sim$600~$M_\odot~\mathrm{Myr}^{-1}$ for the NIR+MIR YSOs (Class~I/II), and $\sim$200~$M_\odot~\mathrm{Myr}^{-1}$ for the PMS stars (Class~II/III). The elevated SFR of the youngest population relative to the more evolved ones, which persists independently of the adopted stellar masses, indicates that star formation in NGC~602 is not in a steady state but may have undergone a recent enhancement in activity.

\end{enumerate}

The JWST data provides a significantly more complete census of NGC~602 by resolving populations that were previously blended or undetected in Spitzer observations. This enhanced sensitivity and spatial resolution allow for a more reliable identification of young stellar populations and a clearer assessment of their spatial distribution. Overall the observed spatial and temporal gradient of the young populations appears consistent with sequential and/or progressive star formation scenarios proposed in previous studies of NGC~602 and similar regions in the Milky Way. However, stronger constraints on the physical and evolutionary properties of the YSO population, through detailed SED modeling and spectroscopic observations, are needed to robustly determine the dominant processes driving the most recent star formation in this region.

In future work, we will perform SED fitting of the YSO candidates identified in this work using the \citet{Robitaille2017} models, combining the HST, NIRCam, and MIRI photometry. Such analysis will constrain the physical properties of each source, including its stellar temperature and radius, line-of-sight extinction, and the presence and geometry of circumstellar disks and envelopes (e.g., inclination and envelope cavities). These properties will provide estimates of stellar masses and ages and allow us to test and refine the preliminary, photometry-based evolutionary classification adopted here. With these constraints, we will test whether star formation has progressed outward from the cluster center, derive the mass function of the young stellar population, obtain a more robust estimate of the recent star formation rate based on individual stellar masses rather than assumed mass ranges, and assess how feedback from the massive O-type stars influences disk evolution and the formation of the PMS population.

%% Please use the acknowledgment and contribution environments. This will 
%% be anonomyized when the "anonymous" style option is used. 
\begin{acknowledgments}
%We are grateful to the anonymous referee for the careful review and useful suggestions, that helped improving this paper. 
The authors thank the anonymous referee for their careful review of the manuscript and constructive comments, which helped improve the clarity of this paper.

This work is based on observations made with the NASA/ESA/CSA James Webb Space Telescope. The data were obtained from the Mikulski Archive for Space Telescopes at the Space Telescope Science Institute, which is operated by the Association of Universities for Research in Astronomy, Inc., under NASA contract NAS 5-03127 for JWST. These observations are associated with program $\#$2662. The JWST data presented in this article were obtained from the Mikulski Archive for Space Telescopes (MAST) at the Space Telescope Science Institute. The specific observations used in this work can be accessed via \dataset[doi: 10.17909/x2h4-kv56]~~for NIRCam data and \dataset[doi: 10.17909/54tf-jq46]~~for MIRI data. %\href{https://archive.stsci.edu/doi/resolve/resolve.html?doi=10.17909/x2h4-kv56}\href{https://archive.stsci.edu/doi/resolve/resolve.html?doi=10.17909/54tf-jq46}

E.S. is supported by the international Gemini Observatory, a program of NSF NOIRLab, which is managed by the Association of Universities for Research in Astronomy (AURA) under a cooperative agreement with the U.S. National Science Foundation, on behalf of the Gemini partnership of Argentina, Brazil, Canada, Chile, the Republic of Korea, and the United States of America.
OCJ has received funding from an STFC Webb fellowship. 
This research made use of Photutils, an Astropy package for detection and photometry of astronomical sources \citep{larry_bradley_2024_13989456}.
\end{acknowledgments}

%\begin{contribution}
%%This section gives authors the space to recognize author contributions. The text inside this environment is NOT counted towards the total word quanta. At a minimum, manuscripts are expected to include this text:

%All authors contributed equally to the Terra Mater collaboration.

%% But authors are expected to provide more specific details, e.g. 
%%
%%SC was responsible for writing and submitting the manuscript.
%%WWM came up with the initial research concept and edited the manuscript.
%%OTS obtained the funding and edited the manuscript.
%%EBF provided the formal analysis and validation. He also edited the manuscript.
%%GEH Supervised the undergraduates, wrote the software and administers the project github and Zenodo repositories.
%%
%% Authors can use the Contributor Role Taxonomy (CRediT) at
%% for ideas on how write a good statement tailored to their needs.

%\end{contribution}

\facilities{\textit{JWST} (NIRCam, MIRI)}
\software{SAOImage DS9 \citep{ds92000}, Python (\citealp{VanRossum2009}, \url{https://www.python.org}), Astropy \citep{astropy:2013, astropy:2018}, JWST Calibration Pipeline \citep{Bushouse2023}, StarbugII \citep{Nally2023} }
%\software{Astropy \citep{2013A&A...558A..33A,2018AJ....156..123A,2022ApJ...935..167A},  SAOImage DS9 \citep{ds92000}, Python (\citealp{VanRossum2009}, \url{https://www.python.org})}

\bibliography{refs}{}

\begin{thebibliography}{}
\expandafter\ifx\csname natexlab\endcsname\relax\def\natexlab#1{#1}\fi
\providecommand{\url}[1]{\href{#1}{#1}}
\providecommand{\dodoi}[1]{doi:~\href{http://doi.org/#1}{\nolinkurl{#1}}}
\providecommand{\doeprint}[1]{\href{http://ascl.net/#1}{\nolinkurl{http://ascl.net/#1}}}
\providecommand{\doarXiv}[1]{\href{https://arxiv.org/abs/#1}{\nolinkurl{https://arxiv.org/abs/#1}}}

\bibitem[{M. {Andersen} {et~al.}(2009){Andersen}, {Zinnecker}, {Moneti},
  {McCaughrean}, {Brandl}, {Brandner}, {Meylan}, \& {Hunter}}]{Andersen2009}
{Andersen}, M., {Zinnecker}, H., {Moneti}, A., {et~al.} 2009,
  \bibinfo{title}{{The Low-Mass Initial Mass Function in the 30 Doradus
  Starburst Cluster},} \apj, 707, 1347, \dodoi{10.1088/0004-637X/707/2/1347}

\bibitem[{ {Astropy Collaboration} {et~al.}(2013){Astropy Collaboration},
  {Robitaille}, {Tollerud}, {Greenfield}, {Droettboom}, {Bray}, {Aldcroft},
  {Davis}, {Ginsburg}, {Price-Whelan}, {Kerzendorf}, {Conley}, {Crighton},
  {Barbary}, {Muna}, {Ferguson}, {Grollier}, {Parikh}, {Nair}, {Unther},
  {Deil}, {Woillez}, {Conseil}, {Kramer}, {Turner}, {Singer}, {Fox}, {Weaver},
  {Zabalza}, {Edwards}, {Azalee Bostroem}, {Burke}, {Casey}, {Crawford},
  {Dencheva}, {Ely}, {Jenness}, {Labrie}, {Lim}, {Pierfederici}, {Pontzen},
  {Ptak}, {Refsdal}, {Servillat}, \& {Streicher}}]{astropy:2013}
{Astropy Collaboration}, {Robitaille}, T.~P., {Tollerud}, E.~J., {et~al.} 2013,
  \bibinfo{title}{{Astropy: A community Python package for astronomy},} \aap,
  558, A33, \dodoi{10.1051/0004-6361/201322068}

\bibitem[{I. {Baraffe} {et~al.}(2015){Baraffe}, {Homeier}, {Allard}, \&
  {Chabrier}}]{Baraffe2015}
{Baraffe}, I., {Homeier}, D., {Allard}, F., \& {Chabrier}, G. 2015,
  \bibinfo{title}{{New evolutionary models for pre-main sequence and main
  sequence low-mass stars down to the hydrogen-burning limit},} \aap, 577, A42,
  \dodoi{10.1051/0004-6361/201425481}

\bibitem[{J.~E. {Bowey} {et~al.}(2003){Bowey}, {Adamson}, \&
  {Yates}}]{Bowey2003}
{Bowey}, J.~E., {Adamson}, A.~J., \& {Yates}, J.~A. 2003,
  \bibinfo{title}{{Galactic environment and the 10-{\ensuremath{\mu}}m silicate
  feature of young stellar objects},} \mnras, 340, 1173,
  \dodoi{10.1046/j.1365-8711.2003.06369.x}

\bibitem[{L. Bradley {et~al.}(2024)Bradley, Sip{\H o}cz, Robitaille, Tollerud,
  Vin{\'{\i}}cius, Deil, Barbary, Wilson, Busko, Donath, G{\"u}nther, Cara,
  Lim, Me{\ss}linger, Conseil, Burnett, Bostroem, Droettboom, Bray, Bratholm,
  Ginsburg, Jamieson, Barentsen, Craig, Morris, Perrin, Rathi, Pascual, \&
  Georgiev}]{larry_bradley_2024_13989456}
Bradley, L., Sip{\H o}cz, B., Robitaille, T., {et~al.} 2024,
  \bibinfo{title}{astropy/photutils: 2.0.2,}, 2.0.2 Zenodo,
  \dodoi{10.5281/zenodo.13989456}

\bibitem[{H. {Bushouse} {et~al.}(2023){Bushouse}, {Eisenhamer}, {Dencheva},
  {Davies}, {Greenfield}, {Morrison}, {Hodge}, {Simon}, {Grumm}, {Droettboom},
  {Slavich}, {Sosey}, {Pauly}, {Miller}, {Jedrzejewski}, {Hack}, {Davis},
  {Crawford}, {Law}, {Gordon}, {Regan}, {Cara}, {MacDonald}, {Bradley},
  {Shanahan}, {Jamieson}, {Teodoro}, {Williams}, \&
  {Pena-Guerrero}}]{Bushouse2023}
{Bushouse}, H., {Eisenhamer}, J., {Dencheva}, N., {et~al.} 2023,
  \bibinfo{title}{{JWST Calibration Pipeline},}, 1.12.5 Zenodo,
  \dodoi{10.5281/zenodo.10022973}

\bibitem[{D. {Calzetti}(2013){Calzetti}}]{Calzetti2013}
{Calzetti}, D. 2013, in Secular Evolution of Galaxies, ed.
  J.~{Falc{\'o}n-Barroso} \& J.~H. {Knapen}, 419,
  \dodoi{10.48550/arXiv.1208.2997}

\bibitem[{L.~R. Carlson {et~al.}(2007)Carlson, Sabbi, Sirianni, Hora, Nota,
  Meixner, Gallagher~III, Oey, Pasquali, Smith, Tosi, \&
  Walterbos}]{Carlson2007}
Carlson, L.~R., Sabbi, E., Sirianni, M., {et~al.} 2007,
  \bibinfo{title}{{Progressive Star Formation in the Young SMC Cluster NGC
  602},} The Astrophysical Journal, 665, L109, \dodoi{10.1086/521023}

\bibitem[{L.~R. {Carlson} {et~al.}(2011){Carlson}, {Sewi{\l}o}, {Meixner},
  {Romita}, {Whitney}, {Hora}, {Cignoni}, {Sabbi}, {Nota}, {Sirianni}, {Smith},
  {Gordon}, {Babler}, {Bracker}, {Gallagher}, {Meade}, {Misselt}, {Pasquali},
  \& {Shiao}}]{Carlson2011}
{Carlson}, L.~R., {Sewi{\l}o}, M., {Meixner}, M., {et~al.} 2011,
  \bibinfo{title}{{A Panchromatic View of NGC 602: Time-resolved Star Formation
  with the Hubble and Spitzer Space Telescopes},} \apj, 730, 78,
  \dodoi{10.1088/0004-637X/730/2/78}

\bibitem[{J. {Choi} {et~al.}(2016){Choi}, {Dotter}, {Conroy}, {Cantiello},
  {Paxton}, \& {Johnson}}]{Choi2016}
{Choi}, J., {Dotter}, A., {Conroy}, C., {et~al.} 2016, \bibinfo{title}{{Mesa
  Isochrones and Stellar Tracks (MIST). I. Solar-scaled Models},} \apj, 823,
  102, \dodoi{10.3847/0004-637X/823/2/102}

\bibitem[{M. Cignoni {et~al.}(2009)Cignoni, Sabbi, Nota, Tosi, Degl'Innocenti,
  Moroni, Angeretti, Carlson, Gallagher, Meixner, Sirianni, \&
  Smith}]{Cignoni2009}
Cignoni, M., Sabbi, E., Nota, A., {et~al.} 2009, \bibinfo{title}{{Star
  formation history in the small magellanic cloud: The case of NGC 602},}
  Astronomical Journal, 137, 3668, \dodoi{10.1088/0004-6256/137/3/3668}

\bibitem[{M. {Cignoni} {et~al.}(2015){Cignoni}, {Sabbi}, {van der Marel},
  {Tosi}, {Zaritsky}, {Anderson}, {Lennon}, {Aloisi}, {de Marchi},
  {Gouliermis}, {Grebel}, {Smith}, \& {Zeidler}}]{Cignoni2015}
{Cignoni}, M., {Sabbi}, E., {van der Marel}, R.~P., {et~al.} 2015,
  \bibinfo{title}{{Hubble Tarantula Treasury Project. II. The Star-formation
  History of the Starburst Region NGC 2070 in 30 Doradus},} \apj, 811, 76,
  \dodoi{10.1088/0004-637X/811/2/76}

\bibitem[{B.~L. {Crompvoets} {et~al.}(2024){Crompvoets}, {Di Francesco},
  {Teimoorinia}, \& {Preibisch}}]{Crompvoets2024}
{Crompvoets}, B.~L., {Di Francesco}, J., {Teimoorinia}, H., \& {Preibisch}, T.
  2024, \bibinfo{title}{{Climbing the Cliffs: Classifying Young Stellar Objects
  in the Cosmic Cliffs JWST Data Using a Probabilistic Random Forest},} \aj,
  168, 63, \dodoi{10.3847/1538-3881/ad51fc}

\bibitem[{G. {De Marchi} {et~al.}(2013){De Marchi}, {Beccari}, \&
  {Panagia}}]{DeMarchi2013}
{De Marchi}, G., {Beccari}, G., \& {Panagia}, N. 2013,
  \bibinfo{title}{{Photometric Determination of the Mass Accretion Rates of
  Pre-main-sequence Stars. IV. Recent Star Formation in NGC 602},} \apj, 775,
  68, \dodoi{10.1088/0004-637X/775/1/68}

\bibitem[{G. {De Marchi} {et~al.}(2011{\natexlab{a}}){De Marchi}, {Panagia}, \&
  {Sabbi}}]{DeMarchi2011b}
{De Marchi}, G., {Panagia}, N., \& {Sabbi}, E. 2011{\natexlab{a}},
  \bibinfo{title}{{Clues to the Star Formation in NGC 346 across Time and
  Space},} \apj, 740, 10, \dodoi{10.1088/0004-637X/740/1/10}

\bibitem[{G. {De Marchi} {et~al.}(2011{\natexlab{b}}){De Marchi}, {Paresce},
  {Panagia}, {Beccari}, {Spezzi}, {Sirianni}, {Andersen}, {Mutchler}, {Balick},
  {Dopita}, {Frogel}, {Whitmore}, {Bond}, {Calzetti}, {Carollo}, {Disney},
  {Hall}, {Holtzman}, {Kimble}, {McCarthy}, {O'Connell}, {Saha}, {Silk},
  {Trauger}, {Walker}, {Windhorst}, \& {Young}}]{DeMarchi2011a}
{De Marchi}, G., {Paresce}, F., {Panagia}, N., {et~al.} 2011{\natexlab{b}},
  \bibinfo{title}{{Star Formation in 30 Doradus},} \apj, 739, 27,
  \dodoi{10.1088/0004-637X/739/1/27}

\bibitem[{A. {Dotter}(2016){Dotter}}]{Dotter2016}
{Dotter}, A. 2016, \bibinfo{title}{{MESA Isochrones and Stellar Tracks (MIST)
  0: Methods for the Construction of Stellar Isochrones},} \apjs, 222, 8,
  \dodoi{10.3847/0067-0049/222/1/8}

\bibitem[{M.~M. {Dunham} {et~al.}(2015){Dunham}, {Allen}, {Evans},
  {Broekhoven-Fiene}, {Cieza}, {Di Francesco}, {Gutermuth}, {Harvey},
  {Hatchell}, {Heiderman}, {Huard}, {Johnstone}, {Kirk}, {Matthews}, {Miller},
  {Peterson}, \& {Young}}]{Dunham2015}
{Dunham}, M.~M., {Allen}, L.~E., {Evans}, Neal~J., I., {et~al.} 2015,
  \bibinfo{title}{{Young Stellar Objects in the Gould Belt},} \apjs, 220, 11,
  \dodoi{10.1088/0067-0049/220/1/11}

\bibitem[{B.~G. {Elmegreen} \& C.~J. {Lada}(1977){Elmegreen} \&
  {Lada}}]{Elmegreen1977}
{Elmegreen}, B.~G., \& {Lada}, C.~J. 1977, \bibinfo{title}{{Sequential
  formation of subgroups in OB associations.},} \apj, 214, 725,
  \dodoi{10.1086/155302}

\bibitem[{C.~J. {Evans} {et~al.}(2012){Evans}, {Hainich}, {Oskinova},
  {Gallagher}, {Chu}, {Gruendl}, {Hamann}, {H{\'e}nault-Brunet}, \&
  {Todt}}]{Evans2012}
{Evans}, C.~J., {Hainich}, R., {Oskinova}, L.~M., {et~al.} 2012,
  \bibinfo{title}{{A Rare Early-type Star Revealed in the Wing of the Small
  Magellanic Cloud},} \apj, 753, 173, \dodoi{10.1088/0004-637X/753/2/173}

\bibitem[{I. {Evans} {et~al.}(2009){Evans}, {Dunham}, {J{\o}rgensen}, {Enoch},
  {Mer{\'\i}n}, {van Dishoeck}, {Alcal{\'a}}, {Myers}, {Stapelfeldt}, {Huard},
  {Allen}, {Harvey}, {van Kempen}, {Blake}, {Koerner}, {Mundy}, {Padgett}, \&
  {Sargent}}]{Evans2009}
{Evans}, Neal~J., I., {Dunham}, M.~M., {J{\o}rgensen}, J.~K., {et~al.} 2009,
  \bibinfo{title}{{The Spitzer c2d Legacy Results: Star-Formation Rates and
  Efficiencies; Evolution and Lifetimes},} \apjs, 181, 321,
  \dodoi{10.1088/0067-0049/181/2/321}

\bibitem[{K. {Fahrion} \& G. {De Marchi}(2024){Fahrion} \& {De
  Marchi}}]{Fahrion2024}
{Fahrion}, K., \& {De Marchi}, G. 2024, \bibinfo{title}{{The hierarchical
  formation of 30 Doradus as seen by JWST},} \aap, 681, A20,
  \dodoi{10.1051/0004-6361/202348097}

\bibitem[{B. {Gaczkowski} {et~al.}(2013){Gaczkowski}, {Preibisch}, {Ratzka},
  {Roccatagliata}, {Ohlendorf}, \& {Zinnecker}}]{Gaczkowski2013}
{Gaczkowski}, B., {Preibisch}, T., {Ratzka}, T., {et~al.} 2013,
  \bibinfo{title}{{Herschel far-infrared observations of the Carina Nebula
  complex. II. The embedded young stellar and protostellar population},} \aap,
  549, A67, \dodoi{10.1051/0004-6361/201219836}

\bibitem[{ {Gaia Collaboration} {et~al.}(2021){Gaia Collaboration}, {Brown},
  {Vallenari}, {Prusti}, {de Bruijne}, {Babusiaux}, {Biermann}, {Creevey},
  {Evans}, {Eyer}, {Hutton}, {Jansen}, {Jordi}, {Klioner}, {Lammers},
  {Lindegren}, {Luri}, {Mignard}, {Panem}, {Pourbaix}, {Randich}, {Sartoretti},
  {Soubiran}, {Walton}, {Arenou}, {Bailer-Jones}, {Bastian}, {Cropper},
  {Drimmel}, {Katz}, {Lattanzi}, {van Leeuwen}, {Bakker}, {Cacciari},
  {Casta{\~n}eda}, {De Angeli}, {Ducourant}, {Fabricius}, {Fouesneau},
  {Fr{\'e}mat}, {Guerra}, {Guerrier}, {Guiraud}, {Jean-Antoine Piccolo},
  {Masana}, {Messineo}, {Mowlavi}, {Nicolas}, {Nienartowicz}, {Pailler},
  {Panuzzo}, {Riclet}, {Roux}, {Seabroke}, {Sordo}, {Tanga}, {Th{\'e}venin},
  {Gracia-Abril}, {Portell}, {Teyssier}, {Altmann}, {Andrae}, {Bellas-Velidis},
  {Benson}, {Berthier}, {Blomme}, {Brugaletta}, {Burgess}, {Busso}, {Carry},
  {Cellino}, {Cheek}, {Clementini}, {Damerdji}, {Davidson}, {Delchambre},
  {Dell'Oro}, {Fern{\'a}ndez-Hern{\'a}ndez}, {Galluccio}, {Garc{\'\i}a-Lario},
  {Garcia-Reinaldos}, {Gonz{\'a}lez-N{\'u}{\~n}ez}, {Gosset}, {Haigron},
  {Halbwachs}, {Hambly}, {Harrison}, {Hatzidimitriou}, {Heiter},
  {Hern{\'a}ndez}, {Hestroffer}, {Hodgkin}, {Holl}, {Jan{\ss}en}, {Jevardat de
  Fombelle}, {Jordan}, {Krone-Martins}, {Lanzafame}, {L{\"o}ffler}, {Lorca},
  {Manteiga}, {Marchal}, {Marrese}, {Moitinho}, {Mora}, {Muinonen}, {Osborne},
  {Pancino}, {Pauwels}, {Petit}, {Recio-Blanco}, {Richards}, {Riello},
  {Rimoldini}, {Robin}, {Roegiers}, {Rybizki}, {Sarro}, {Siopis}, {Smith},
  {Sozzetti}, {Ulla}, {Utrilla}, {van Leeuwen}, {van Reeven}, {Abbas}, {Abreu
  Aramburu}, {Accart}, {Aerts}, {Aguado}, {Ajaj}, {Altavilla}, {{\'A}lvarez},
  {{\'A}lvarez Cid-Fuentes}, {Alves}, {Anderson}, {Anglada Varela}, {Antoja},
  {Audard}, {Baines}, {Baker}, {Balaguer-N{\'u}{\~n}ez}, {Balbinot}, {Balog},
  {Barache}, {Barbato}, {Barros}, {Barstow}, {Bartolom{\'e}}, {Bassilana},
  {Bauchet}, {Baudesson-Stella}, {Becciani}, {Bellazzini}, {Bernet}, {Bertone},
  {Bianchi}, {Blanco-Cuaresma}, {Boch}, {Bombrun}, {Bossini}, {Bouquillon},
  {Bragaglia}, {Bramante}, {Breedt}, {Bressan}, {Brouillet}, {Bucciarelli},
  {Burlacu}, {Busonero}, {Butkevich}, {Buzzi}, {Caffau}, {Cancelliere},
  {C{\'a}novas}, {Cantat-Gaudin}, {Carballo}, {Carlucci}, {Carnerero},
  {Carrasco}, {Casamiquela}, {Castellani}, {Castro-Ginard}, {Castro Sampol},
  {Chaoul}, {Charlot}, {Chemin}, {Chiavassa}, {Cioni}, {Comoretto}, {Cooper},
  {Cornez}, {Cowell}, {Crifo}, {Crosta}, {Crowley}, {Dafonte}, {Dapergolas},
  {David}, \& {David}}]{GaiaCollaboration2021}
{Gaia Collaboration}, {Brown}, A.~G.~A., {Vallenari}, A., {et~al.} 2021,
  \bibinfo{title}{{Gaia Early Data Release 3. Summary of the contents and
  survey properties},} \aap, 649, A1, \dodoi{10.1051/0004-6361/202039657}

\bibitem[{M. {Garcia} {et~al.}(2021){Garcia}, {Evans}, {Bestenlehner},
  {Bouret}, {Castro}, {Cervi{\~n}o}, {Fullerton}, {Gieles}, {Herrero}, {de
  Koter}, {Lennon}, {van Loon}, {Martins}, {de Mink}, {Najarro}, {Negueruela},
  {Sana}, {Sim{\'o}n-D{\'\i}az}, {Sz{\'e}csi}, {Tramper}, {Vink}, \&
  {Wofford}}]{Garcia2021}
{Garcia}, M., {Evans}, C.~J., {Bestenlehner}, J.~M., {et~al.} 2021,
  \bibinfo{title}{{Massive stars in extremely metal-poor galaxies: a window
  into the past},} Experimental Astronomy, 51, 887,
  \dodoi{10.1007/s10686-021-09785-x}

\bibitem[{K.~V. {Getman} {et~al.}(2014){Getman}, {Feigelson}, \&
  {Kuhn}}]{Getman2014}
{Getman}, K.~V., {Feigelson}, E.~D., \& {Kuhn}, M.~A. 2014,
  \bibinfo{title}{{Core-Halo Age Gradients and Star Formation in the Orion
  Nebula and NGC 2024 Young Stellar Clusters},} \apj, 787, 109,
  \dodoi{10.1088/0004-637X/787/2/109}

\bibitem[{K.~V. {Getman} {et~al.}(2018){Getman}, {Feigelson}, {Kuhn}, {Bate},
  {Broos}, \& {Garmire}}]{Getman2018}
{Getman}, K.~V., {Feigelson}, E.~D., {Kuhn}, M.~A., {et~al.} 2018,
  \bibinfo{title}{{Intracluster age gradients in numerous young stellar
  clusters},} \mnras, 476, 1213, \dodoi{10.1093/mnras/sty302}

\bibitem[{K.~D. {Gordon} {et~al.}(2003){Gordon}, {Clayton}, {Misselt},
  {Landolt}, \& {Wolff}}]{Gordon2003}
{Gordon}, K.~D., {Clayton}, G.~C., {Misselt}, K.~A., {Landolt}, A.~U., \&
  {Wolff}, M.~J. 2003, \bibinfo{title}{{A Quantitative Comparison of the Small
  Magellanic Cloud, Large Magellanic Cloud, and Milky Way Ultraviolet to
  Near-Infrared Extinction Curves},} \apj, 594, 279, \dodoi{10.1086/376774}

\bibitem[{D.~A. {Gouliermis} {et~al.}(2007){Gouliermis}, {Quanz}, \&
  {Henning}}]{Gouliermis2007}
{Gouliermis}, D.~A., {Quanz}, S.~P., \& {Henning}, T. 2007,
  \bibinfo{title}{{Clustered Star Formation in the Small Magellanic Cloud. A
  Spitzer/IRAC View of the Star-Forming Region NGC 602/N 90},} \apj, 665, 306,
  \dodoi{10.1086/519308}

\bibitem[{D.~A. {Gouliermis} {et~al.}(2012){Gouliermis}, {Schmeja}, {Dolphin},
  {Gennaro}, {Tognelli}, \& {Prada Moroni}}]{Gouliermis2012}
{Gouliermis}, D.~A., {Schmeja}, S., {Dolphin}, A.~E., {et~al.} 2012,
  \bibinfo{title}{{The Clustered Nature of Star Formation. Pre-main-sequence
  Clusters in the Star-forming Region NGC 602/N90 in the Small Magellanic
  Cloud},} \apj, 748, 64, \dodoi{10.1088/0004-637X/748/1/64}

\bibitem[{T.~P. {Greene} {et~al.}(1994){Greene}, {Wilking}, {Andre}, {Young},
  \& {Lada}}]{Greene1994}
{Greene}, T.~P., {Wilking}, B.~A., {Andre}, P., {Young}, E.~T., \& {Lada},
  C.~J. 1994, \bibinfo{title}{{Further Mid-Infrared Study of the rho Ophiuchi
  Cloud Young Stellar Population: Luminosities and Masses of Pre--Main-Sequence
  Stars},} \apj, 434, 614, \dodoi{10.1086/174763}

\bibitem[{N. {Habel} {et~al.}(2024){Habel}, {Nally}, {Lenki{\'c}}, {Meixner},
  {De Marchi}, {Kavanagh}, {Fahrion}, {Nayak}, {Hirschauer}, {Jones}, {Biazzo},
  {Brandl}, {Jaspers}, {Pontoppidan}, {Robberto}, {Rogers}, {Sabbi}, {Sargent},
  {Soderblom}, \& {Zeidler}}]{Habel2024}
{Habel}, N., {Nally}, C., {Lenki{\'c}}, L., {et~al.} 2024,
  \bibinfo{title}{{Young Stellar Objects in NGC 346: A JWST NIRCam/MIRI Imaging
  Survey},} \apj, 971, 108, \dodoi{10.3847/1538-4357/ad5343}

\bibitem[{N. {Habel} {et~al.}(2025){Habel}, {Nayak}, {Kavanagh}, {Jones},
  {Meixner}, {De Marchi}, {Lenki{\'c}}, {Hirschauer}, {Biazzo}, {Jaspers},
  {Nally}, {Robberto}, {Rogers}, {Sabbi}, {Sargent}, \& {Zeidler}}]{Habel2025}
{Habel}, N., {Nayak}, O., {Kavanagh}, P.~J., {et~al.} 2025, \bibinfo{title}{{A
  Mid-infrared Spectroscopic Study of Young Stellar Objects in the SMC Region
  NGC 346: JWST Detects Dust, Accretion, Ices, and Outflows},} \apj, 995, 22,
  \dodoi{10.3847/1538-4357/ae0c14}

\bibitem[{R.~W. Hilditch {et~al.}(2005)Hilditch, Howarth, \&
  Harries}]{Hilditch2005}
Hilditch, R.~W., Howarth, I.~D., \& Harries, T.~J. 2005, \bibinfo{title}{{Forty
  eclipsing binaries in the Small Magellanic Cloud: Fundamental parameters and
  Cloud distance},} Monthly Notices of the Royal Astronomical Society, 357,
  304, \dodoi{10.1111/j.1365-2966.2005.08653.x}

\bibitem[{S. {Hony} {et~al.}(2015){Hony}, {Gouliermis}, {Galliano}, {Galametz},
  {Cormier}, {Chen}, {Dib}, {Hughes}, {Klessen}, {Roman-Duval}, {Smith},
  {Bernard}, {Bot}, {Carlson}, {Gordon}, {Indebetouw}, {Lebouteiller}, {Lee},
  {Madden}, {Meixner}, {Oliveira}, {Rubio}, {Sauvage}, \& {Wu}}]{Hony2015}
{Hony}, S., {Gouliermis}, D.~A., {Galliano}, F., {et~al.} 2015,
  \bibinfo{title}{{Star formation rates from young-star counts and the
  structure of the ISM across the NGC 346/N66 complex in the SMC},} \mnras,
  448, 1847, \dodoi{10.1093/mnras/stv107}

\bibitem[{J.~B. {Hutchings} {et~al.}(1991){Hutchings}, {Thompson}, {Cartledge},
  \& {Pazder}}]{Hutchings1991}
{Hutchings}, J.~B., {Thompson}, I.~B., {Cartledge}, S., \& {Pazder}, J. 1991,
  \bibinfo{title}{{A Study of the Young Massive Cluster N90 in the SMC},} \aj,
  101, 933, \dodoi{10.1086/115737}

\bibitem[{O.~C. {Jones} {et~al.}(2017){Jones}, {Meixner}, {Justtanont}, \&
  {Glasse}}]{Jones2017}
{Jones}, O.~C., {Meixner}, M., {Justtanont}, K., \& {Glasse}, A. 2017,
  \bibinfo{title}{{Probing the Dusty Stellar Populations of the Local Volume
  Galaxies with JWST/MIRI},} \apj, 841, 15, \dodoi{10.3847/1538-4357/aa6bf6}

\bibitem[{O.~C. {Jones} {et~al.}(2023){Jones}, {Nally}, {Habel}, {Lenki{\'c}},
  {Fahrion}, {Hirschauer}, {Chu}, {Meixner}, {De Marchi}, {Nayak}, {Robberto},
  {Sabbi}, {Zeidler}, {Alves de Oliveira}, {Beck}, {Biazzo}, {Brandl},
  {Giardino}, {Jerabkova}, {Keyes}, {Muzerolle}, {Panagia}, {Pontoppidan},
  {Rogers}, {Sargent}, \& {Soderblom}}]{Jones2023}
{Jones}, O.~C., {Nally}, C., {Habel}, N., {et~al.} 2023,
  \bibinfo{title}{{JWST/NIRCam detections of dusty subsolar-mass young stellar
  objects in the Small Magellanic Cloud},} Nature Astronomy, 7, 694,
  \dodoi{10.1038/s41550-023-01945-7}

\bibitem[{L. {Kewley} \& H.~A. {Kobulnicky}(2005){Kewley} \&
  {Kobulnicky}}]{Kewley2005}
{Kewley}, L., \& {Kobulnicky}, H.~A. 2005, in Astrophysics and Space Science
  Library, Vol. 329, Starbursts: From 30 Doradus to Lyman Break Galaxies, ed.
  R.~{de Grijs} \& R.~M. {Gonz{\'a}lez Delgado}, 307,
  \dodoi{10.1007/1-4020-3539-X_55}

\bibitem[{K.~H. {Knuth}(2006){Knuth}}]{Knuth2006}
{Knuth}, K.~H. 2006, \bibinfo{title}{{Optimal Data-Based Binning for
  Histograms},} arXiv e-prints, physics/0605197,
  \dodoi{10.48550/arXiv.physics/0605197}

\bibitem[{X.~P. {Koenig} {et~al.}(2008){Koenig}, {Allen}, {Gutermuth}, {Hora},
  {Brunt}, \& {Muzerolle}}]{Koenig2008}
{Koenig}, X.~P., {Allen}, L.~E., {Gutermuth}, R.~A., {et~al.} 2008,
  \bibinfo{title}{{Clustered and Triggered Star Formation in W5: Observations
  with Spitzer},} \apj, 688, 1142, \dodoi{10.1086/592322}

\bibitem[{P. {Kroupa}(2001){Kroupa}}]{Kroupa2001}
{Kroupa}, P. 2001, \bibinfo{title}{{On the variation of the initial mass
  function},} \mnras, 322, 231, \dodoi{10.1046/j.1365-8711.2001.04022.x}

\bibitem[{M.~A. {Kuhn} {et~al.}(2019){Kuhn}, {Hillenbrand}, {Sills},
  {Feigelson}, \& {Getman}}]{Kuhn2019}
{Kuhn}, M.~A., {Hillenbrand}, L.~A., {Sills}, A., {Feigelson}, E.~D., \&
  {Getman}, K.~V. 2019, \bibinfo{title}{{Kinematics in Young Star Clusters and
  Associations with Gaia DR2},} \apj, 870, 32, \dodoi{10.3847/1538-4357/aaef8c}

\bibitem[{C.~J. {Lada}(1987){Lada}}]{Lada1987}
{Lada}, C.~J. 1987, in IAU Symposium, Vol. 115, Star Forming Regions, ed.
  M.~{Peimbert} \& J.~{Jugaku}, 1

\bibitem[{J.~K. Lee {et~al.}(2005)Lee, Rolleston, Dufton, \& Ryans}]{Lee2005}
Lee, J.~K., Rolleston, W.~R., Dufton, P.~L., \& Ryans, R.~S. 2005,
  \bibinfo{title}{{Chemical compositions of four B-type supergiants in the SMC
  wing},} Astronomy and Astrophysics, 429, 1025,
  \dodoi{10.1051/0004-6361:20041345}

\bibitem[{L. {Lenki{\'c}} {et~al.}(2024){Lenki{\'c}}, {Nally}, {Jones},
  {Boyer}, {Kavanagh}, {Habel}, {Nayak}, {Hirschauer}, {Meixner}, {Sargent}, \&
  {Temim}}]{Lenkic2024}
{Lenki{\'c}}, L., {Nally}, C., {Jones}, O.~C., {et~al.} 2024,
  \bibinfo{title}{{A JWST/MIRI and NIRCam Analysis of the Young Stellar Object
  Population in the Spitzer I Region of NGC 6822},} \apj, 967, 110,
  \dodoi{10.3847/1538-4357/ad3f90}

\bibitem[{Y.-W. {Lin} {et~al.}(2024){Lin}, {Wu}, {Ling}, {Goto}, {Kim},
  {Kilerci}, {Hashimoto}, {Wang}, {Ho}, {Hsiao}, {Raquel}, \& {Uno}}]{Lin2023}
{Lin}, Y.-W., {Wu}, C. K.-W., {Ling}, C.-T., {et~al.} 2024,
  \bibinfo{title}{{Polycyclic aromatic hydrocarbon luminous galaxies in JWST
  CEERS data},} \mnras, 527, 11882, \dodoi{10.1093/mnras/stad3984}

\bibitem[{B. {Meena} {et~al.}(2025){Meena}, {Zeidler}, {Sabbi}, {Nota},
  {Pacifici}, \& {Jones}}]{Meena2025}
{Meena}, B., {Zeidler}, P., {Sabbi}, E., {et~al.} 2025,
  \bibinfo{title}{{Detection of a Deeply Embedded Protocluster Candidate in NGC
  602 with JWST},} \aj, 170, 262, \dodoi{10.3847/1538-3881/ae0713}

\bibitem[{S.~T. {Megeath} {et~al.}(2022){Megeath}, {Gutermuth}, \&
  {Kounkel}}]{Megeath2022}
{Megeath}, S.~T., {Gutermuth}, R.~A., \& {Kounkel}, M.~A. 2022,
  \bibinfo{title}{{Low Mass Stars as Tracers of Star and Cluster Formation},}
  \pasp, 134, 042001, \dodoi{10.1088/1538-3873/ac4c9c}

\bibitem[{A. {Mintz} {et~al.}(2021){Mintz}, {Hora}, \& {Winston}}]{Mintz2012}
{Mintz}, A., {Hora}, J.~L., \& {Winston}, E. 2021, \bibinfo{title}{{Testing
  Models of Triggered Star Formation with Young Stellar Objects in Cepheus
  OB4},} \aj, 162, 236, \dodoi{10.3847/1538-3881/ac2149}

\bibitem[{C. {Nally}(2023){Nally}}]{Nally2023}
{Nally}, C. 2023, \bibinfo{title}{{StarbugII: JWST PSF photometry for crowded
  fields},}, Astrophysics Source Code Library, record ascl:2309.012
  \doeprint{2309.012}

\bibitem[{C. {Nally} {et~al.}(2024){Nally}, {Jones}, {Lenki{\'c}}, {Habel},
  {Hirschauer}, {Meixner}, {Kavanagh}, {Boyer}, {Ferguson}, {Sargent}, \&
  et~al.}]{Nally2024}
{Nally}, C., {Jones}, O.~C., {Lenki{\'c}}, L., {et~al.} 2024,
  \bibinfo{title}{{JWST MIRI and NIRCam unveil previously unseen infrared
  stellar populations in NGC 6822},} \mnras, 531, 183,
  \dodoi{10.1093/mnras/stae1163}

\bibitem[{O. {Nayak} {et~al.}(2023){Nayak}, {Green}, {Hirschauer},
  {Indebetouw}, {Meixner}, {Wong}, {Chevance}, {De Marchi}, {Lebouteiller},
  {Lee}, {Looney}, {Madden}, {Roman-Duval}, {Fukui}, {Hacar}, {Jameson},
  {Kalari}, {Oudshoorn}, {Rubio}, \& {Sabbi}}]{Nayak2023}
{Nayak}, O., {Green}, A., {Hirschauer}, A.~S., {et~al.} 2023,
  \bibinfo{title}{{Massive Star Formation in the Tarantula Nebula},} \apj, 944,
  26, \dodoi{10.3847/1538-4357/acac8b}

\bibitem[{O. {Nayak} {et~al.}(2024{\natexlab{a}}){Nayak}, {Hirschauer},
  {Kavanagh}, {Meixner}, {Chu}, {Habel}, {Jones}, {Lenki{\'c}}, {Nally},
  {Reiter}, {Robberto}, \& {Sargent}}]{Nayak2024a}
{Nayak}, O., {Hirschauer}, A.~S., {Kavanagh}, P.~J., {et~al.}
  2024{\natexlab{a}}, \bibinfo{title}{{JWST Mid-infrared Spectroscopy Resolves
  Gas, Dust, and Ice in Young Stellar Objects in the Large Magellanic Cloud},}
  \apj, 963, 94, \dodoi{10.3847/1538-4357/ad18bc}

\bibitem[{O. {Nayak} {et~al.}(2024{\natexlab{b}}){Nayak}, {Nally},
  {Hirschauer}, {Jones}, {Jaspers}, {Lenki{\'c}}, {Meixner}, {Habel}, {Reiter},
  {Chu}, {Kavanagh}, {Robberto}, \& {Sargent}}]{Nayak2024b}
{Nayak}, O., {Nally}, C., {Hirschauer}, A.~S., {et~al.} 2024{\natexlab{b}},
  \bibinfo{title}{{Embedded Young Stellar Objects near H72.97-69.39: A Forming
  Super Star Cluster in N79},} \apj, 975, 262, \dodoi{10.3847/1538-4357/ad7baf}

\bibitem[{L. {Nigra} {et~al.}(2008){Nigra}, {Gallagher}, {Smith},
  {Stanimirovi{\'c}}, {Nota}, \& {Sabbi}}]{Nigra2008}
{Nigra}, L., {Gallagher}, J.~S., {Smith}, L.~J., {et~al.} 2008,
  \bibinfo{title}{{NGC 602 Environment, Kinematics and Origins},} \pasp, 120,
  972, \dodoi{10.1086/592236}

\bibitem[{T.~J. {O'Neill} {et~al.}(2022){O'Neill}, {Indebetouw}, {Sandstrom},
  {Bolatto}, {Jameson}, {Carlson}, {Finn}, {Meixner}, {Sabbi}, \&
  {Sewi{\l}o}}]{ONeill2022}
{O'Neill}, T.~J., {Indebetouw}, R., {Sandstrom}, K., {et~al.} 2022,
  \bibinfo{title}{{Sequential Star Formation in the Young SMC Region NGC 602:
  Insights from ALMA},} \apj, 938, 82, \dodoi{10.3847/1538-4357/ac8d93}

\bibitem[{M.~D. {Perrin} {et~al.}(2015){Perrin}, {Long}, {Sivaramakrishnan},
  {Lajoie}, {Elliot}, {Pueyo}, \& {Albert}}]{Perrin2015}
{Perrin}, M.~D., {Long}, J., {Sivaramakrishnan}, A., {et~al.} 2015,
  \bibinfo{title}{{WebbPSF: James Webb Space Telescope PSF Simulation Tool},},
  Astrophysics Source Code Library, record ascl:1504.007

\bibitem[{A.~M. {Price-Whelan} {et~al.}(2018){Price-Whelan}, {Sip{\H{o}}cz},
  {G{\"u}nther}, {Lim}, {Crawford}, {Conseil}, {Shupe}, {Craig}, {Dencheva},
  {Ginsburg}, {VanderPlas}, {Bradley}, {P{\'e}rez-Su{\'a}rez}, {de Val-Borro},
  {Paper Contributors}, {Aldcroft}, {Cruz}, {Robitaille}, {Tollerud},
  {Coordination Committee}, {Ardelean}, {Babej}, {Bach}, {Bachetti}, {Bakanov},
  {Bamford}, {Barentsen}, {Barmby}, {Baumbach}, {Berry}, {Biscani}, {Boquien},
  {Bostroem}, {Bouma}, {Brammer}, {Bray}, {Breytenbach}, {Buddelmeijer},
  {Burke}, {Calderone}, {Cano Rodr{\'\i}guez}, {Cara}, {Cardoso}, {Cheedella},
  {Copin}, {Corrales}, {Crichton}, {D{\textquoteright}Avella}, {Deil},
  {Depagne}, {Dietrich}, {Donath}, {Droettboom}, {Earl}, {Erben}, {Fabbro},
  {Ferreira}, {Finethy}, {Fox}, {Garrison}, {Gibbons}, {Goldstein}, {Gommers},
  {Greco}, {Greenfield}, {Groener}, {Grollier}, {Hagen}, {Hirst}, {Homeier},
  {Horton}, {Hosseinzadeh}, {Hu}, {Hunkeler}, {Ivezi{\'c}}, {Jain}, {Jenness},
  {Kanarek}, {Kendrew}, {Kern}, {Kerzendorf}, {Khvalko}, {King}, {Kirkby},
  {Kulkarni}, {Kumar}, {Lee}, {Lenz}, {Littlefair}, {Ma}, {Macleod},
  {Mastropietro}, {McCully}, {Montagnac}, {Morris}, {Mueller}, {Mumford},
  {Muna}, {Murphy}, {Nelson}, {Nguyen}, {Ninan}, {N{\"o}the}, {Ogaz}, {Oh},
  {Parejko}, {Parley}, {Pascual}, {Patil}, {Patil}, {Plunkett}, {Prochaska},
  {Rastogi}, {Reddy Janga}, {Sabater}, {Sakurikar}, {Seifert}, {Sherbert},
  {Sherwood-Taylor}, {Shih}, {Sick}, {Silbiger}, {Singanamalla}, {Singer},
  {Sladen}, {Sooley}, {Sornarajah}, {Streicher}, {Teuben}, {Thomas},
  {Tremblay}, {Turner}, {Terr{\'o}n}, {van Kerkwijk}, {de la Vega}, {Watkins},
  {Weaver}, {Whitmore}, {Woillez}, {Zabalza}, \& {Contributors}}]{astropy:2018}
{Price-Whelan}, A.~M., {Sip{\H{o}}cz}, B.~M., {G{\"u}nther}, H.~M., {et~al.}
  2018, \bibinfo{title}{{The Astropy Project: Building an Open-science Project
  and Status of the v2.0 Core Package},} \aj, 156, 123,
  \dodoi{10.3847/1538-3881/aabc4f}

\bibitem[{V. {Ramachandran} {et~al.}(2019){Ramachandran}, {Hamann}, {Oskinova},
  {Gallagher}, {Hainich}, {Shenar}, {Sander}, {Todt}, \&
  {Fulmer}}]{Ramachandran2019}
{Ramachandran}, V., {Hamann}, W.~R., {Oskinova}, L.~M., {et~al.} 2019,
  \bibinfo{title}{{Testing massive star evolution, star formation history, and
  feedback at low metallicity. Spectroscopic analysis of OB stars in the SMC
  Wing},} \aap, 625, A104, \dodoi{10.1051/0004-6361/201935365}

\bibitem[{A. {Rest} {et~al.}(2023){Rest}, {Roberts-Pierel}, {Correnti},
  {Hilbert}, {Canipe}, \& {Sunnquist}}]{Rest2023}
{Rest}, A., {Roberts-Pierel}, J., {Correnti}, M., {et~al.} 2023, in American
  Astronomical Society Meeting Abstracts, Vol. 241, American Astronomical
  Society Meeting Abstracts \#241, 358.02

\bibitem[{T.~P. Robitaille(2017)Robitaille}]{Robitaille2017}
Robitaille, T.~P. 2017, \bibinfo{title}{{A modular set of synthetic spectral
  energy distributions for young stellar objects},} Astronomy and Astrophysics,
  600, \dodoi{10.1051/0004-6361/201425486}

\bibitem[{T.~P. {Robitaille} {et~al.}(2006){Robitaille}, {Whitney},
  {Indebetouw}, {Wood}, \& {Denzmore}}]{Robitaille2006}
{Robitaille}, T.~P., {Whitney}, B.~A., {Indebetouw}, R., {Wood}, K., \&
  {Denzmore}, P. 2006, \bibinfo{title}{{Interpreting Spectral Energy
  Distributions from Young Stellar Objects. I. A Grid of 200,000 YSO Model
  SEDs},} \apjs, 167, 256, \dodoi{10.1086/508424}

\bibitem[{J. Roman-Duval {et~al.}(2014)Roman-Duval, Gordon, Meixner, Bot,
  Bolatto, Hughes, Wong, Babler, Bernard, Clayton, Fukui, Galametz, Galliano,
  Glover, Hony, Israel, Jameson, Lebouteiller, Lee, Li, Madden, Misselt,
  Montiel, Okumura, Onishi, Panuzzo, Reach, Remy-Ruyer, Robitaille, Rubio,
  Sauvage, Seale, Sewilo, Staveley-Smith, \& Zhukovska}]{RomanDuval2014}
Roman-Duval, J., Gordon, K.~D., Meixner, M., {et~al.} 2014,
  \bibinfo{title}{{DUST AND GAS IN THE MAGELLANIC CLOUDS FROM THE HERITAGE
  HERSCHEL KEY PROJECT. II. GAS-TO-DUST RATIO VARIATIONS ACROSS INTERSTELLAR
  MEDIUM PHASES},} The Astrophysical Journal, 797, 86,
  \dodoi{10.1088/0004-637X/797/2/86}

\bibitem[{A. {Rottensteiner} {et~al.}(2026){Rottensteiner}, {Petr-Gotzens},
  {Meingast}, {Alves}, {Bertin}, {Bouy}, {Piecka}, {Ratzenb{\"o}ck}, \&
  {Socci}}]{Rottensteiner2026}
{Rottensteiner}, A., {Petr-Gotzens}, M.~G., {Meingast}, S., {et~al.} 2026,
  \bibinfo{title}{{Kinematics of young stellar objects in NGC 2024 based on
  infrared proper motions},} \aap, 706, A210,
  \dodoi{10.1051/0004-6361/202557533}

\bibitem[{S.~C. {Russell} \& M.~A. {Dopita}(1992){Russell} \&
  {Dopita}}]{Russell1992}
{Russell}, S.~C., \& {Dopita}, M.~A. 1992, \bibinfo{title}{{Abundances of the
  Heavy Elements in the Magellanic Clouds. III. Interpretation of Results},}
  \apj, 384, 508, \dodoi{10.1086/170893}

\bibitem[{M. {Schmalzl} {et~al.}(2008){Schmalzl}, {Gouliermis}, {Dolphin}, \&
  {Henning}}]{Schmalzl2008}
{Schmalzl}, M., {Gouliermis}, D.~A., {Dolphin}, A.~E., \& {Henning}, T. 2008,
  \bibinfo{title}{{The Initial Mass Function of the Stellar Association NGC 602
  in the Small Magellanic Cloud with Hubble Space Telescope ACS Observations},}
  \apj, 681, 290, \dodoi{10.1086/588722}

\bibitem[{F.~R.~N. {Schneider} {et~al.}(2018){Schneider}, {Sana}, {Evans},
  {Bestenlehner}, {Castro}, {Fossati}, {Gr{\"a}fener}, {Langer},
  {Ram{\'\i}rez-Agudelo}, {Sab{\'\i}n-Sanjuli{\'a}n}, {Sim{\'o}n-D{\'\i}az},
  {Tramper}, {Crowther}, {de Koter}, {de Mink}, {Dufton}, {Garcia}, {Gieles},
  {H{\'e}nault-Brunet}, {Herrero}, {Izzard}, {Kalari}, {Lennon}, {Ma{\'\i}z
  Apell{\'a}niz}, {Markova}, {Najarro}, {Podsiadlowski}, {Puls}, {Taylor}, {van
  Loon}, {Vink}, \& {Norman}}]{Schneider2018}
{Schneider}, F.~R.~N., {Sana}, H., {Evans}, C.~J., {et~al.} 2018,
  \bibinfo{title}{{An excess of massive stars in the local 30 Doradus
  starburst},} Science, 359, 69, \dodoi{10.1126/science.aan0106}

\bibitem[{D.~W. {Scott}(2015){Scott}}]{Scott2015}
{Scott}, D.~W. 2015, {Multivariate Density Estimation: Theory, Practice, and
  Visualization}

\bibitem[{M. {Sewi{\l}o} {et~al.}(2013){Sewi{\l}o}, {Carlson}, {Seale},
  {Indebetouw}, {Meixner}, {Whitney}, {Robitaille}, {Oliveira}, {Gordon},
  {Meade}, {Babler}, {Hora}, {Block}, {Misselt}, {van Loon}, {Chen},
  {Churchwell}, \& {Shiao}}]{Sewilo2013}
{Sewi{\l}o}, M., {Carlson}, L.~R., {Seale}, J.~P., {et~al.} 2013,
  \bibinfo{title}{{Surveying the Agents of Galaxy Evolution in the Tidally
  Stripped, Low Metallicity Small Magellanic Cloud (SAGE-SMC). III. Young
  Stellar Objects},} \apj, 778, 15, \dodoi{10.1088/0004-637X/778/1/15}

\bibitem[{I. {Shivaei} {et~al.}(2024){Shivaei}, {Alberts}, {Florian}, {Rieke},
  {Wuyts}, {Bodansky}, {Bunker}, {Cameron}, {Curti}, {D'Eugenio},
  {Dudzevi{\v{c}}i{\={u}}t{\.{e}}}, {Ji}, {Johnson}, {Kramarenko}, {Lyu},
  {Matthee}, {Morrison}, {Naidu}, {P{\'e}rez-Gonz{\'a}lez}, {Reddy},
  {Robertson}, {Sun}, {Tacchella}, {Whitaker}, {Williams}, {Willmer},
  {Witstok}, {Xiao}, \& {Zhu}}]{Shivaei2024}
{Shivaei}, I., {Alberts}, S., {Florian}, M., {et~al.} 2024, \bibinfo{title}{{A
  new census of dust and polycyclic aromatic hydrocarbons at z = 0.7─2 with
  JWST MIRI},} \aap, 690, A89, \dodoi{10.1051/0004-6361/202449579}

\bibitem[{N. {Smith} \& K.~J. {Brooks}(2007){Smith} \& {Brooks}}]{Smith2007}
{Smith}, N., \& {Brooks}, K.~J. 2007, \bibinfo{title}{{A census of the Carina
  Nebula - II. Energy budget and global properties of the nebulosity},} \mnras,
  379, 1279, \dodoi{10.1111/j.1365-2966.2007.12021.x}

\bibitem[{ {Smithsonian Astrophysical Observatory}(2000){Smithsonian
  Astrophysical Observatory}}]{ds92000}
{Smithsonian Astrophysical Observatory}. 2000, \bibinfo{title}{{SAOImage DS9: A
  utility for displaying astronomical images in the X11 window environment},}
  \doeprint{0003.002}

\bibitem[{S. {Stanimirovic} {et~al.}(2000){Stanimirovic}, {Staveley-Smith},
  {van der Hulst}, {Bontekoe}, {Kester}, \& {Jones}}]{Stanimirovic2000}
{Stanimirovic}, S., {Staveley-Smith}, L., {van der Hulst}, J.~M., {et~al.}
  2000, \bibinfo{title}{{Cool dust and gas in the Small Magellanic Cloud},}
  \mnras, 315, 791, \dodoi{10.1046/j.1365-8711.2000.03480.x}

\bibitem[{G. Van~Rossum \& F.~L. Drake(2009)Van~Rossum \&
  Drake}]{VanRossum2009}
Van~Rossum, G., \& Drake, F.~L. 2009, Python 3 Reference Manual (Scotts Valley,
  CA: CreateSpace)

\bibitem[{P. Virtanen {et~al.}(2020)Virtanen, Gommers, Oliphant, Haberland,
  Reddy, Cournapeau, Burovski, Peterson, Weckesser, Bright, {van der Walt},
  Brett, Wilson, Millman, Mayorov, Nelson, Jones, Kern, Larson, Carey, Polat,
  Feng, Moore, {VanderPlas}, Laxalde, Perktold, Cimrman, Henriksen, Quintero,
  Harris, Archibald, Ribeiro, Pedregosa, {van Mulbregt}, \& {SciPy 1.0
  Contributors}}]{2020SciPy-NMeth}
Virtanen, P., Gommers, R., Oliphant, T.~E., {et~al.} 2020,
  \bibinfo{title}{{{SciPy} 1.0: Fundamental Algorithms for Scientific Computing
  in Python},} Nature Methods, 17, 261, \dodoi{10.1038/s41592-019-0686-2}

\bibitem[{J. {Wen} {et~al.}(2025){Wen}, {Chen}, {Gao}, {Li}, {Yang}, \&
  {Jiang}}]{Wen2025}
{Wen}, J., {Chen}, B., {Gao}, J., {et~al.} 2025, \bibinfo{title}{{Evidence of
  triggered star formation in the Pillars of Creation from JWST observations},}
  Nature Astronomy, 9, 1845, \dodoi{10.1038/s41550-025-02683-8}

\bibitem[{B.~A. {Whitney} {et~al.}(2008){Whitney}, {Sewilo}, {Indebetouw},
  {Robitaille}, {Meixner}, {Gordon}, {Meade}, {Babler}, {Harris}, {Hora},
  {Bracker}, {Povich}, {Churchwell}, {Engelbracht}, {For}, {Block}, {Misselt},
  {Vijh}, {Leitherer}, {Kawamura}, {Blum}, {Cohen}, {Fukui}, {Mizuno},
  {Mizuno}, {Srinivasan}, {Tielens}, {Volk}, {Bernard}, {Boulanger}, {Frogel},
  {Gallagher}, {Gorjian}, {Kelly}, {Latter}, {Madden}, {Kemper}, {Mould},
  {Nota}, {Oey}, {Olsen}, {Onishi}, {Paladini}, {Panagia}, {Perez-Gonzalez},
  {Reach}, {Shibai}, {Sato}, {Smith}, {Staveley-Smith}, {Ueta}, {Van Dyk},
  {Werner}, {Wolff}, \& {Zaritsky}}]{Whitney2008}
{Whitney}, B.~A., {Sewilo}, M., {Indebetouw}, R., {et~al.} 2008,
  \bibinfo{title}{{Spitzer Sage Survey of the Large Magellanic Cloud. III. Star
  Formation and \raisebox{-0.5ex}\textasciitilde1000 New Candidate Young
  Stellar Objects},} \aj, 136, 18, \dodoi{10.1088/0004-6256/136/1/18}

\bibitem[{P. {Zeidler} {et~al.}(2021){Zeidler}, {Jones}, {Nota}, {Pacifici}, \&
  {Sabbi}}]{Zeidler2021}
{Zeidler}, P., {Jones}, O., {Nota}, A., {Pacifici}, C., \& {Sabbi}, E. 2021,
  \bibinfo{title}{{NGC 602 in the SMC, as seen by Webb ? progressive star
  formation under extraordinary conditions?},}, JWST Proposal. Cycle 1, ID.
  \#2662

\bibitem[{P. {Zeidler} {et~al.}(2024){Zeidler}, {Sabbi}, {Nota}, {Manjavacas},
  {Jones}, \& {Pacifici}}]{Zeidler2024}
{Zeidler}, P., {Sabbi}, E., {Nota}, A., {et~al.} 2024,
  \bibinfo{title}{{Discovering Subsolar Metallicity Brown Dwarf Candidates in
  the Small Magellanic Cloud},} \apj, 975, 18, \dodoi{10.3847/1538-4357/ad779e}

\end{thebibliography}
\bibliographystyle{aasjournalv7}

\appendix
\section{Flux offset correction}\label{sec:apendix}

Here we describe the procedure used to correct the flux offsets observed between consecutive exposures within the same pointing, as mentioned in Section~\ref{sec:data}.

\begin{figure*}[ht!]
\centering
\includegraphics[width=\textwidth]{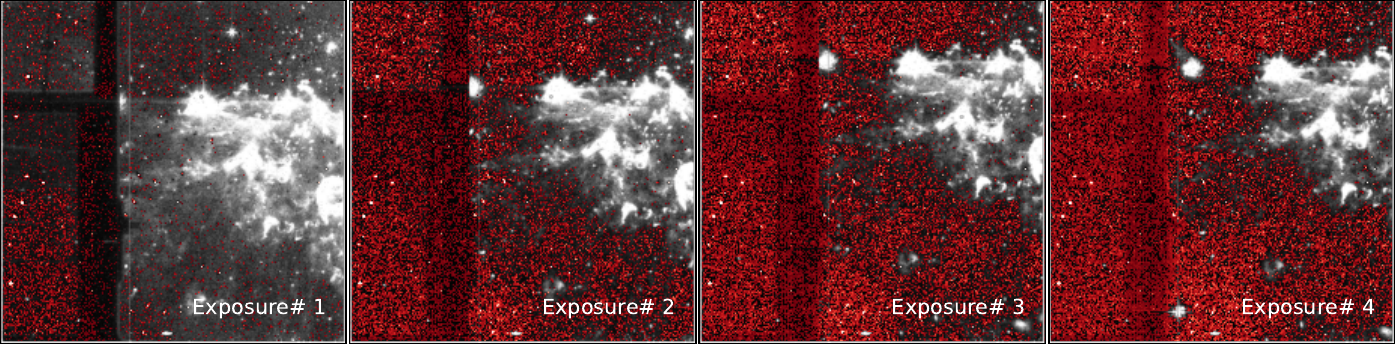}\\
\vspace{10pt}
\includegraphics[width=\textwidth]{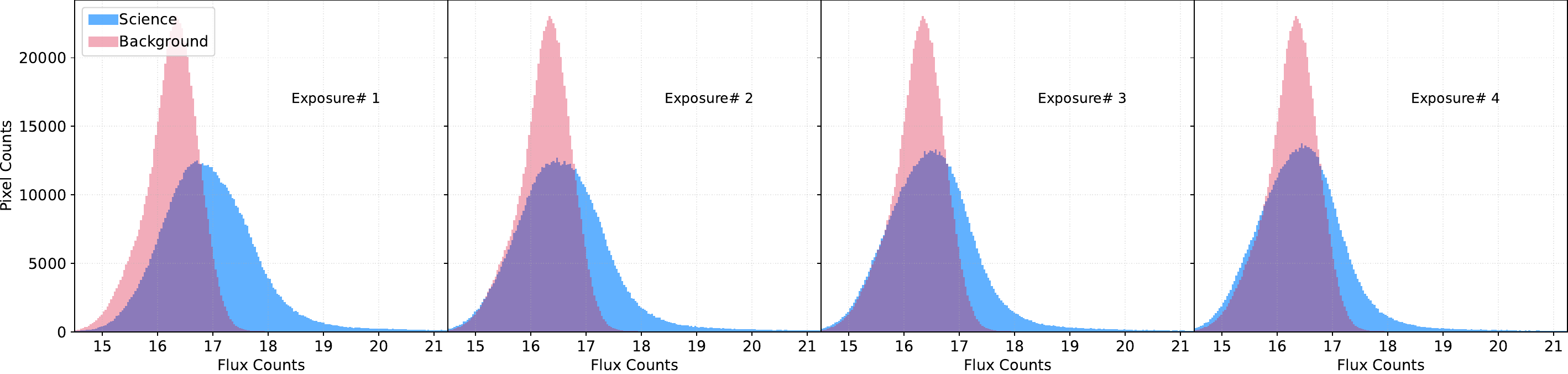}\\
\vspace{10pt}
\includegraphics[width=\textwidth]{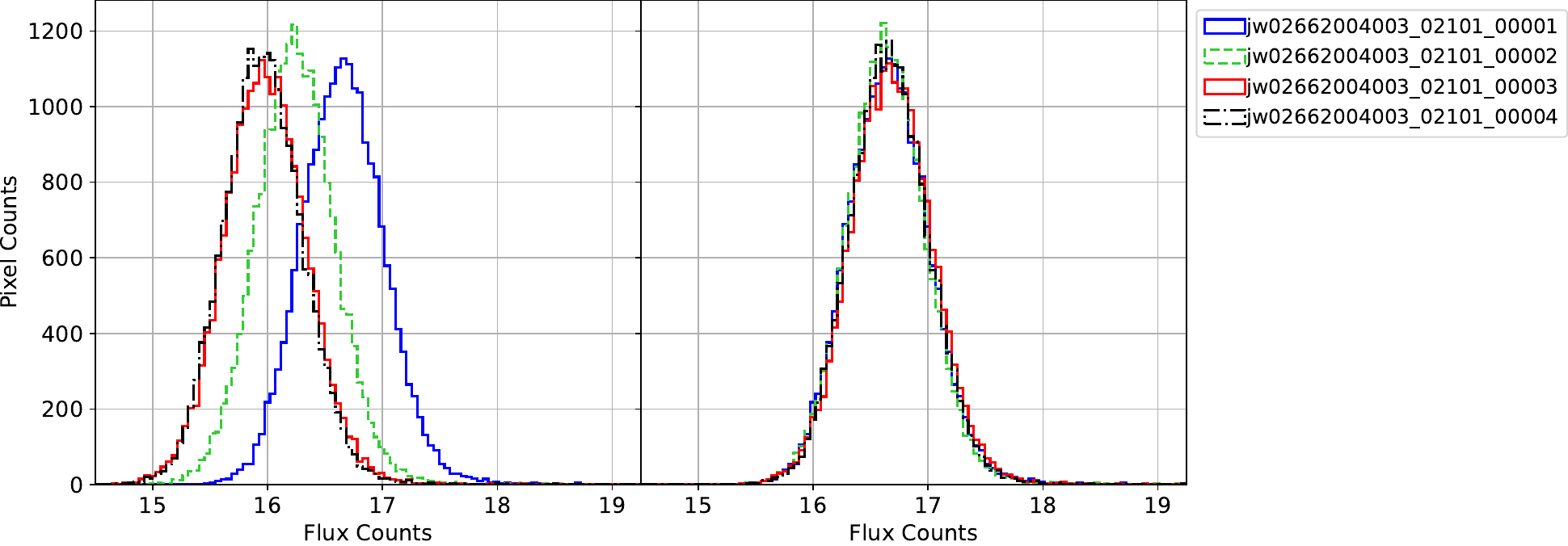}
\caption{An example of the flux offset correction procedure applied to our observations during data reduction and calibration. The top panel shows the 
background subtracted \_cal.fits images of the same tile/pointing (\#3 i.e jw02662004003$*$) of the science (cluster) field without the correction factor applied. The middle panels shows systematic shift in the flux/count distributions between consecutive exposures. The pink histogram corresponds to the combined background image, while the blue histograms show the science-field distributions for the individual exposures. In the bottom panel, the left figure shows the measured offsets in an emission-free `sky' region before correction, while the right figure shows the aligned distributions after applying the offset corrections relative to the first exposure. The exposure labels 1, 2, 3, and 4 in the top panel correspond to exposures \_00001, \_00002, \_00003, and \_00005, respectively as given in the legend on the right.
} 
\label{fig:app_fluxoffset}
\end{figure*}

While comparing the flux distributions of the .rate files (output of \texttt{calwebb.image1} step) of the science (cluster) field and the background field, we noticed a systematic decrease in the average image counts between consecutive exposures taken within the same sky region. An example of this is shown in Figure~\ref{fig:app_fluxoffset} for the pointing `jw02662004003'. The combined background image used during the \texttt{calwebb.image2} processing step was created by median-combining the four dedicated background-field exposures using a sigma-clipping threshold of 1$\sigma$, which effectively removes bright background galaxies and produces a smooth background frame for subtraction from the science exposures. Because this same combined background frame is subtracted from each exposure, any relative decrease in the science-frame background level becomes increasingly noticeable in later exposures. This effect is particularly evident relative to the combined background frame (as shown in the Figure~\ref{fig:app_fluxoffset}), which remains fixed throughout the reduction process. As a result, later exposures show progressively stronger background over-subtraction.

To correct for this effect, we selected an emission-free `sky' region in each pointing that was sufficiently large to capture the background flux fluctuations. We then constructed histograms of the pixel-flux distributions, which are approximately Gaussian, as shown in the lower-left panel of Figure~\ref{fig:app_fluxoffset} for the chosen `sky' region. Using the first exposure as the reference baseline, we measured the relative count offsets for all subsequent exposures and applied additive corrections to align their background levels, as shown in the lower-right panel of Figure~\ref{fig:app_fluxoffset}.

We also reported this issue to the JWST Help Desk, who independently investigated the effect and suggested that it could be related to small thermal variations in the instrument during the observations.
%Peter:working theory is that this is caused by small thermal changes with time.

\begin{comment}
\setlength{\tabcolsep}{0.11in}
\begin{deluxetable*}{lcccc}[ht!]
\tablecaption{\label{tab:pointing_bounds}}
\tablehead{
\colhead{Pointing ID} &
\colhead{RA$_{\rm min}$} &
\colhead{RA$_{\rm max}$} &
\colhead{DEC$_{\rm min}$} &
\colhead{DEC$_{\rm max}$}
}
\startdata
jw02662004001 & 22.3322624 & 22.3179191 & -73.5705009 & -73.5763932 \\
jw02662004002 & 22.4565113 & 22.4418534 & -73.5724507 & -73.5783194 \\
jw02662004003 & 22.3930348 & 22.3802117 & -73.5443938 & -73.5500535 \\
jw02662004004 & 22.3685672 & 22.3540892 & -73.5444484 & -73.5504773 \\
\enddata
\tablecomments{Spatial boundaries of the empty sky regions used to apply flux offset between exposures in each of the four JWST MIRI pointings. The same sky regions was used for all filters. However the offsets were calculated seperately in each filter.}
\end{deluxetable*}
    
\end{comment}

%%%%%%%%%%%%%%%%%%%%%%%%%%%%%%%%%%%%%%%%%%%%%%%
%%%%%%%%%%%%%%%%%%%%%%%%%%%%%%%%%%%%%%%%%%%%%%

\section{Effect of diffuse emission on completeness}\label{app:nebulosity}

To quantify the effect of the spatially varying diffuse emission on our completeness, we assigned each source the local background surface brightness from the \texttt{starbug2} F770W background map at its position. To separate this effect from variations in survey depth, we restricted the comparison to sources where the F770W exposure weight is within 20\% of its median value, excluding the mosaic edges and the regions of overlapping exposures. We divided the sources into three equal-number groups at the 33rd and 67th percentiles of the local background (0.14 and 0.35~MJy~sr$^{-1}$).

\begin{figure*}
\centering
\includegraphics[width=\textwidth]{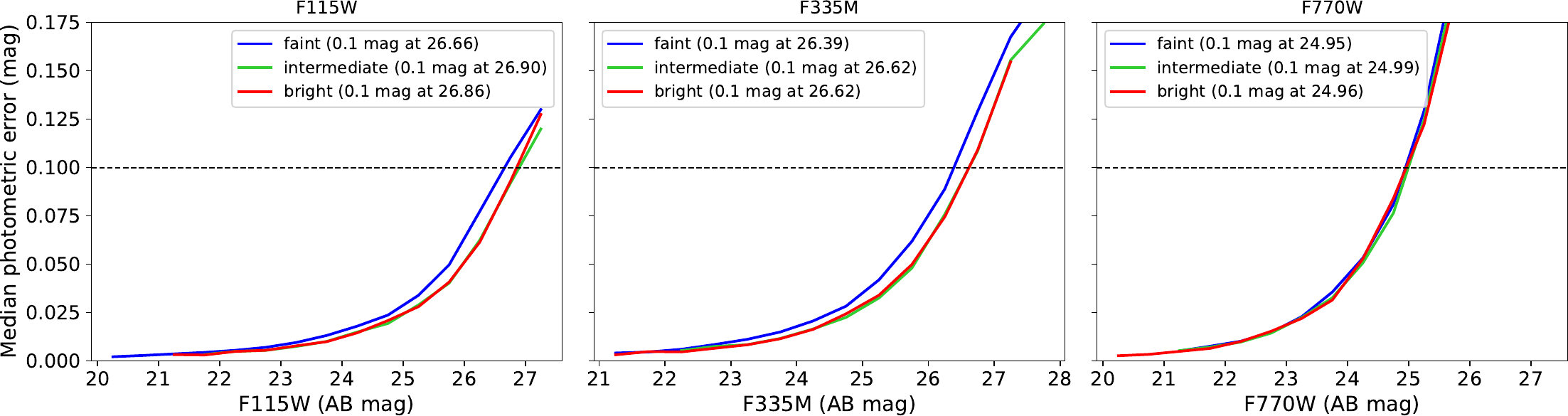}
\includegraphics[width=\textwidth]{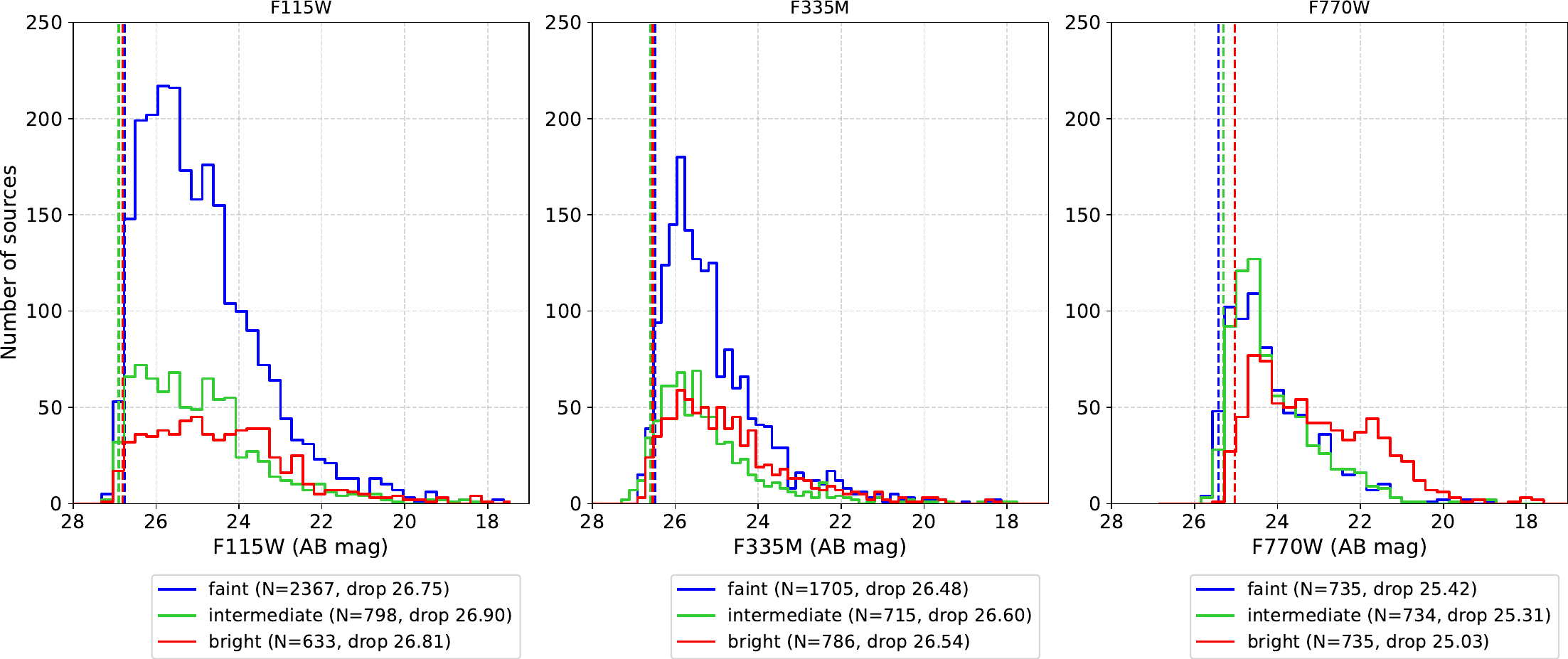}\vspace{2ex}
\includegraphics[width=0.42\textwidth]{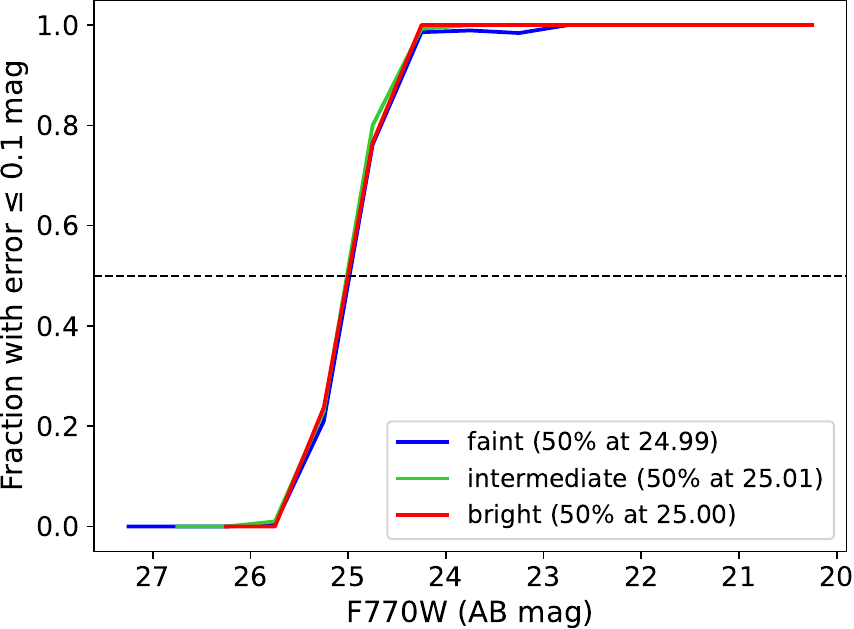}
\includegraphics[width=0.55\linewidth]{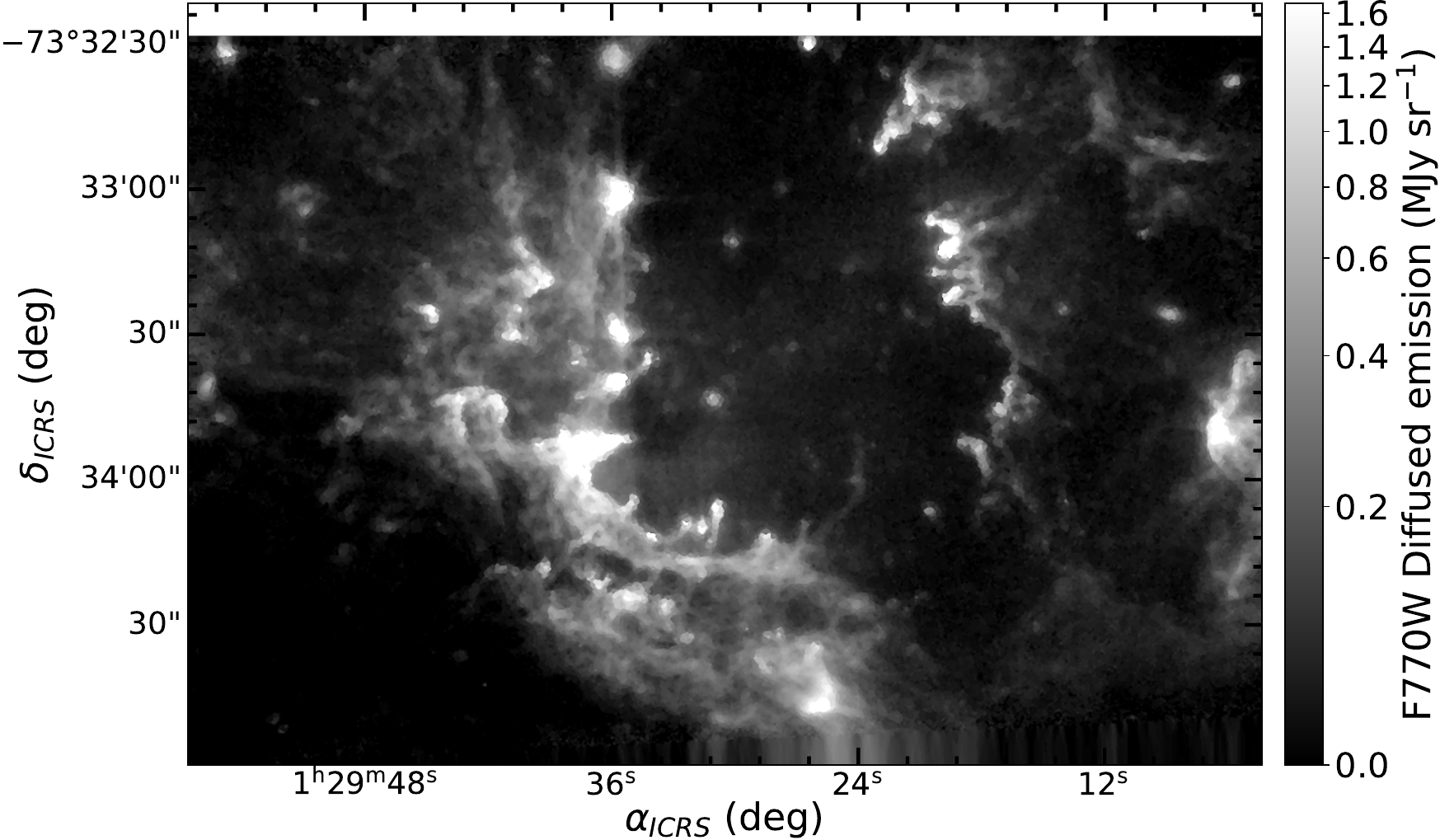}
\caption{Dependence of the photometry on the local diffuse emission, for sources in three equal-number groups of local F770W background surface brightness (faint: $<$0.14, intermediate: 0.14--0.35, bright: $>$0.35~MJy~sr$^{-1}$).Top: median photometric error versus magnitude; the dashed line marks the adopted 0.1~mag threshold. Middle: luminosity functions; dashed vertical lines mark where the counts fall to half their peak value. Bottom left: fraction of F770W detections with photometric errors $\leq$0.1~mag. Bottom right: F770W diffused map produced by \texttt{starbug2 --background} step.}
%F770W exposure-time map. The overlapping dithered exposures produce the deeper cross-shaped region, and the mosaic edges are shallower. The analysis in this appendix is restricted to sources in the four regions of approximately uniform exposure.
\label{fig:nebulosity}
\end{figure*}

Figure~\ref{fig:nebulosity} shows the results of this analysis. In F770W, the median photometric error reaches the adopted 0.1~mag threshold at faint end in all three groups, and the fraction of detected sources satisfying this threshold is independent of the local background at all magnitudes, falling to 50\% at 25.00$\pm$0.01~mag in each group. The F770W luminosity function of sources on the brightest emission turns over $\sim$0.3--0.4~mag brighter than the others, but this group contains a larger fraction of bright (F770W~$<$~22~mag) sources; since its pass fraction is identical to that of the other groups at every magnitude, the shift reflects this different magnitude distribution rather than reduced sensitivity.

\section{Multiband cutouts of MIR-only YSO candidates}\label{app:cutouts}

\begin{figure*}
\centering
\includegraphics[width=\textwidth]{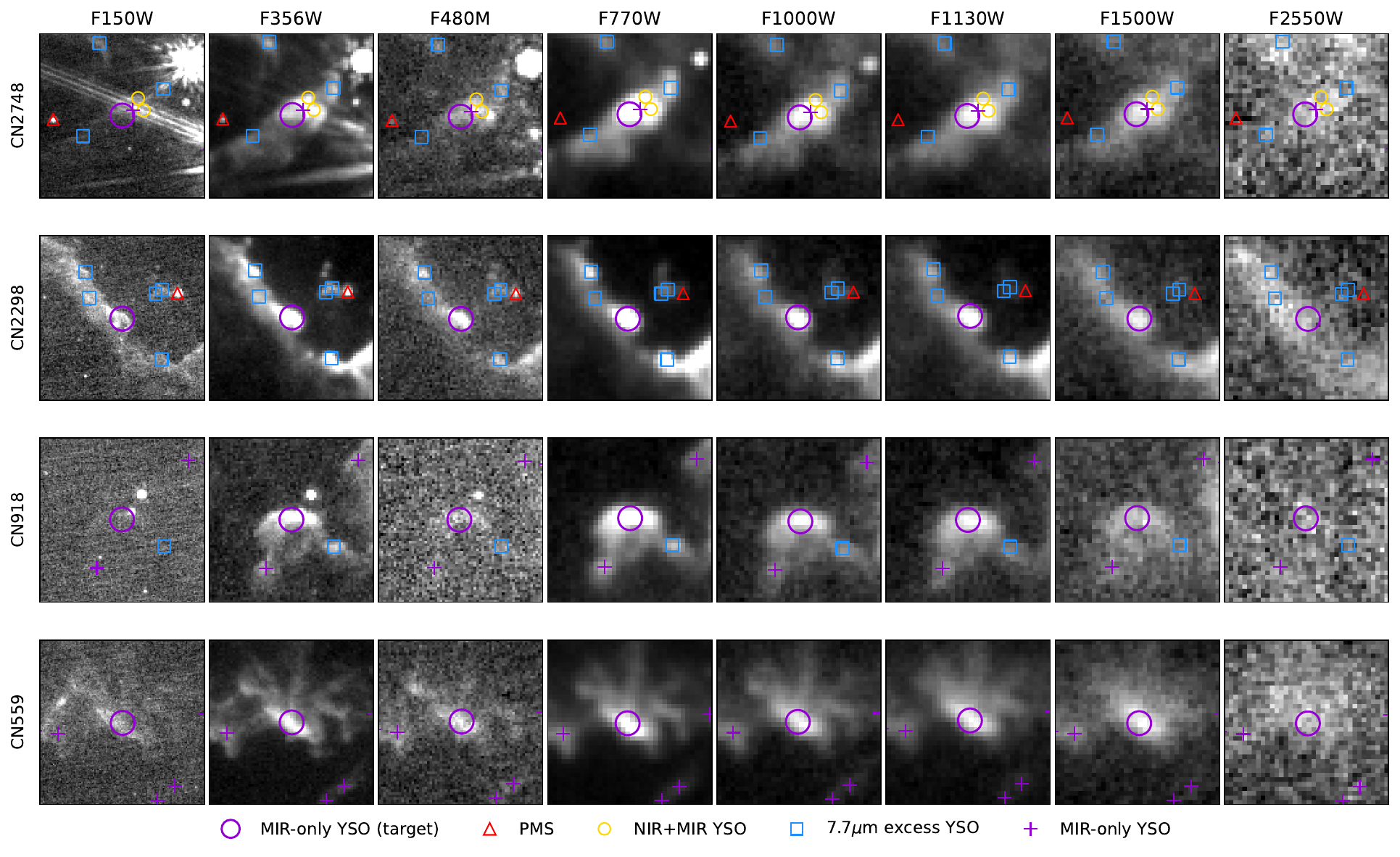}
\caption{Multiband cutouts (4\arcsec$\times$4\arcsec) of representative MIR-only YSO candidates (large purple circles). Other classified sources are marked as in Figure~\ref{fig:kde}. Many candidates are embedded in bright PAH nebulosity, and some show faint emission in the NIRCam bands that was not extracted as point sources. Source IDs refer to Table~\ref{tab:mrt}.}
\label{fig:mironly_cutouts}
\end{figure*}

Figure~\ref{fig:mironly_cutouts} shows multiband cutouts of five representative MIR-only candidates. Some appear as compact sources in the MIRI bands (e.g., CN559 and CN2808), while many are embedded in bright PAH (7.7 and 11.3\micron) nebulosity, and their emission is difficult to separate from it. Some candidates also show faint emission in the NIRCam bands that was not extracted as point sources, likely because of the surrounding nebulosity. For CN2748, the F1500W and F2550W emission lies between it and a neighboring source and is not assigned to either, illustrating the blending at the longest wavelengths discussed in Section~\ref{subsec:phot}. We therefore regard the MIR-only sample as an upper limit on the embedded protostellar population.

\section{Nebular contamination to the 7.7\micron~excess sources} \label{app:pah77}

\begin{figure}
    \centering
    \includegraphics[width=\linewidth]{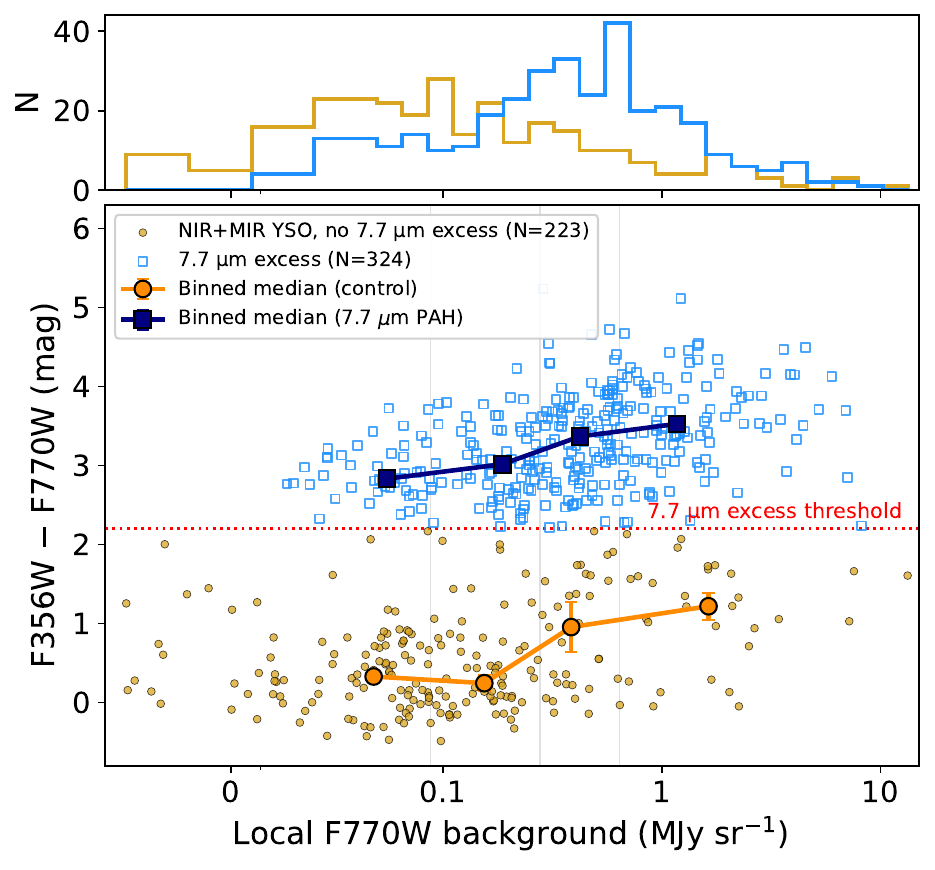}
    \caption{Distribution of NIR+MIR YSOs without a 7.7\micron~excess (yellow; control sample) and only 7.7\micron~excess YSOs (blue squares) as a function of the local F770W background brightness, measured from the \texttt{starbug2} background map. \textit{Top:} histograms of the background brightness for both samples. \textit{Bottom:} F356W$-$F770W color versus background brightness. The 7.7\micron~excess YSOs lie above the red dotted line, which marks the selection threshold given in Table~\ref{tab:populations}, and the control YSOs (yellow circles) lie below it. Large symbols show the median color of each sample in four bins of background brightness (separated by vertical gray lines), with error bars indicating the 1$\sigma$ bootstrap uncertainty on the median.}
    \label{fig:PAH77_nebulosity}
\end{figure}

To evaluate the impact of nebular emission on sources with 7.7\micron~excess, we compared these sources with a control sample of YSOs detected in F770W (along with NIRCam) without the excess, both passing the same photometric quality criteria and excluding potential contaminants. We examined the F356W$-$F770W color of each source as a function of the local background brightness (Figure~\ref{fig:PAH77_nebulosity}), measured from the \texttt{starbug2} background map generated during PSF photometry. Both populations span a wide range of nebular brightness, but the 7.7\micron~excess YSOs are preferentially found in brighter regions (see histogram in top panel).

%Dividing the sources into four equal-sized bins of background brightness, we find that the median color of both samples increases by $\sim$0.7--0.8~mag from the faintest to the brightest bin, with most of the increase in the control sample occurring in the brightest bin. This trend may reflect residual contamination, intrinsic differences among sources in different environments, or both.

%To test the sensitivity of our classification to this trend, we attributed the entire color shift of the control sample to contamination and subtracted it, interpolated to each source's background level, from the colors of the 7.7\micron~excess YSOs. Under this assumption, no sources fall below the selection threshold in the two faintest background bins, one does in the third bin, and 11 of 89 ($\sim$12\%) do in the brightest bin, corresponding to $\sim$5\% of the full sample. 
Dividing the sources into four equal-sized bins of background brightness, we find that the median color of both samples increases by $\sim$0.7--0.9\,mag from the faintest to the brightest bin, with most of the increase in the control sample occurring in the two brightest bins ($\gtrsim$0.28\,MJy\,sr$^{-1}$). This trend may reflect residual contamination, intrinsic differences among sources in different environments, or both.

To test the sensitivity of our classification to this trend, we attributed the entire color shift of the control sample to contamination and subtracted it, interpolated to each source's background level, from the colors of the 7.7\,\micron\ excess YSOs. Under this assumption, no sources fall below the selection threshold in the faintest background bin, 2 of 74 do in the second, 19 of 105 ($\sim$18\%) in the third, and 21 of 103 ($\sim$20\%) in the brightest bin, corresponding to $\sim$13\% (41/324) of the full sample. These numbers are indicative rather than a direct measure of the contamination rate. They may be overestimates if part of the trend is intrinsic, or underestimates, since strongly contaminated YSOs would have been classified as 7.7\micron~excess rather than remaining in the control sample. Differences between the two samples, such as their brightness distributions, may also affect the correction. Moreover, the background map traces large-scale nebulosity and may miss compact structures coincident with individual sources. Spectroscopy would be required to separate circumstellar and nebular PAH emission.

\end{document}